\documentclass[11pt]{article}
\usepackage[a4paper,margin=1in]{geometry}
\usepackage{amsmath,amssymb,amsthm,mathtools,mathrsfs}
\usepackage{booktabs,array,enumitem,fvextra,graphicx}
\usepackage[T1]{fontenc}
\usepackage{times}
\IfFileExists{eulervm.sty}{\usepackage{eulervm}}{}
\usepackage{microtype}
\usepackage[colorlinks=true,linkcolor=blue,citecolor=blue,urlcolor=blue]{hyperref}

\newtheorem{theorem}{Theorem}[section]
\newtheorem{proposition}[theorem]{Proposition}
\newtheorem{lemma}[theorem]{Lemma}
\newtheorem{corollary}[theorem]{Corollary}
\theoremstyle{definition}
\newtheorem{definition}[theorem]{Definition}

\theoremstyle{remark}
\newtheorem{remark}[theorem]{Remark}

\newcommand{\dd}{\mathop{}\!\mathrm{d}}
\newcommand{\tr}[1]{\left\lfloor #1\right\rfloor}
\newcommand{\1}{\mathbf 1}

\title{The number of closed monadic first-order formulas\\ with $q$ quantifiers and $k$ binary connectives:\\ a Bell--Lambert law}
\author{O.~Bodini}
\date{}
\hypersetup{pdftitle={The number of closed monadic first-order formulas with q quantifiers and k binary connectives: a Bell-Lambert law},pdfauthor={O. Bodini}}

\begin{document}
\maketitle
\begin{abstract}
Let $N_{q,k,n}$ be the number of closed non-vacuous formulas of size $n$ in the monadic first-order language with one unary predicate, $q$ unary quantifier symbols (for instance $\forall,\exists$, or generalized quantifiers) and $k$ binary connectives, counted up to renaming of bound variables.  We determine $N_{q,k,n}$ up to a multiplicative constant whenever $q^2\le4k$.  Let $r$ be the positive solution of $r(e^r-1)^2=2kn/q^2$.  Then
\[
 \log N_{q,k,n}=\frac n2\log\frac{2kn}{e\,r}+\frac{q^2}{8k}e^{2r}-\frac{q^2}{2k}e^{r}+\frac{q^2}{4k}\,r-\frac34\log n+\frac14\log r+O(1).
\]
More precisely, $N_{q,k,n}/\mathscr B_{q,k,n}$ stays between two positive constants for an explicit scale $\mathscr B_{q,k,n}$.  The lower bound holds for all $q^2\le4k$ and is proved without computer assistance.  The upper bound is computer-assisted.  It is certified, with explicit constants, whenever $4k/q^2\in\{1,\dots,100\}\cup\{200,1000\}$, in particular for the classical alphabet $\{\forall,\exists\}$ with $k\le100$ connectives.  An exact change of scale reduces the problem to two quantifiers with the effective parameter $4k/q^2$.  The lower bound comes from a complete asymptotic expansion of the linearized counting sequence, whose leading constant we prove to be positive.  The upper bound comes from a Riccati-type comparison with that sequence.  The proof turns the counting equation, whose generating function has radius zero, into a Volterra--Abel integral equation.  A formal Laplace transform, an exact summation by Hankel integrals and a saddle point in the packet index then give the asymptotics.
\end{abstract}

\tableofcontents

\section{Introduction and main result}\label{sec:intro}

\subsection{The counting problem}

We work with a monadic language with one unary predicate symbol $P$, a set of $q$ unary quantifier symbols and a set of $k$ binary connective symbols.  The formulas are generated by
\[
 \varphi::=P(x)\ \mid\ Q_i x\,\varphi\ \ (1\le i\le q)\ \mid\ (\varphi\circ\varphi),\qquad\circ\in\mathcal C_k .
\]
For classical first-order logic the quantifier alphabet is $\{\forall,\exists\}$, so $q=2$, and the usual connectives are $\mathcal C_4=\{\land,\lor,\to,\leftrightarrow\}$.  The quantifier symbols may also be generalized quantifiers such as ``most'' or ``an even number of'' (Section~\ref{sec:motivation}).  The size of a formula is the number of nodes of its parse tree: atoms, quantifiers and connectives have size~$1$, and parentheses and variable names have size~$0$.  Formulas are counted up to renaming of bound variables ($\alpha$-equivalence), but not up to logical equivalence; all symbols are distinct labels, even when they are logically equivalent.  A formula is \emph{closed} if it has no free variable, and \emph{non-vacuous} if every quantifier $Q_ix\,\psi$ binds at least one occurrence of $x$ in $\psi$.  We write $N_{q,k,n}$ for the number of closed non-vacuous formulas of size $n$.

Without the binding constraints, formulas would be unary--binary trees, whose number grows exponentially with a polynomial correction~\cite{FlajoletSedgewick2009}.  Closedness and non-vacuity change the picture completely.  The generating function $\mathscr F_{q,k}(z)=\sum_nN_{q,k,n}z^n$ satisfies the exact equation (Proposition~\ref{prop:qk-counting})
\begin{equation}\label{eq:Fqk-intro}
 \mathscr F_{q,k}(z)=qz\,\mathscr F_{q,k}\Bigl(\frac z{\sqrt{1-4kz^2}}\Bigr)-qz\mathscr F_{q,k}(z)+kz\mathscr F_{q,k}(z)^2+\frac q{2k}\bigl(1-\sqrt{1-4kz^2}\bigr),
\end{equation}
in which the composition records the occurrences of the variable bound at the root.  This series has radius of convergence~$0$: $N_{q,k,n}$ grows faster than any exponential, and singularity analysis does not apply.

\subsection{Main result}

Throughout, $q$ and $k$ are positive integers with $q^2\le4k$, and
\begin{equation}\label{eq:kstar}
 k_\star:=\frac{4k}{q^2}\ \ge1 .
\end{equation}
For $n\ge1$ let $r=r_{q,k,n}>0$ be the solution of
\begin{equation}\label{eq:rqkn}
 r\,(e^r-1)^2=\frac{2kn}{q^2}=\frac{k_\star n}2 ,
\end{equation}
so that $r=\frac12W(k_\star n)(1+o(1))=\frac12\log n-\frac12\log\log n+O(1)$, where $W$ is the Lambert function.  Define the explicit \emph{Bell--Lambert scale}
\begin{equation}\label{eq:scale-qk}
 \mathscr B_{q,k,n}:=\frac qk\,k^{n/2}\,2^n\,\Gamma\Bigl(\frac{n-1}2\Bigr)\,(nr)^{1/4}\,r^{-n/2}\exp\Bigl(\frac{q^2}{8k}e^{2r}-\frac{q^2}{2k}e^r+\frac{q^2}{4k}\,r\Bigr),\qquad r=r_{q,k,n}.
\end{equation}

\begin{theorem}[Bell--Lambert law]\label{thm:main}
Let $\kappa_{k_\star}>0$ be the constant~\eqref{eq:kappak} with $k=k_\star$.
\begin{enumerate}[leftmargin=2em,label=(\roman*)]
\item For all positive integers $q,k$ with $q^2\le4k$, $\displaystyle\liminf_{n\to\infty}\frac{N_{q,k,n}}{\mathscr B_{q,k,n}}\ge\kappa_{k_\star}>0$.
\item If moreover $k_\star\in\mathcal K:=\{1,2,\dots,100\}\cup\{200,1000\}$, then $\displaystyle\limsup_{n\to\infty}\frac{N_{q,k,n}}{\mathscr B_{q,k,n}}\le C_{k_\star}\kappa_{k_\star}<\infty$, with the certified constant $C_{k_\star}$ of Table~\ref{tab:Ck}.
\end{enumerate}
Consequently, when $k_\star\in\mathcal K$, $N_{q,k,n}\asymp\mathscr B_{q,k,n}$, that is,
\begin{equation}\label{eq:main-log}
 \log N_{q,k,n}=\frac n2\log\frac{2kn}{e\,r}+\frac{q^2}{8k}e^{2r}-\frac{q^2}{2k}e^r+\frac{q^2}{4k}\,r-\frac34\log n+\frac14\log r+O(1),\qquad r=r_{q,k,n}.
\end{equation}
For $k_\star\le12$ the constants are certified as in Table~\ref{tab:main}.
\end{theorem}

For the classical alphabet $q=2$ one has $k_\star=k$, so Theorem~\ref{thm:main} holds for every $k\le100$ and $k\in\{200,1000\}$.  For a single quantifier ($q=1$), $k_\star=4k$, which covers $k\le25$, $k=50$ and $k=250$.

\begin{table}[ht]
\centering\small
\begin{tabular}{rcc|rcc|rcc}
\toprule
$k_\star$ & $\liminf N/\mathscr B\ge$ & $\limsup N/\mathscr B\le$ & $k_\star$ & $\liminf\ge$ & $\limsup\le$ & $k_\star$ & $\liminf\ge$ & $\limsup\le$\\
\midrule
1 & 0.3031 & 1.2067 & 5 & 0.1135 & 0.2551 & 9 & 0.1086 & 0.2111\\
2 & 0.1566 & 0.4694 & 6 & 0.1109 & 0.2377 & 10 & 0.1086 & 0.2062\\
3 & 0.1289 & 0.3366 & 7 & 0.1096 & 0.2259 & 11 & 0.1088 & 0.2024\\
4 & 0.1184 & 0.2834 & 8 & 0.1089 & 0.2174 & 12 & 0.1091 & 0.1993\\
\bottomrule
\end{tabular}
\caption{Certified constants in Theorem~\ref{thm:main} for $k_\star=4k/q^2\le12$: lower bound $\kappa_{k_\star}^-$ and upper bound $C_{k_\star}\kappa_{k_\star}^+$, where $[\kappa^-,\kappa^+]$ is the Arb enclosure of Table~\ref{tab:kappa} and $C$ is taken from Table~\ref{tab:Ck}.  For instance $k_\star=4$ covers $\forall,\exists$ with $4$ connectives and a single quantifier with $1$ connective; $k_\star=1$ covers $\forall,\exists$ with $1$ connective and $4$ quantifiers with $4$ connectives.}
\label{tab:main}
\end{table}

\begin{remark}[Size of the terms]
All the terms displayed in~\eqref{eq:main-log} are unbounded, so none of them can be absorbed into the error.  At first order, $\log N_{q,k,n}=\frac n2\log\frac{4kn}{e\log n}+o(n)$, independently of $q$.  The quantifier alphabet enters in the second order: $\frac{q^2}{8k}e^{2r}\sim\frac n{4r}$ is of order $n/\log n$, and $\frac{q^2}{2k}e^r$ is of order $\sqrt{n/\log n}$.  The saddle-point equation~\eqref{eq:rqkn} is of the same Lambert type as the one governing the Bell numbers, whence the name of the scale.
\end{remark}

\begin{remark}[What is not proved]
Theorem~\ref{thm:main} determines $N_{q,k,n}$ up to a bounded factor, not an asymptotic equivalent.  We expect $N_{q,k,n}\sim c_{q,k}\mathscr B_{q,k,n}$, but we do not prove that $N_{q,k,n}/\mathscr B_{q,k,n}$ converges.  Numerically the ratio to the linearized sequence increases slowly, to about $1.6$ when $k_\star=4$ (Section~\ref{sec:open}).  Part~(ii) is not proved uniformly in the parameters: it rests on a finite certified computation for each value of $k_\star$, and it is not available for non-integer $k_\star$.  The range $q^2>4k$ is not covered.
\end{remark}

\subsection{Motivation: generalized quantifiers}\label{sec:motivation}

The familiar first-order quantifiers $\forall$ and $\exists$ are the basic examples of variable-binding operators; generalized quantification extends this repertoire in a well-developed way.  In many mathematical and computational settings, one needs to say not only that a property holds for every element or for at least one element, but also that it holds for a prescribed number of elements, for a majority of elements, or for infinitely many elements.  Such operators are usually studied under the name of \emph{generalized quantifiers}.  Their systematic development goes back at least to Mostowski's work on generalizations of quantification, and they are now standard in both logic and the semantics of natural language~\cite{Mostowski1957,Westerstahl2024}.

To make this idea precise, let $M$ be a universe and let $\varphi(x)$ be a formula with at most the free variable $x$.  A unary generalized quantifier $Q$ specifies, for each universe $M$, a family $Q_M\subseteq\mathcal P(M)$.  Its semantic clause is
\[
 M\models Qx\,\varphi(x)
 \quad\Longleftrightarrow\quad
 \{a\in M:M\models\varphi(a)\}\in Q_M.
\]
The ordinary existential and universal quantifiers correspond respectively to the families of nonempty subsets and to the singleton family containing $M$.  Other examples include
\[
\begin{aligned}
 Q_{\geq r}x\,\varphi(x)
   &\quad\text{(``at least $r$ elements satisfy $\varphi$''),}\\
 Q_{=r}x\,\varphi(x)
   &\quad\text{(``exactly $r$ elements satisfy $\varphi$''),}\\
 Q_{\mathrm{even}}x\,\varphi(x)
   &\quad\text{(``an even number of elements satisfy $\varphi$''),}\\
 Q_{\mathrm{most}}x\,\varphi(x)
   &\quad\text{(``most elements satisfy $\varphi$''),}\\
 Q_{\infty}x\,\varphi(x)
   &\quad\text{(``infinitely many elements satisfy $\varphi$'').}
\end{aligned}
\]
Here $r$ is fixed when $Q_{\geq r}$ or $Q_{=r}$ is part of the language.  For fixed $r$, these two counting quantifiers can be expanded using ordinary first-order quantifiers and equality in a first-order vocabulary with equality.  By contrast, majority, parity, and infinitude are standard examples of genuinely stronger quantification in appropriate classes of structures.  The point of the present paper is syntactic: each such choice can be represented by a unary operator in the formula grammar, regardless of the semantic theory used to interpret it.

There are concrete reasons for considering these operators.  In finite model theory, a formula may need to express that a graph has an even number of vertices with a given property, that at least $r$ vertices have a specified neighbourhood type, or that more than half of the vertices satisfy a condition.  Ordinary first-order logic has well-known limitations on expressing counting properties over finite structures; adding counting or majority quantifiers is one way of changing that expressive power.  Majority quantification has, for example, been studied in descriptive complexity in connection with the counting hierarchy~\cite{DurandEbbingKontinenVollmer2011}.  In database language, the same constructions describe queries such as ``at least ten records satisfy this condition'' or ``most entries in this relation pass this test''.  These graph and database examples motivate the quantifier vocabulary; the enumeration below is deliberately restricted to a monadic language with one unary predicate, and does not count formulas in the richer graph or relational languages themselves.  The nested syntax of such queries can be complicated even when the underlying predicates are simple.

Generalized quantifiers also arise naturally in linguistics.  Determiner phrases such as ``every student'', ``some student'', ``no student'', ``most students'', and ``at least five students'' have a systematic treatment in generalized-quantifier semantics: they relate a restrictor class (the students) to a nuclear-scope class (the students satisfying the predicate).  The seminal analysis of Barwise and Cooper made this connection between generalized quantifiers and natural-language determiners explicit~\cite{BarwiseCooper1981}.  There is a syntactic distinction worth making here.  Many natural-language determiners, in particular ``most'', are naturally modeled by \emph{binary} generalized quantifiers $Q(A,B)$ comparing two sets, whereas the present enumeration uses only \emph{unary} variable-binding operators $Qx\,\varphi(x)$.  The one-place operator $Q_{\mathrm{most}}x\,\varphi(x)$ above means that most elements of the whole universe satisfy $\varphi$; a full treatment of restrictor--scope determiners would require a polyadic extension of the grammar.  Thus a finite inventory of quantifier symbols is not merely an artificial enlargement of the logical alphabet; it abstracts distinct ways in which statements quantify over individuals, while the arity of each operator remains an explicit modeling choice.

A related, but syntactically distinct, source of unary operators comes from modal and temporal logic.  The modal formula $\Box\varphi$ says that $\varphi$ holds in every accessible world, whereas $\Diamond\varphi$ says that it holds in some accessible world.  Similarly, temporal operators such as $G\varphi$ (always in the future) and $F\varphi$ (at some future time) quantify semantically over future positions.  These operators do not bind individual variables in the same way as first-order quantifiers, and they are not included in the model studied here.  They nevertheless illustrate why formula languages with several kinds of unary operators occur naturally in verification, transition systems, and reasoning about time~\cite{SEPModalLogic,SEPTTemporalLogic}.  A tree-enumeration framework that allows several unary labels is a natural starting point for such extensions, provided their binding and semantic constraints are specified separately.

\subsection{Why count formulas?}

The question addressed here is not how many different properties a language can define up to logical equivalence.  That semantic quotient is usually difficult and depends strongly on the class of structures under consideration.  We instead count formula \emph{expressions}, identifying only formulas that differ by a renaming of bound variables (\emph{$\alpha$-equivalence}).  This is a more elementary syntactic question, but it has several uses.  It measures the size of the space from which candidate descriptions, constraints, or queries may be generated; it provides a baseline for random-formula models; and it makes it possible to study the typical tree structure and size of a formula before imposing semantic equivalence or selecting formulas that express a particular property.  These are natural questions for analytic combinatorics, where recursive grammars are translated into generating functions and their coefficients are studied asymptotically~\cite{FlajoletSedgewick2009}.

There are two independent choices in the grammar.  First, one chooses a finite alphabet of unary quantifier symbols.  In the classical case considered as the reference model, this alphabet is $\{\forall,\exists\}$; in an expanded language it might also contain $Q_{\mathrm{most}}$, $Q_{\mathrm{even}}$, or a fixed-threshold counting quantifier.  Second, one chooses a finite alphabet of binary connectives.  The familiar examples are $\land$, $\lor$, $\to$, and $\leftrightarrow$, but the combinatorial model allows any finite collection of $k$ binary connective symbols.  Each binary connective combines two ordered subformulas, while each quantifier acts on one formula and binds occurrences of an individual variable.

The resulting syntax trees have leaves corresponding to atomic formulas, unary internal vertices corresponding to quantifiers, and binary internal vertices corresponding to connectives.  The tree is therefore not an arbitrary unary-binary tree: the binding condition matters.  In particular, we count closed formulas and require every quantifier to be non-vacuous, meaning that its bound variable occurs in its scope.  These conditions are what make the root decomposition of Section~\ref{sec:counting} slightly subtler than the usual simply-generated-tree equation.

\subsection{Reduction to two quantifiers and structure of the proof}

The parameters $q$ and $k$ only enter through $k_\star=4k/q^2$.  Let $\widetilde N_{\kappa,n}$ denote the coefficients of the solution of~\eqref{eq:Fqk-intro} with $q=2$ and $k$ replaced by a real parameter $\kappa\ge1$; for integer $\kappa$, $\widetilde N_{\kappa,n}=N_{2,\kappa,n}$ counts formulas with $\forall,\exists$ and $\kappa$ connectives.  Theorem~\ref{thm:q-reduction} shows the exact identity
\begin{equation}\label{eq:reduction-intro}
 N_{q,k,n}=\Bigl(\frac q2\Bigr)^{n-1}\widetilde N_{k_\star,n},
\end{equation}
and the same identity holds for the linearized sequences defined below.  One checks directly that $\mathscr B_{q,k,n}=(q/2)^{n-1}\mathscr B_{2,k_\star,n}$.  It therefore suffices to study the \emph{canonical family} $q=2$ with a real parameter $k\ge1$.  In the rest of the paper, and in the three theorems below, we write $N_{k,n}:=\widetilde N_{k,n}$, $\mathscr B_{k,n}:=\mathscr B_{2,k,n}$ and $r_{k,n}:=r_{2,k,n}$.

Let $P_{k,n}$ be the coefficients of the \emph{linearized} equation, obtained from~\eqref{eq:Fqk-intro} with $q=2$ by deleting the quadratic term (see~\eqref{eq:back}).  Its coefficient recurrence is the one of $N_{k,n}$ without a nonnegative source term, so $P_{k,n}\le N_{k,n}$.

\begin{theorem}[Linearized sequence, all real $k\ge1$]\label{thm:Ak}
For every real $k\ge1$, as $n\to\infty$, with $r=r_{k,n}$,
\[
 \frac{P_{k,n}}{\mathscr B_{k,n}}=\kappa_k\Bigl(1+\frac1{2r}\Bigr)^{-1/2}\Bigl(1-\frac{r}{2r+1}e^{-r}+O_k(e^{-2r})\Bigr).
\]
Equivalently, with the scale $B_{k,n}$ of Section~\ref{sec:scale} and the normalized coefficients $p_n$ of~\eqref{eq:back},
\[
 \frac{p_n}{B_{k,n}}=\kappa_{0,k}\Bigl(1+\frac1{2r}\Bigr)^{-1/2}\Bigl(1-\frac{r}{2r+1}e^{-r}+O_k(e^{-2r})\Bigr),\qquad\kappa_{0,k}:=e^{-c_{A,k}}\kappa_k,
\]
and
\begin{multline}\label{eq:log}
 \log P_{k,n}=\frac n2\log\frac{2kn}{e\,r}+\frac{e^{2r}}{2k}-\frac2ke^r+\frac rk-\frac34\log n+\frac14\log r+\log\frac{4\sqrt{2\pi}\,\kappa_k}{k}\\
 -\frac12\log\Bigl(1+\frac1{2r}\Bigr)-\frac{r}{2r+1}e^{-r}+O_k(e^{-2r}).
\end{multline}
\end{theorem}

\begin{theorem}[Positivity of the constant, all real $k\ge1$]\label{thm:Dpos}
For every real $k\ge1$, the constant $D_k$ of~\eqref{eq:Dk} is positive, hence $\kappa_k>0$.  The proof uses no numerical computation.
\end{theorem}

\begin{theorem}[Nonlinear comparison; computer-assisted]\label{thm:Bk}
For every $k\in\mathcal K$ and every $n\ge2$, $n\ne3$,
\[
 1\le\frac{N_{k,n}}{P_{k,n}}\le C_k,
\]
with the certified constants $C_k$ of Table~\ref{tab:Ck} (for instance $C_1=3.9687$, $C_2=2.9886$, $C_3=2.6035$, $C_4=2.3851$).
\end{theorem}

\begin{proof}[Proof of Theorem~\ref{thm:main}]
By~\eqref{eq:reduction-intro} and $\mathscr B_{q,k,n}=(q/2)^{n-1}\mathscr B_{k_\star,n}$, we have $N_{q,k,n}/\mathscr B_{q,k,n}=N_{k_\star,n}/\mathscr B_{k_\star,n}$.  By Theorem~\ref{thm:Ak}, $P_{k_\star,n}/\mathscr B_{k_\star,n}\to\kappa_{k_\star}$, and $\kappa_{k_\star}>0$ by Theorem~\ref{thm:Dpos}.  Part~(i) follows from $N_{k_\star,n}\ge P_{k_\star,n}$, and part~(ii) from Theorem~\ref{thm:Bk}.  For~\eqref{eq:main-log}, Stirling's formula $\log\bigl(2^n\Gamma(\frac{n-1}2)\bigr)=\frac n2\log\frac{2n}e-\log n+\log(2\sqrt{2\pi})+O(\frac1n)$ gives
\[
 \log\mathscr B_{q,k,n}=\frac n2\log\frac{2kn}{e\,r}+\frac{q^2}{8k}e^{2r}-\frac{q^2}{2k}e^r+\frac{q^2}{4k}\,r-\frac34\log n+\frac14\log r+\log\frac{2\sqrt{2\pi}\,q}k+O\Bigl(\frac1n\Bigr).\qedhere
\]
\end{proof}

\begin{remark}[Logical status]
Theorems~\ref{thm:Ak} and~\ref{thm:Dpos}, hence part~(i) of Theorem~\ref{thm:main}, are proved without computer assistance.  Theorem~\ref{thm:Bk}, hence part~(ii), is computer-assisted.  For each $k\in\mathcal K$ it rests on one run of the script of Appendix~\ref{app:script-Bk}, which uses exact integer arithmetic and Arb ball arithmetic and takes about $25$ seconds.  The numerical enclosures of $\kappa_k$ (Table~\ref{tab:kappa}, script of Appendix~\ref{app:script-Dk}) are only used for the explicit constants of Table~\ref{tab:main}.
\end{remark}

\subsection{Method}

Theorem~\ref{thm:Ak} is the heart of the paper.  Its proof has five steps.
\begin{enumerate}[leftmargin=2em]
\item After the normalization $\widehat p_n=p_n/(2^n\Gamma(\frac{n-1}2))$, the linearized equation becomes a Volterra integral equation of the second kind with an Abel kernel, for a function $U$ built from the entire function $H(w)=\sum_n\widehat p_nw^n$.  The composition in~\eqref{eq:Fqk-intro} has become a linear, non-local operator (Section~\ref{sec:packets}).
\item $U$ grows like $\exp(\frac1{2k}e^{2r})$, so it has no Laplace transform.  Its formal Laplace transform satisfies the shift equation $\mathcal U(\varsigma-1)=(1+\sqrt{k\varsigma})\,\mathcal U(\varsigma)+\frac{\sqrt k}2\varsigma$.  Iterating it and summing back by Hankel integrals gives an exact, absolutely convergent representation of $U$ as a sum of explicit \emph{packets} $e^{jr}/\prod_{\ell\le j}(1+\sqrt{k\ell})$.
\item A saddle point in the packet index $j$, near $j\approx e^{2r}/k$, gives $U$ in a thin sector around the positive axis.  The constant $D_k$ is an explicit integral of the packet amplitudes (Section~\ref{sec:saddle}).
\item Away from that sector, $H$ is exponentially smaller.  Near the negative axis this uses the positivity of the Abel quadratic form.
\item A Gaussian evaluation of the Cauchy integral on the circle $|w|^2=r_{k,n}$ gives $p_n$ (Section~\ref{sec:Ak}).
\end{enumerate}
The positivity $D_k>0$ (Theorem~\ref{thm:Dpos}, Section~\ref{sec:Dpos}) is not read off from the integral, whose integrand changes sign.  It is obtained by bounding $p_n$ from below directly on the recurrence and transferring this bound to $U$.  The comparison of Theorem~\ref{thm:Bk} uses a Riccati-type inequality in which the dominant terms of the quadratic convolution enter linearly, together with explicit envelopes of $p_n/B_{k,n}$ (Section~\ref{sec:Bk}).

\paragraph{Organization.}
Section~\ref{sec:counting} derives the counting equation for $q$ quantifiers and $k$ connectives and the exact reduction to the canonical family.  Section~\ref{sec:general-k} gives the normalization of the canonical family and its constants.  Sections~\ref{sec:packets}--\ref{sec:Ak} prove Theorems~\ref{thm:Ak} and~\ref{thm:Dpos}, and Section~\ref{sec:Bk} proves Theorem~\ref{thm:Bk}.  These sections are written as modifications of the case $q=2$, $k=4$, which is treated in full detail in Sections~\ref{sec:setting}--\ref{sec:numerics} and serves as the reference implementation of every step.  Section~\ref{sec:open} lists open questions and Section~\ref{sec:outlook} contains further remarks.  The appendices contain the explicit inequalities and the certification scripts.

\paragraph{Notation.}  $e(r)=e^r-1$; principal square roots; $\varsigma$ is the formal Laplace variable.  For the canonical family, $a:=\sqrt k$ and $\eta:=2/\sqrt k$.  For $k=4$, $a=2$, $\eta=1$, and the packet factors are $\mathcal A_j(u)=\prod_{\ell=0}^{j-1}(1+2\sqrt{u+\ell})$.  Constants $C,c,C_k,\dots$ may depend on $k$.

\section{The counting equation and the reduction to two quantifiers}\label{sec:counting}

\begin{proposition}[Counting equation]\label{prop:qk-counting}
For integers $q,k\ge1$, the generating function $\mathscr F_{q,k}(z)=\sum_nN_{q,k,n}z^n$ is the unique formal power series solution of
\begin{equation}\label{eq:qk-counting}
 \mathscr F_{q,k}(z)=qz\mathscr F_{q,k}(\phi_k(z))-qz\mathscr F_{q,k}(z)+kz\mathscr F_{q,k}(z)^2+\frac q{2k}\bigl(1-\sqrt{1-4kz^2}\bigr),\qquad \phi_k(z)=\frac z{\sqrt{1-4kz^2}}.
\end{equation}
\end{proposition}
\begin{proof}
\emph{Pure one-variable formulas.}  Fix a variable $x$, and let $B_k(z)$ count the formulas built from the single atom $P(x)$ with the $k$ binary connectives only.  Then $B_k=z+kzB_k^2$, so $B_k(z)=\frac{1-\sqrt{1-4kz^2}}{2kz}$.

\emph{Decomposition at the root.}  A closed formula rooted at a binary connective gives $kz\mathscr F_{q,k}(z)^2$.  Otherwise the root is one of the $q$ quantifiers, binding $x$, and its body has $x$ as its only possible free variable, with at least one free occurrence of $x$.  If the body is built only from $P(x)$ and connectives, it is counted by $B_k(z)$.  Otherwise, after renaming the bound variables so that they are pairwise distinct, consider the maximal subformulas built only from $P(x)$ and connectives.  The parent of such a subformula cannot be a quantifier, which would then be vacuous.  So it is a binary connective, whose other child is not a pure $x$-formula, by maximality.  Delete each maximal pure $x$-subformula together with its parent connective, keeping the other child.  The remaining core is a closed non-vacuous formula: all occurrences of $x$ have been removed, and no occurrence bound by an inner quantifier has been removed.  Conversely, the body is recovered uniquely by inserting, above each node of the core (including its root), a finite sequence of binary connectives, each having a pure $x$-formula as one child.  Each insertion has $k$ choices of connective and $2$ choices of side, so the decoration factor of a core node is
\[
 z\sum_{j\ge0}\bigl(2kzB_k(z)\bigr)^j=\frac z{1-2kzB_k(z)}=\frac z{\sqrt{1-4kz^2}}=\phi_k(z).
\]
The empty decoration of all nodes is excluded, since the root quantifier must be non-vacuous.  Hence the quantifier-rooted formulas contribute $qz\bigl(\mathscr F_{q,k}(\phi_k(z))-\mathscr F_{q,k}(z)+B_k(z)\bigr)$, and $qzB_k(z)=\frac q{2k}(1-\sqrt{1-4kz^2})$.  The coefficient recurrence is triangular, so the formal solution is unique.
\end{proof}
The negative term removes the vacuous outer-quantifier case, while the last term accounts for bodies built entirely from occurrences of the variable bound at the root.

For later use put
\[
 C(x):=\frac{1-\sqrt{1-4x^2}}2,\qquad
 \phi(x):=\frac{x}{\sqrt{1-4x^2}},\qquad
 \lambda:=\frac{q}{\sqrt{k}},
\]
and define
\[
 g_{q,k}(x):=\frac{k}{q}\,\mathscr F_{q,k}(x/\sqrt{k}).
\]
Then~\eqref{eq:qk-counting} is equivalent to
\begin{equation}\label{eq:qk-normalized}
 g_{q,k}(x)=\lambda x\bigl(g_{q,k}(\phi(x))-g_{q,k}(x)+g_{q,k}(x)^2\bigr)+C(x).
\end{equation}
Thus the normalized equation depends on $q$ and $k$ only through the single parameter $\lambda=q/\sqrt{k}$.  Equivalently, put
\[
 k_\star=k_{\mathrm{eff}}:=\frac{4k}{q^2},
 \qquad \lambda=\frac{2}{\sqrt{k_\star}}.
\]
The following identity makes this reduction exact at the level of the original generating functions, not merely at the level of their normalized equations.

\begin{theorem}[Exact reduction to two quantifiers]\label{thm:q-reduction}
For every pair of positive integers $q,k$, let $k_\star=4k/q^2$.  For any real $k_\star>0$, denote by $\widetilde{\mathscr F}_{k_\star}(z)$ the unique formal power series solution of
\[
 \widetilde{\mathscr F}_{k_\star}(z)=2z\widetilde{\mathscr F}_{k_\star}(\phi_{k_\star}(z))
 -2z\widetilde{\mathscr F}_{k_\star}(z)
 +k_\star z\widetilde{\mathscr F}_{k_\star}(z)^2
 +\frac{1-\sqrt{1-4k_\star z^2}}{k_\star},
 \qquad \phi_{k_\star}(z)=\frac{z}{\sqrt{1-4k_\star z^2}}.
\]
Then
\begin{equation}\label{eq:qk-exact-reduction}
 \boxed{\mathscr F_{q,k}(z)=\frac{2}{q}\,
 \widetilde{\mathscr F}_{k_\star}\!\left(\frac q2z\right).}
\end{equation}
If $k_\star$ is an integer, $\widetilde{\mathscr F}_{k_\star}$ is the ordinary generating function for the two-quantifier language with $k_\star$ connectives.  For nonintegral $k_\star$, it is its natural weighted formal continuation.
\end{theorem}
\begin{proof}
Set $u=qz/2$ and define $H(z):=(2/q)\widetilde{\mathscr F}_{k_\star}(qz/2)$.  The identities
\[
 \phi_{k_\star}(u)=\frac q2\phi_k(z),
 \qquad 1-4k_\star u^2=1-4kz^2,
 \qquad \frac{k_\star q^2}{4}=k
\]
show, after substituting $\widetilde{\mathscr F}_{k_\star}(u)=(q/2)H(z)$ in its defining equation, that
\[
 H(z)=qzH(\phi_k(z))-qzH(z)+kzH(z)^2
      +\frac{q}{2k}(1-\sqrt{1-4kz^2}).
\]
Thus $H$ satisfies~\eqref{eq:qk-counting}.  The coefficient recurrence is triangular, so the formal solution is unique and $H=\mathscr F_{q,k}$.
\end{proof}

Writing $\widetilde N_{k_\star,n}=[z^n]\widetilde{\mathscr F}_{k_\star}(z)$, coefficient extraction gives the exact relation
\begin{equation}\label{eq:qk-coeff-reduction}
 \boxed{N_{q,k,n}=\left(\frac q2\right)^{n-1}\widetilde N_{k_\star,n}.}
\end{equation}
The same identity holds for the linearized equations.  More explicitly, let $p_{q,k}(x)=\sum_{n\geq0}p_{q,k,n}x^n$ be the solution of
\[
 p_{q,k}(x)=\lambda x\bigl(p_{q,k}(\phi(x))-p_{q,k}(x)\bigr)+C(x),
\]
and define its original-scale sequence by
\[
 P_{q,k,n}:=\frac qk\,k^{n/2}p_{q,k,n}.
\]
If $\widetilde P_{k_\star,n}$ is the corresponding linearized sequence for the effective two-quantifier model, uniqueness gives
\[
 p_{q,k}(x)=p_{k_\star}(x),\qquad
 P_{q,k,n}=\left(\frac q2\right)^{n-1}\widetilde P_{k_\star,n},
 \qquad
 \frac{N_{q,k,n}}{P_{q,k,n}}
 =\frac{\widetilde N_{k_\star,n}}{\widetilde P_{k_\star,n}}.
\]
Thus the entire two-parameter problem reduces exactly to one parameter.  The analytic theorem proved below applies whenever $k_\star\geq1$, equivalently $q\leq2\sqrt{k}$; the range $0<k_\star<1$ is not covered by the present analytic estimates.

\section{The canonical two-quantifier family}\label{sec:general-k}

By Theorem~\ref{thm:q-reduction}, we may take $q=2$ and a real parameter $k\ge1$.  Let $N_{k,n}:=\widetilde N_{k,n}$ and $\mathscr F_k:=\widetilde{\mathscr F}_k$, so that, by Proposition~\ref{prop:qk-counting} with $q=2$,
\begin{equation}\label{eq:Fk}
 \mathscr F_k(z)=2z\mathscr F_k(\phi_k(z))-2z\mathscr F_k(z)+kz\mathscr F_k(z)^2+\frac{1-\sqrt{1-4kz^2}}k,\qquad \phi_k(z)=\frac z{\sqrt{1-4kz^2}}.
\end{equation}

\subsection{Normalization}

Put $g_k(x):=\frac k2\mathscr F_k(x/\sqrt k)$.  Since $\phi_k(x/\sqrt k)=\phi(x)/\sqrt k$ with $\phi(x)=x(1-4x^2)^{-1/2}$, and $C(x)=\frac12(1-\sqrt{1-4x^2})$,
\begin{equation}\label{eq:gk}
 g_k(x)=\eta xg_k(\phi(x))-\eta xg_k(x)+\eta xg_k(x)^2+C(x),\qquad\eta=\frac2{\sqrt k}.
\end{equation}
Write $g_k=\sum_na_nx^n$ and let $p=\sum_np_nx^n$ be the solution of the \emph{linearized} equation
\begin{equation}\label{eq:pk}
 p(x)=\eta xp(\phi(x))-\eta xp(x)+C(x).
\end{equation}
(The dependence of $a_n,p_n$ on $k$ is not written.)  The actual and linearized counts are
\begin{equation}\label{eq:back}
 N_{k,n}=\frac2k\,k^{n/2}a_n,\qquad P_{k,n}:=\frac2k\,k^{n/2}p_n .
\end{equation}
For integer $k$ both are integers, obtained from~\eqref{eq:Fk} with and without the quadratic term: for $n\ge3$,
\begin{equation}\label{eq:intrec}
 P_{k,n}=2\sum_{j\ge1}\binom{\frac{n-3}2}{j}(4k)^jP_{k,n-1-2j}+2\,\mathrm{Cat}_{n/2-1}k^{n/2-1}\1_{n\ \mathrm{even}},
\end{equation}
with $P_{k,2}=2$, $P_{k,0}=P_{k,1}=0$; $N_{k,n}$ satisfies the same recurrence plus $k\sum_{i=2}^{n-3}N_{k,i}N_{k,n-1-i}$.  For real $k\ge1$ we use the continuation defined by the same equations, which is the family $\widetilde N_{k,n}$ of Theorem~\ref{thm:q-reduction}; all analytic arguments below hold for real $k\ge1$.  For $k=4$, $N_{4,n}=2^{n-1}a_n$, as in Section~\ref{sec:setting}.

\begin{remark}[Combinatorial meaning of $\eta$]
A binding tree with $u$ unary nodes, $b$ binary nodes and size $n=u+2b+1$ has $2^uk^b=k^{(n-1)/2}\eta^u$ labellings.  Hence $a_n=\sum_T\eta^{u(T)-1}$ over the unlabelled closed non-vacuous binding trees $T$ of size $n$.  For $k\ne4$ the labelling factor is not a function of $n$ alone, so~\eqref{eq:gk} is genuinely different from the equation for $k=4$; but $\eta$ only multiplies the three terms that contain $g_k$.
\end{remark}

Extracting coefficients as in Section~\ref{sec:setting} (with $\widehat p_n:=p_n/(2^n\Gamma(\frac{n-1}2))$, $\widehat a_n$ likewise), one gets for $n\ge3$
\begin{align}
 \widehat p_n&=\widehat q_n+\eta\sum_{1\le j\le\lfloor(n-3)/2\rfloor}G_{n,j}\,\widehat p_{n-1-2j},\label{eq:phat}\\
 \widehat a_n&=\widehat q_n+\eta\sum_{1\le j\le\lfloor(n-3)/2\rfloor}G_{n,j}\,\widehat a_{n-1-2j}+\eta\widehat N_n,\label{eq:ahat}
\end{align}
with the same $G_{n,j}$, $\widehat q_n$, $\widehat N_n$ as in Section~\ref{sec:setting}.  The proof of Lemma~\ref{lem:small-values} gives $p_3=a_3=0$, $p_4=a_4=1$, $p_5=4\eta$, $a_5=5\eta$, $p_n>0$ for $n=2$ and $n\ge4$, and $a_n\ge p_n$, that is, $N_{k,n}\ge P_{k,n}$.

\subsection{The Bell--Lambert scale}\label{sec:scale}

Put
\begin{equation}\label{eq:Fkr}
 F_k(r):=\frac2k\,r\,e(r)^2,\qquad r_{k,n}:=F_k^{-1}(n),
\end{equation}
which is~\eqref{eq:rqkn} with $q=2$.  Let $r_k(x):=F_k^{-1}(x)$ and $\ell:=\log r_k$.  Since $F_k(r)/(rF_k'(r))=(1-e^{-r})/(1-e^{-r}+2r)=\Phi(r)$ does not depend on $k$, \emph{Lemma~\ref{lem:r-basic} holds verbatim for $r_k$}, with the numerical bound of (iii) valid wherever $r_k(x)\ge1$.  This includes $x\ge7$ for every $k\ge1$, since $F_1(1)=2(e-1)^2<7$ and $F_k$ decreases in $k$.  Define
\[
 A_{k,n}:=\exp\Bigl(-\frac12\int_3^n\log r_k(x)\,\dd x\Bigr),\qquad \widehat B_{k,n}:=(nr_{k,n})^{1/4}A_{k,n},\qquad B_{k,n}:=2^n\Gamma\bigl(\tfrac{n-1}2\bigr)\widehat B_{k,n}.
\]
\begin{lemma}[Exact evaluation of $A_{k,n}$; generalizes Lemma~\ref{lem:An-exact}]\label{lem:Ak}
With $\mathcal G_k(r):=F_k(r)\log r-\frac1ke^{2r}+\frac4ke^r-\frac2kr$ and $c_{A,k}:=\frac12\mathcal G_k(r_k(3))$,
\[
 \log A_{k,n}=-\frac n2\log r_{k,n}+E_k(r_{k,n})+c_{A,k},\qquad E_k(r):=\frac{e^{2r}}{2k}-\frac2ke^r+\frac rk .
\]
\end{lemma}
\begin{proof}
With $x=F_k(r)$, $\int\log r\,\dd x=F_k\log r-\int F_k\frac{\dd r}r=F_k\log r-\frac2k\int e(r)^2\dd r=\mathcal G_k(r)+\mathrm{const}$, and $-\frac12\mathcal G_k(r)=-\frac{F_k(r)}2\log r+E_k(r)$.
\end{proof}
Consequently the explicit scale $\mathscr B_{k,n}=\mathscr B_{2,k,n}$ of~\eqref{eq:scale-qk} is $\mathscr B_{k,n}=\frac2kk^{n/2}e^{-c_{A,k}}B_{k,n}$, so that $P_{k,n}/\mathscr B_{k,n}=e^{c_{A,k}}p_n/B_{k,n}$.  Note that $E_k'(r)=e(r)^2/k$, and that $E_4(r)=\frac18e^{2r}-\frac12e^r+\frac14r$.  One has $c_{A,k}>0$ for all $k\in\mathcal K$ (it is asserted in the script of Appendix~\ref{app:script-Bk}).

\subsection{The constants}

Define
\begin{equation}\label{eq:cplus-k}
\begin{split}
 c_{+,k}&:=\lim_{j\to\infty}\Bigl(\sum_{\ell\le j}\log\Bigl(1+\frac1{a\sqrt\ell}\Bigr)-\frac2a\sqrt j+\frac1{2k}\log j\Bigr)\\
 &=\frac{\zeta(\frac12)}a-\frac{\gamma}{2k}+\log\Bigl(1+\frac1a\Bigr)-\frac1a+\frac1{2k}+\sum_{m\ge3}\frac{(-1)^{m+1}(\zeta(\frac m2)-1)}{m\,a^m}.
\end{split}
\end{equation}
The series converges absolutely for every $a\ge1$.  (For $a>1$ it equals the zeta series~\eqref{eq:cplus} for $c_+$ with $2$ replaced by $a$; the form above isolates the term $\ell=1$, which is needed for $k=1$.)  For $v\in[0,1]$, $m\ge0$ put
\begin{gather}
 \theta_{k,m}(v):=\sum_{t=0}^m\arctan\bigl(a\sqrt{v+t}\bigr),\qquad
 \log R_k(v):=\frac{v\gamma}2+\sum_{\ell\ge1}\Bigl[\log\frac{1+a\sqrt\ell}{1+a\sqrt{\ell-v}}-\frac v{2\ell}\Bigr],\notag\\
 w_{k,m}(v):=\frac{a}{2\pi}\,\frac{(m+v)\,R_k(v)\,\sin\theta_{k,m}(v)}{\prod_{t=0}^m\sqrt{1+k(v+t)}},\qquad
 \mathsf W_k(v):=\sum_{m\ge0}w_{k,m}(v),\notag\\
 D_k:=\int_0^1k^{-v/2}\,\mathsf W_k(v)\,\dd v.\label{eq:Dk}
\end{gather}
For $k=4$ these are $\theta_m$, $R$, $w_m$, $\mathsf W$ and $D(\log2)$ of Section~\ref{sec:interval-decomposition}.  Finally let
\begin{equation}\label{eq:kappak}
 \kappa_k:=2^{-3/2}\pi^{-1/4}k^{\frac12-\frac1{2k}}\,e^{\frac1k-c_{+,k}}\,D_k,\qquad \kappa_{0,k}:=e^{-c_{A,k}}\kappa_k ,
\end{equation}
so that $\kappa_{0,4}=\kappa_0=2^{-3/4}\pi^{-1/4}e^{1/4-c_A-c_+}D(\log2)$ of Theorem~\ref{thm:A}.

\section{The packet representation for general $k$}\label{sec:packets}

\subsection{Entire function, Abel equation, formal shift equation}

Define $H(w)=\sum\widehat p_nw^n$, $Y(r)=H(\sqrt r)$, $U(r)=Y(r)/(r^{3/2}e(r))$ as in the four-connective reference case.

\emph{Lemma~\ref{lem:entire} ($H$ is entire)} holds: in its proof, multiply the left-hand sides of the first two conditions on $n_\Lambda$ by $\eta$.

\emph{Proposition~\ref{prop:abel-shift} (Abel equations)} holds with the integral terms multiplied by $\eta$:
\begin{equation}\label{eq:AbelU}
 U(r)=\frac1{4\sqrt\pi\,r^{3/2}}+\frac\eta{2\sqrt\pi}\int_0^r\frac{e(v)U(v)}{\sqrt{r-v}}\,\dd v .
\end{equation}
The proof is the same Beta-integral computation; $\eta$ multiplies the double sum, giving~\eqref{eq:phat}.

\begin{lemma}[Formal shift equation; generalizes Lemma~\ref{lem:formal}]\label{lem:shift}
For $r>0$, $U(r)=\sum_su_s\,r^{s-1}/\Gamma(s)$ with $u_{-1/2}=-\frac12$, $u_{m/2}=\frac\eta2\Gamma(\frac{m-1}2)\widehat p_m=\eta\,p_m/2^{m+1}$ ($m\ge2$), the other $u_s$ being $0$.  In $\mathbb C((\varsigma^{-1/2}))$, $\mathcal U(\varsigma):=\sum_su_s\varsigma^{-s}$ satisfies
\begin{equation}\label{eq:shiftk}
 \mathcal U(\varsigma-1)=\bigl(1+a\sqrt\varsigma\bigr)\,\mathcal U(\varsigma)+\frac a2\,\varsigma .
\end{equation}
Consequently, with
\begin{equation}\label{eq:Phijk}
 \Phi^{(j)}_k(\varsigma):=-\frac a2\,\frac{\varsigma-j}{\prod_{i=0}^j\bigl(1+a\sqrt{\varsigma-i}\bigr)},
\end{equation}
one has $u_s=\sum_{0\le j\le2s+1}\varphi^{(j)}_{k,s}$, where $\Phi^{(j)}_k=\sum_s\varphi^{(j)}_{k,s}\varsigma^{-s}$.
\end{lemma}
\begin{proof}
The expansion of $U$ follows from~\eqref{eq:AbelU} exactly as in the four-connective reference case.  Put $z=\frac12\varsigma^{-1/2}$.  Then $\mathcal U(\varsigma)=-\frac1{4z}+\frac\eta2p(z)$, and $\varsigma\mapsto\varsigma-1$ is $z\mapsto\phi(z)$.  Write~\eqref{eq:pk} as $\eta zp(\phi(z))=(1+\eta z)p(z)-C(z)$ and substitute $p=\frac2\eta(\mathcal U+\frac1{4z})$.  The left side becomes $2z\,\mathcal U(\varsigma-1)+\frac12\sqrt{1-4z^2}$.  The right side becomes $(\frac2\eta+2z)\mathcal U(\varsigma)+\frac1{2\eta z}+\frac12\sqrt{1-4z^2}$.  Dividing by $2z$ and using $\frac1{\eta z}=a\sqrt\varsigma$, $\frac1{4\eta z^2}=\frac a2\varsigma$ gives~\eqref{eq:shiftk}.  Iterating $\mathcal U(\varsigma)=(\mathcal U(\varsigma-1)-\frac a2\varsigma)/(1+a\sqrt\varsigma)$ gives the $\Phi^{(j)}_k$, and the coefficient identity follows as in Lemma~\ref{lem:formal}(c).
\end{proof}

\subsection{Analytic structure of $\Phi^{(j)}_k$}

\begin{lemma}[Generalizes Lemma~\ref{lem:Phi-j}]\label{lem:Phik}
Let $L^\pm_{k,t}(v):=(1\pm ia\sqrt{v+t})^{-1}$ and $\mathcal A_{k,J}(u):=\prod_{\ell=0}^{J-1}(1+a\sqrt{u+\ell})$ ($\mathcal A_{k,J}:=1$ for $J\le0$).
\begin{enumerate}[leftmargin=2em,label=(\roman*)]
\item $\Phi^{(j)}_k$ is analytic on $\mathbb C\setminus(-\infty,j]$, $|\Phi^{(j)}_k(\varsigma)|\le\frac a2|\varsigma-j|$, with continuous boundary values on the cut.
\item For $|\varsigma|>j+1$ it has an absolutely convergent expansion in $\varsigma^{-1/2}$, with exponents $s\ge\frac{j-1}2$ and leading term $-\frac12a^{-j}\varsigma^{-(j-1)/2}$.
\item For $x=J-v$, $J\le j$ integer, $v\in(0,1)$, $m:=j-J$:
 \[\Phi^{(j)}_k(x\pm i0)=\frac a2\,\frac{m+v}{\mathcal A_{k,J}(1-v)}\prod_{t=\max(0,-J)}^mL^\pm_{k,t}(v),\qquad \prod_{t\le m}L^\pm_{k,t}(v)=\frac{e^{\mp i\theta_{k,m}(v)}}{\prod_{t\le m}\sqrt{1+k(v+t)}}.\]
\item For real $x\le j$: $|\Phi^{(j)}_k(x\pm i0)|\le\frac a2(j-x)\prod_{i=0}^j(1+k|x-i|)^{-1/2}$.
\item $|\varphi^{(j)}_{k,s}|\le M_{k,j}(j+2)^s$ with $M_{k,j}:=a\,(j+2)\,\beta^{j+1}/\sqrt{(j+2)!}$, where $\beta:=(1-2^{-1/2})^{-1}$.
\end{enumerate}
\end{lemma}
\begin{proof}
(i) $\Re\sqrt{\varsigma-i}\ge0$ gives $|1+a\sqrt{\varsigma-i}|^2=1+2a\Re\sqrt{\varsigma-i}+k|\varsigma-i|\ge1$.  (iv) The same identity gives $|1+a\sqrt y|\ge\sqrt{1+ky}$ for $y\ge0$, and $|1\pm ia\sqrt y|=\sqrt{1+ky}$.  (iii) As in the four-connective reference case, with $1\pm ia\sqrt y=\sqrt{1+ky}\,e^{\pm i\arctan(a\sqrt y)}$.  (ii), (v) In the variable $t=\varsigma^{-1/2}$, $\Phi^{(j)}_k(\varsigma)=g(t):=-\frac a2(1-jt^2)t^{j-1}\prod_{i\le j}(t+a\sqrt{1-it^2})^{-1}$.  The branch points satisfy $|t|^2=1/i$.  A zero of $t+a\sqrt{1-it^2}$ satisfies $t^2=k/(1+ki)$, so $|t|^2=1/(i+1/k)\ge1/(j+1)$ because $k\ge1$.  Hence $g$ is analytic in $0<|t|<(j+1)^{-1/2}$, which gives (ii).  On $|t|=(j+2)^{-1/2}$, $t^{-1}\sqrt{1-it^2}=:\sigma_i$ is a square root of $\varsigma-i$ with $|\varsigma-i|\ge j+2-i\ge2$.  Hence $|t+a\sqrt{1-it^2}|=|t|\,|1+a\sigma_i|\ge|t|(a|\sigma_i|-1)\ge|t|\,|\sigma_i|/\beta$, since $a\ge1$ and $|\sigma_i|\ge\sqrt2$.  Also $|1-jt^2|\le2$, so $|g(t)|\le a|t|^{-2}\beta^{j+1}/\sqrt{(j+2)!}=M_{k,j}$.  Cauchy's estimate gives (v).
\end{proof}
Since $M_{k,j}$ still decays like $\beta^{j}/\sqrt{j!}$, \emph{Proposition~\ref{prop:cut-rep} (Cut representation), Theorem~\ref{thm:exact-U} (Exact convergent representation of $U$) and Corollary~\ref{cor:exact-interval} (Packet representation) hold verbatim}, with $\Phi^{(j)}_k$, $\mathcal A_{k,J}$, $\theta_{k,m}$ and the following data:
\[
 R_{k,j}(v):=j^{-v/2}\frac{\mathcal A_{k,j}}{\mathcal A_{k,j}(1-v)},\qquad \Psi_r(j):=jr-\log\mathcal A_{k,j},\qquad\varphi_r(j,v):=\Psi_r(j)-v\bigl(r-\tfrac12\log j\bigr),
\]
\[
 w_{k,j,m}(v):=\frac a{2\pi}\frac{(m+v)R_{k,j}(v)\sin\theta_{k,m}(v)}{\prod_{t\le m}\sqrt{1+k(v+t)}},\qquad b_{k,m}:=\frac a{2\pi}\frac{m+1}{\prod_{t\le m}\sqrt{1+kt}}.
\]
That is, $U(r)=\int_0^1\sum_{j\ge1}\mathsf W_{k,j}(v)e^{\varphi_r(j,v)}\dd v+E(r)$ with $|E(r)|\le\frac a{2\pi}\sum_{j\ge0}(j/\rho+1/\rho^2)\prod_{i\le j}(1+ki)^{-1/2}$, $\rho=\Re r$.  The identity $e^{xr}/\mathcal A_{k,J}(1-v)=e^{\varphi_r(J,v)}R_{k,J}(v)$ for $x=J-v$ is unchanged.

\subsection{Profile and interpolated phase}

\emph{Profile.}  Now $h_v(t)=\log(1+a\sqrt t)-\log(1+a\sqrt{t-v})=\int_0^v\frac{a\,\dd u}{2\sqrt{t-u}(1+a\sqrt{t-u})}$.  Since $\frac{a}{2\sqrt z(1+a\sqrt z)}=\frac1{2z}-\frac1{2a\,z^{3/2}}+O(|z|^{-2})$, one gets $q_v(t):=h_v(t)-\frac v{2t}=-\frac v{2a\,t^{3/2}}+O(|t|^{-2})$.  Then \emph{Proposition~\ref{prop:Rj-EM} (Uniform Euler--Maclaurin estimate) and Lemma~\ref{lem:packet-majorant} (Uniform packet majorant)} hold with
\[
 \log R_{k,j}(v)=\log R_k(v)+\frac v{a\sqrt j}+O(j^{-1}),\qquad |w_{k,j,m}|\le C_Rb_{k,m}.
\]

\emph{Interpolation.}  Let $f_k(x):=\log(1+\frac1{a\sqrt x})$, $S_k(\xi):=\sum_{\ell\ge1}[f_k(\ell)-f_k(\ell+\xi)]$, and $L_k(\xi):=\xi\log a+\frac12\log\Gamma(\xi+1)+S_k(\xi)$.  Then $L_k(j)=\log\mathcal A_{k,j}$, as in Lemma~\ref{lem:L-basic} (Basic properties).

\begin{lemma}[Generalizes Lemma~\ref{lem:L-sector}]\label{lem:Lsector}
Uniformly on $\mathcal S'=\{|\arg\xi|\le\pi/3,\ |\xi|\ge1\}$,
\[
 L_k(\xi)=\xi\log a+\tfrac12\log\Gamma(\xi+1)+\tfrac2a\sqrt\xi-\tfrac1{2k}\log\xi+c_{+,k}+c_{1,k}\,\xi^{-1/2}+O(|\xi|^{-1}),\qquad c_{1,k}:=\frac1{2a}-\frac2{3a^3}.
\]
\end{lemma}
\begin{proof}
With $u=\frac1{a\sqrt x}$ ($\Re u>0$, $|u|\le1$ for $\Re x>0$, $|x|\ge1$), $f_k=u-\frac{u^2}2+\frac{u^3}3+f_4$ with $|f_4|\le C|u|^4$.  (The function $\log(1+u)-u+u^2/2-u^3/3$ is analytic near $\{|u|\le1,\ \Re u\ge0\}$ and vanishes to order $4$ at $0$.)  As in the four-connective reference case,
\[
 S_k(\xi)=\tfrac1a\bigl[\zeta(\tfrac12)-\zeta(\tfrac12,1+\xi)\bigr]-\tfrac1{2k}\bigl[\psi(\xi+1)+\gamma\bigr]+\tfrac1{3a^3}\bigl[\zeta(\tfrac32)-\zeta(\tfrac32,1+\xi)\bigr]+\sum_\ell\bigl[f_4(\ell)-f_4(\ell+\xi)\bigr].
\]
Use $-\zeta(\frac12,1+\xi)=2\sqrt\xi+\frac12\xi^{-1/2}+O(|\xi|^{-3/2})$, $-\zeta(\frac32,1+\xi)=-2\xi^{-1/2}+O(|\xi|^{-3/2})$ and $\psi(\xi+1)=\log\xi+O(|\xi|^{-1})$.  The coefficient of $\xi^{-1/2}$ is $\frac1{2a}-\frac2{3a^3}$.  The constant is $c_{+,k}=\frac{\zeta(1/2)}a-\frac\gamma{2k}+\frac{\zeta(3/2)}{3a^3}+\sum_\ell f_4(\ell)$.  Expanding $f_4(\ell)$ in powers of $u_\ell$ for $\ell\ge2$ (where $|u_\ell|\le2^{-1/2}$) and keeping $\ell=1$ apart gives~\eqref{eq:cplus-k}.
\end{proof}
For $k=4$: $c_{1,4}=\frac14-\frac1{12}=\frac16$, as in the four-connective reference case.

\begin{proposition}[Phase derivatives; generalizes Proposition~\ref{prop:phase-derivatives}]\label{prop:deriv}
Uniformly for $\xi\in\mathcal S$ and $v\in[0,1]$,
\begin{align*}
 \partial_\xi\varphi_r&=r-\log a-\tfrac12\log\xi-\frac1{a\sqrt\xi}+\frac{2v-1+2/k}{4\xi}+O(|\xi|^{-3/2}),\\
 \partial_\xi^2\varphi_r&=-\frac1{2\xi}+\frac1{2a\,\xi^{3/2}}+O(|\xi|^{-2}),\qquad
 \partial^3_\xi\varphi_r=\frac1{2\xi^2}+O(|\xi|^{-5/2}),\\
 |\partial_\xi^m\varphi_r|&\le C_m|\xi|^{1-m}\quad(m\ge2).
\end{align*}
\end{proposition}
\begin{proof}
Differentiate Lemma~\ref{lem:Lsector} using Lemma~\ref{lem:cauchy} (Cauchy estimates).  We get $L_k'=\log a+\frac12\psi(\xi+1)+\frac1{a\sqrt\xi}-\frac1{2k\xi}+O(|\xi|^{-3/2})$ and $\frac12\psi(\xi+1)=\frac12\log\xi+\frac1{4\xi}+O(|\xi|^{-2})$.  Then add $\frac v{2\xi}$: $-\frac14+\frac1{2k}+\frac v2=\frac{2v-1+2/k}4$.
\end{proof}

\subsection{The saddle point}\label{sec:saddle}

Now let $\mu_r:=e(r)^2/k=(1-s)^2/(ks^2)$, so that $\sqrt{\mu_r}=e(r)/a$.

\begin{proposition}[Real saddle; generalizes Proposition~\ref{prop:saddle-control}]\label{prop:saddle}
For real $r\ge r_0(k)$ and $|\beta|\le2$,
\[
 \partial_\xi\varphi_r(\mu_r+\beta,v)=\frac k4\,s^2\,(2v-1-2\beta)+O(s^3),
\]
so the unique critical point is $\nu_v(r)=\mu_r+v-\frac12+O(s)$.  Moreover $-\partial_\xi^2\varphi_r(\nu_v,v)=\frac k2s^2(1+s+O(s^2))$ and $\varphi_r(\nu_v,v)=\Psi_r(\mu_r)-v\log a-vs+O(s^2)$.  Items (i) and (vi) of Proposition~\ref{prop:saddle-control} hold with constants multiplied by powers of $k$ (for instance $\frac k4s^2\le-\partial_\xi^2\varphi_r\le\frac{5k}4s^2$ on $I_r$).
\end{proposition}
\begin{proof}
Since $1/\mu_r=ks^2+O(s^3)$ and $r-\log a-\frac12\log\mu_r=-\log(1-s)$, the first term contributes $r-\log a-\frac12\log(\mu_r+\beta)=s+\frac{s^2}2-\frac k2\beta s^2+O(s^3)$.  Next, $-\frac1{a\sqrt{\mu_r+\beta}}=-\frac s{1-s}+O(s^3)=-s-s^2+O(s^3)$ and $\frac{2v-1+2/k}{4(\mu_r+\beta)}=\frac{(2v-1)k+2}4s^2+O(s^3)$.  The terms in $s$ cancel, and the coefficient of $s^2$ is $\frac12-\frac k2\beta-1+\frac{(2v-1)k}4+\frac12=\frac k4(2v-1-2\beta)$.  For the curvature, $\frac1{2\nu}=\frac k2s^2(1+2s)+O(s^4)$ and $\frac1{2a\nu^{3/2}}=\frac k2s^3+O(s^4)$.  For the phase, $r-\frac12\log\nu_v=\log a-\log(1-s)+O(s^2)=\log a+s+O(s^2)$, and $\Psi_r(\nu_v)-\Psi_r(\mu_r)=O(s^2)$ since $\Psi_r'=O(s^2)$ there.
\end{proof}

\begin{proposition}[Merged Gaussian prefactor; generalizes Proposition~\ref{prop:merged-prefactor}]\label{prop:merged}
Let $r=x+iy$, $x\ge x_0(k)$, $|y|\le x^2e^{-x}$, and $|\beta|\le2$.  Then
\begin{align*}
 \Psi_r(\mu_r+\beta)&=\frac{e^{2r}}{2k}-\frac2ke^r+\Bigl(\frac1k-\frac12\Bigr)r+\frac1k-\frac14\log(2\pi)+\Bigl(\frac14-\frac1{2k}\Bigr)\log k-c_{+,k}+O(|s|^2),\\
 -\partial_\xi^2\Psi_r(\mu_r+\beta)&=\frac k2s^2\bigl(1+s+O(|s|^2)\bigr),
\end{align*}
and consequently
\begin{gather}
 e^{\Psi_r(\mu_r+\beta)}\sqrt{\frac{2\pi}{-\partial_\xi^2\Psi_r(\mu_r+\beta)}}=\mathfrak P_k(r)\bigl(1+O(|s|^2)\bigr),\notag\\
 \mathfrak P_k(r):=2^{3/4}\pi^{1/4}k^{-\frac14-\frac1{2k}}e^{\frac1k-c_{+,k}}\,e(r)^{1/2}\,e^{E_k(r)}.\label{eq:Pk}
\end{gather}
For $k=4$, $\mathfrak P_4=\mathfrak P$ of the four-connective reference case.
\end{proposition}
\begin{proof}
We use Lemma~\ref{lem:Lsector} and Stirling's formula, $\frac12\log\Gamma(\mu+1)=\frac12(\mu\log\mu-\mu+\frac12\log(2\pi\mu))+O(|\mu|^{-1})$, with $\mu=\mu_r$.  Since $\mu\log a+\frac12\mu\log\mu=\mu\log e(r)$, we have $\mu r-\mu\log a-\frac12\mu\log\mu=-\mu\log(1-s)$.  Since $\log\mu=2\log e(r)-\log k$, we have $-\frac14\log(2\pi\mu)+\frac1{2k}\log\mu=-\frac14\log(2\pi)+(\frac1k-\frac12)\log e(r)+(\frac14-\frac1{2k})\log k$.  Finally $\frac2a\sqrt\mu=\frac2ke(r)$ and $c_{1,k}\mu^{-1/2}=c_{1,k}a\,s/(1-s)$.  Hence
\begin{multline*}
 \Psi_r(\mu)=-\mu\log(1-s)+\tfrac\mu2-\tfrac2ke(r)+\bigl(\tfrac1k-\tfrac12\bigr)\log e(r)\\
 -\tfrac14\log(2\pi)+\bigl(\tfrac14-\tfrac1{2k}\bigr)\log k-c_{+,k}-c_{1,k}a\,s+O(s^2).
\end{multline*}
Expand in $s$, using $\mu=(1-s)^2/(ks^2)$:
\begin{itemize}[leftmargin=2em]
\item $-\mu\log(1-s)=\frac1k\bigl(\frac1s-\frac32+\frac s3\bigr)+O(s^2)$;
\item $\frac\mu2=\frac1{2k}\bigl(\frac1{s^2}-\frac2s+1\bigr)$ and $-\frac2ke(r)=-\frac2k\bigl(\frac1s-1\bigr)$;
\item $(\frac1k-\frac12)\log e(r)=(\frac1k-\frac12)(r-s)+O(s^2)$.
\end{itemize}
The terms in $s^{-2}$ give $\frac{e^{2r}}{2k}$, those in $s^{-1}$ give $-\frac2ke^r$, and the constants give $-\frac3{2k}+\frac1{2k}+\frac2k=\frac1k$.  The terms in $s$ cancel exactly:
\[
 \frac1{3k}-\Bigl(\frac1k-\frac12\Bigr)-a\Bigl(\frac1{2a}-\frac2{3a^3}\Bigr)=\frac1{3k}-\frac1k+\frac12-\frac12+\frac2{3k}=0 .
\]
The curvature is Proposition~\ref{prop:saddle} with $v=0$, and $\sqrt{2\pi/(\frac k2s^2(1+s))}=\frac{2\sqrt\pi}ae^r(1-\frac s2+O(s^2))$.  In the product, $e^{(\frac1k-\frac12)r}e^r(1-\frac s2)=e^{r/k}e(r)^{1/2}(1+O(s^2))$.  The constants combine to $\frac{2\sqrt\pi}a(2\pi)^{-1/4}k^{\frac14-\frac1{2k}}=2^{3/4}\pi^{1/4}k^{-\frac14-\frac1{2k}}$.  The shift $\beta$ and complex $r$ are handled exactly as in the four-connective reference case.
\end{proof}

\begin{theorem}[Packet asymptotics; generalizes Theorem~\ref{thm:H1}]\label{thm:H1k}
There are $x_0,C$ (depending on $k$) such that for $r=x+iy$ with $x\ge x_0$ and $|y|\le x^2e^{-x}$,
\[
 U(r)=\mathfrak P_k(r)\bigl(D_k+\eta_1(r)\bigr),\qquad|\eta_1(r)|\le Ce^{-2x}.
\]
This statement does not assume $D_k\ne0$.
\end{theorem}
\begin{proof}
The proof of Theorem~\ref{thm:H1} applies with the following changes.
\begin{itemize}[leftmargin=2em]
\item $\mu_x=e(x)^2/k$.  Lemma~\ref{lem:strip} (The phase on a strip) holds with (b) replaced by $\Re\partial_\xi^2\varphi_r\le-\frac k4e^{-2x}$.  Consequently the decay along $\Gamma_c$ in Step~4 becomes $-\frac k8e^{-2x}u^2$; with $\sigma_x:=\sqrt{2/k}\,e(x)$ one keeps $T=\sqrt{12x}$.
\item The drop of Proposition~\ref{prop:saddle-control}(vi) on the vertical sides is $\ge c_ke^{2x}$, still much larger than the loss $Ce^x$ of Lemma~\ref{lem:strip}(c).
\item In Step~2 the complex saddle is $\xi_c=\mu+v-\frac12+O(|s|)$ by Rouch\'e, comparing with $\frac k4s^2(2v-1-2\beta)$.  At $\xi_c$, the amplitude is $\delta_v(\xi_c)=\frac v{a\sqrt{\xi_c}}+O(|s|^2)=vs+O(|s|^2)$, by Lemma~\ref{lem:hol-amplitude} (Holomorphic amplitude) with the profile expansion above.  The phase is $\varphi_r(\xi_c,v)=\Psi_r(\mu)-v\log a-vs+O(|s|^2)$.  The terms $\pm vs$ cancel, and $e^{-v\log a}=k^{-v/2}$.  With Proposition~\ref{prop:merged}, the main-term identity of Step~2 becomes $\mathfrak P_k(r)\bigl(k^{-v/2}\mathsf W_k(v)+O(|s|^2)\bigr)$.
\end{itemize}
Integration over $v$ gives $\int_0^1k^{-v/2}\mathsf W_k=D_k$.  Nowhere in this proof is $D_k\neq0$ (or $\mathsf W_k\ne0$) used: all errors are compared with $|\mathfrak P_k(r)|$, as in the four-connective reference case.
\end{proof}

\section{Proof of Theorem~\ref{thm:Dpos}: positivity of $D_k$ without computation}\label{sec:Dpos}

The idea is to bound $p_n$ from below directly on the recurrence, and to transport this bound to $U$ by an elementary Laplace-type estimate on the positive power series $H$.

\subsection{The weights do not depend on $k$}

Let $n$ be large, $r=r_{k,n}$, $m=n-1-2j$, $J=2j+1$, and
\[
 W_{n,j}:=\eta\,G_{n,j}\frac{\widehat B_{k,m}}{\widehat B_{k,n}},\qquad \pi_j:=\frac{r^j}{j!\,e(r)}\quad(j\ge1),
\]
so that $(\pi_j)_{j\ge1}$ is the Poisson$(r)$ law conditioned on $j\ge1$.  Then $x_n:=\widehat p_n/\widehat B_{k,n}$ satisfies, by~\eqref{eq:phat},
\begin{equation}\label{eq:xrec}
 x_n=\frac{\widehat q_n}{\widehat B_{k,n}}+\sum_{j\ge1}W_{n,j}\,x_{n-1-2j}.
\end{equation}

\begin{lemma}\label{lem:Wpi}
With $y=m/2$,
\[
 \frac{W_{n,j}}{\pi_j}=\frac{\sqrt{2n}}2\cdot\frac{\Gamma(y-\frac12)}{\Gamma(y)}\cdot\frac{\widehat B_{k,m}}{\widehat B_{k,n}}\,r^{-J/2}.
\]
This is the same expression as for $k=4$, with $r=r_{k,n}$ and $\widehat B_{k,\cdot}$ in place of $r_n$ and $\widehat B_\cdot$.
\end{lemma}
\begin{proof}
$W_{n,j}/\pi_j=\eta\,e(r)\,r^{-j}j!\,G_{n,j}\widehat B_{k,m}/\widehat B_{k,n}$ and $j!G_{n,j}=\frac12\Gamma(y-\frac12)/\Gamma(y)$.  By~\eqref{eq:Fkr}, $e(r)^2=kn/(2r)$, hence $\eta\,e(r)=\frac2{\sqrt k}\sqrt{\frac{kn}{2r}}=\sqrt{\frac{2n}r}$, and $\sqrt{2n/r}\,r^{-j}=\sqrt{2n}\,r^{-J/2}$.
\end{proof}

Lemmas~\ref{lem:gamma-explicit} (Explicit Gamma ratio) and~\ref{lem:Bhat-explicit} (Explicit ratios of $\widehat B$) only use the concavity of $\ell$ and Lemma~\ref{lem:r-basic}, which hold for $r_k$.  Therefore the lower half of Lemma~\ref{lem:weights-explicit} (Explicit weight bounds) holds verbatim.  For any integer $K\ge30$ with $r/(K+2)\le\frac12$, $j_{\max}:=2K+1\le0.05n$ and $m_{\min}:=n-j_{\max}\ge500$,
\begin{equation}\label{eq:lowerW}
 \sum_{j=1}^KW_{n,j}\ge1-\delta_n^-,\qquad \delta_n^-:=\mathcal T_0-\mathbb E[P^-]+\frac{\mathcal T_1+2\mathcal T_0}{2n},
\end{equation}
with $P^-$, $\mathcal T_p$ as in Lemma~\ref{lem:weights-explicit}.  These are explicit functions of $n$, $r$, $K$ and $r_{k,m_{\min}}$.

\begin{lemma}[Asymptotic sign of $\delta_n^-$]\label{lem:sign}
Take $K=K_n:=\lceil3r_{k,n}^2\rceil$.  Then $2(2r+1)\,n\,\delta_n^-\to-1$ as $n\to\infty$.  In particular there is $n_1(k)$ with $\delta_n^-<0$ for $n\ge n_1(k)$.
\end{lemma}
\begin{proof}
With $\bar\tau=(1-e^{-r})^{-1}$ and $1+\varepsilon:=\frac{n(2r+1)}{m_{\min}(2r_{k,m_{\min}}+1)}$, the exact computation in the proof of Lemma~\ref{lem:tail-E}(b) gives
\[
 2(2r+1)\,n\,\delta_n^-=-1+4r(\bar\tau-1)+\frac\varepsilon2\,\mathbb E[J^2+J]+2(2r+1)\Bigl(n\mathcal T_0+\frac{\mathcal T_1+2\mathcal T_0}2\Bigr).
\]
This identity uses only the conditioned Poisson moments, so it holds for every $k$.  Now $4r(\bar\tau-1)=O(re^{-r})$.  Next, $xr_k'(x)\le\frac12$ gives $r-r_{k,m_{\min}}\le j_{\max}/(2m_{\min})$, so $\varepsilon=O(j_{\max}/n)=O(r^2/n)$ and $\varepsilon\,\mathbb E[J^2+J]=O(r^4/n)$.  Finally $\mathcal T_p\le C\,(K+1)^p\bigl(\frac{er}{K+1}\bigr)^{K+1}\le C r^{2p}(e/(3r))^{3r^2}$ while $n\le2re^{2r}$, so the last term is $O\bigl(r^{6}e^{2r}(e/(3r))^{3r^2}\bigr)$.  All three error terms tend to $0$.  The hypotheses $K\ge30$, $r/(K+2)\le\frac12$, $j_{\max}\le0.05n$ and $m_{\min}\ge500$ hold for $n$ large.
\end{proof}

\begin{proposition}\label{prop:liminf}
For every $k\ge1$, $\displaystyle\liminf_{n\to\infty}\frac{\widehat p_n}{\widehat B_{k,n}}>0$.
\end{proposition}
\begin{proof}
Let $n_1\ge n_1(k)$ be such that Lemma~\ref{lem:sign} applies for all $n\ge n_1$, and let $M_0:=\min_{n\ge n_1}(n-1-2K_n)$.  This minimum exists and is $\ge500$, because $n-1-2K_n\ge0.95n$ for $n\ge n_1$ ($n_1$ large).  Put $c:=\min\{x_m:M_0\le m\le n_1\}$.  Then $c>0$, since $p_m>0$ for $m\ge4$.  We show $x_n\ge c$ for all $n\ge M_0$ by strong induction.  For $n\le n_1$ this holds by definition.  For $n>n_1$, all terms of~\eqref{eq:xrec} are nonnegative, so
\[
 x_n\ge\sum_{j=1}^{K_n}W_{n,j}x_{n-1-2j}\ge(1-\delta_n^-)\min_{n-1-2K_n\le m\le n-3}x_m\ge c,
\]
because $\delta_n^-<0$ and the window lies in $[M_0,n-1]$.
\end{proof}

\subsection{From coefficients to the generating function}

\begin{lemma}\label{lem:Hlower}
If $\widehat p_n\ge c\,\widehat B_{k,n}$ for all $n\ge n_2$, then there is $c'>0$ such that, for all large real $x$,
\[
 H(\sqrt x)\ge c'\,x^{3/2}e^{3x/2}\,e^{E_k(x)} .
\]
\end{lemma}
\begin{proof}
For real $t\ge3$ put $\varphi(t):=\log A_{k,t}+\frac t2\log x$ (with $A_{k,t}$ defined by the same integral).  Then $\varphi'(t)=\frac12(\log x-\log r_k(t))$ and $\varphi''=-\frac12\ell'<0$.  So $\varphi$ is concave, with maximum at $t^*:=F_k(x)$.  By Lemma~\ref{lem:Ak}, $\varphi(t^*)=E_k(x)+c_{A,k}$.  For $t^*/2\le u\le t^*$, Lemma~\ref{lem:r-basic}(i) gives
\[
 \varphi'(u)=\tfrac12(\ell(t^*)-\ell(u))\le\tfrac12\ell'(u)(t^*-u)\le\frac{t^*-u}{2u(2r_k(u)+1)}\le\frac{t^*-u}{t^*(2r_k(t^*/2)+1)} .
\]
Let $w:=\sqrt{t^*x}$.  For $x$ large, $t^*-w\ge t^*/2$ and $r_k(t^*/2)\ge x-1$, since $F_k(x-1)\le e^{-2}F_k(x)(1+o(1))<t^*/2$.  So for every $t\in[t^*-w,t^*]$,
\[
 \varphi(t)\ge\varphi(t^*)-\frac{w^2}{2t^*(2x-1)}\ge E_k(x)+c_{A,k}-1 .
\]
All coefficients of $H$ are nonnegative, and $\widehat B_{k,n}x^{n/2}=(nr_{k,n})^{1/4}e^{\varphi(n)}$.  The window contains at least $w-1$ integers, each with $nr_{k,n}\ge\frac{t^*}2(x-1)$.  Hence
\[
 H(\sqrt x)\ge c\sum_{t^*-w\le n\le t^*}\widehat B_{k,n}x^{n/2}\ge c\,(w-1)\Bigl(\frac{t^*(x-1)}2\Bigr)^{1/4}e^{E_k(x)+c_{A,k}-1}.
\]
Since $t^*=\frac2kxe(x)^2$, we have $w\asymp_kxe^x$ and $(t^*x)^{1/4}\asymp_kx^{1/2}e^{x/2}$, which gives the claim.
\end{proof}

\begin{proof}[Proof of Theorem~\ref{thm:Dpos}]
By Proposition~\ref{prop:liminf} and Lemma~\ref{lem:Hlower}, $U(x)=H(\sqrt x)/(x^{3/2}e(x))\ge c''e^{x/2}e^{E_k(x)}$ for large real $x$.  By~\eqref{eq:Pk}, $\mathfrak P_k(x)\asymp_ke(x)^{1/2}e^{E_k(x)}$.  So $U(x)/\mathfrak P_k(x)\ge c'''>0$ for large $x$.  On the other hand, by Theorem~\ref{thm:H1k} with $y=0$ (which does not use $D_k\ne0$), $U(x)/\mathfrak P_k(x)=D_k+O(e^{-2x})$.  Hence $D_k\ge c'''>0$.
\end{proof}

\begin{remark}[The case $k=4$]
For $k=4$ this gives a proof of $D(\log2)>0$ without the computer-assisted Proposition~\ref{prop:certified-D}.  The latter is then only needed for the numerical enclosure of $\kappa_0$.  The ingredients are Lemma~\ref{lem:weights-explicit} (lower half), the asymptotic sign of $\delta_n^-$ and the real-axis case of Theorem~\ref{thm:H1}.  The script of Appendix~C of the four-connective reference case already exhibits this sign numerically ($m_n$ stays $\ge0.0772$).
\end{remark}

\begin{remark}
The argument gives no explicit lower bound for $D_k$, but it is consistent with the certified enclosures of Table~\ref{tab:kappa}, obtained by the script of Appendix~\ref{app:script-Dk} (which generalizes Appendix~\ref{app:script}).
\end{remark}

\section{Proof of Theorem~\ref{thm:Ak}}\label{sec:Ak}

With $D_k>0$, put $\mathfrak U_k:=D_k\mathfrak P_k$.  Then $U=\mathfrak U_k(1+O(e^{-2x}))$ in the thin sector, and \emph{Lemma~\ref{lem:logH} (Real axis)} becomes
\[
 \bigl|\log H(\sqrt x)-\widetilde F_k(x)\bigr|\le C_Hx\quad(x\ge1),\qquad \widetilde F_k(x):=\frac{e^{2x}}{2k}-\frac2ke^x .
\]

\paragraph{Away from the real axis.}  The three estimates of Sections~\ref{sec:H1}--\ref{sec:H2} hold with $k$-dependent constants.
\begin{itemize}[leftmargin=2em]
\item \emph{Lemma~\ref{lem:abel-ray} (Abel-ray decay).}  The ray identity carries the factor $\eta$: $H(w)=e(w^2)\bigl[\frac1{4\sqrt\pi}+\frac{\eta w}{2\sqrt\pi}\int_0^1H(w\sqrt t)\kappa(t)\dd t\bigr]$, and still $a(s)+\mu_s([0,1])=1$.  Take $\Delta_u:=C_1k\,ue^{-2u}$.  Then $\widetilde F_k(u)-\widetilde F_k(u-\Delta_u)\ge\frac1ke^{2u}\Delta_u(1-\Delta_u)-\frac2ke^u\Delta_u\ge\frac{C_1u}5$ for large $u$, and the normalisation factor of $\mu_u$ is $\le\eta\sqrt\pi u^{1/2}e^u\le e^{2u}$.  With $C_1:=10C_H+60$, the concentration bound $\log\mu_u([0,1-\Delta_u/u])\le-10u$ follows as in the four-connective reference case.  The small forcing is $a(u)\le e^{-e^{2u}/(5k)}$.  The number of iterations is $\ge e^{2(s-1)}/(2C_1k(s-1))$.  The conclusion $|H(\sqrt se^{i\theta})|\le2e^{-4s}H(\sqrt s)$ for $1-\cos2\theta\ge e^{-s/2}$, $s\ge s_0(k)$, is unchanged.
\item \emph{Lemma~\ref{lem:intermediate} (Intermediate arcs).}  The same computation gives $\log\frac{|H(w)|}{H(\sqrt\rho)}\le-\frac1{5k}e^{2\rho}\min(\rho\delta,1)+C\rho\le-c_k\rho^2$ for $\theta_0\le|\theta|\le\pi/6$.
\item \emph{Proposition~\ref{prop:energy} and Theorem~\ref{thm:H2} (Negative direction).}  Now $\beta_\theta=\frac\eta2e^{i\theta}e(\sigma e^{2i\theta})$, so $\varpi=-\Re(1/\beta_\theta)\ge\frac{2\cos(5/8)}{\eta\,|e(\sigma e^{2i\vartheta})|}\ge\frac1{\eta\,e(\sigma)}$.  Lemma~\ref{lem:abel-positive} (Positivity of the Abel form) is unchanged.  The bound $|H(\sqrt\rho e^{i\theta})|\le C\rho^{3/2}e^{2\rho}$ for $|\theta-\pi|\le\theta_1(\rho)/2$ follows, and with it Theorem~\ref{thm:H2}.
\end{itemize}

\paragraph{Coefficient extraction (generalizes Theorem~\ref{thm:conversion}).}  Let $\rho:=r_{k,n}$ and $g(r):=r^{3/2}e(r)\mathfrak U_k(r)$, so $\log g=\mathrm{const}+E_k(r)+\frac32\log e(r)+\frac32\log r$.  Since $E_k'=e(r)^2/k$,
\[
 \varkappa_1=2\rho\,\partial_\rho\log g=\frac{2\rho}ke(\rho)^2+3\rho\frac{e^\rho}{e(\rho)}+3=n+\delta_n,\qquad\delta_n=3\rho+3+O(\rho e^{-\rho}),
\]
which is why $\rho=r_{k,n}$ is the right radius.  Furthermore
\[
 b=\varkappa_2=\frac{4\rho}ke(\rho)^2+\frac{8\rho^2}ke(\rho)e^\rho+O(\rho)=\frac{8\rho^2}ke^{2\rho}\Bigl(1+\frac1{2\rho}\Bigr)\Bigl(1-\frac{\rho+1}{\rho+\frac12}e^{-\rho}+O(e^{-2\rho})\Bigr),
\]
and $|\varkappa_m|\le C_m\rho^me^{2\rho}$.  The arcs and the central Laplace estimate are as in the four-connective reference case.  The only property used is $b\theta_0^2\asymp_k\rho^3\to\infty$ with $\theta_0=\rho^{1/2}e^{-\rho}$, and every ratio listed there is $O(e^{-2\rho})$.  This gives $\widehat p_n=g(\rho)\rho^{-n/2}(2\pi b)^{-1/2}(1+O(e^{-2\rho}))$.  Now
\[
 \sqrt{2\pi b}=4\sqrt{\pi/k}\,\rho e^\rho\Bigl(1+\frac1{2\rho}\Bigr)^{1/2}\Bigl(1-\frac{\rho+1}{2\rho+1}e^{-\rho}+O(e^{-2\rho})\Bigr).
\]
Moreover $\rho^{-n/2}e^{E_k(\rho)}=A_{k,n}e^{-c_{A,k}}$ (Lemma~\ref{lem:Ak}) and $(n\rho)^{1/4}=(2/k)^{1/4}\rho^{1/2}e(\rho)^{1/2}$.  Collecting,
\begin{multline*}
 \frac{\widehat p_n}{\widehat B_{k,n}}=\frac{D_k\,2^{3/4}\pi^{1/4}k^{-\frac14-\frac1{2k}}e^{\frac1k-c_{+,k}}\sqrt k\,(k/2)^{1/4}}{4\sqrt\pi}\,e^{-c_{A,k}}\\
 \times\frac{e(\rho)}{e^\rho}\Bigl(1+\frac1{2\rho}\Bigr)^{-1/2}\Bigl(1+\frac{\rho+1}{2\rho+1}e^{-\rho}+O(e^{-2\rho})\Bigr).
\end{multline*}
The numerical prefactor equals $2^{-3/2}\pi^{-1/4}k^{\frac12-\frac1{2k}}e^{\frac1k-c_{+,k}}D_k=\kappa_k$.  Finally $\frac{e(\rho)}{e^\rho}\bigl(1+\frac{\rho+1}{2\rho+1}e^{-\rho}\bigr)=1-\frac\rho{2\rho+1}e^{-\rho}+O(e^{-2\rho})$.  This proves Theorem~\ref{thm:Ak}.  The form with $\mathscr B_{k,n}$ follows from~\eqref{eq:back} and $\mathscr B_{k,n}=\frac2kk^{n/2}e^{-c_{A,k}}B_{k,n}$ (Lemma~\ref{lem:Ak}), and~\eqref{eq:log} from Stirling's formula $\log(2^n\Gamma(\frac{n-1}2))=\frac n2\log\frac{2n}e-\log n+\log(2\sqrt{2\pi})+O(\frac1n)$.  \qed

\begin{remark}[Numerical checks, not used in the proofs]
Table~\ref{tab:check} compares Theorem~\ref{thm:Ak} with the recurrence~\eqref{eq:phat} (computed in floating point up to $n=10^5$), using floating-point values of $D_k$ and $c_{+,k}$.  The column $e^{r}(z_n/\kappa_k-1)$ approaches $-r/(2r+1)$, as predicted.  The exact integers $P_{k,n}$ ($n\le1500$, $k=1,3,9$) agree with $\kappa_k\mathscr B_{k,n}(1+\frac1{2r})^{-1/2}(1-\frac r{2r+1}e^{-r})$ up to a relative error between $0.3e^{-2r}$ and $1.2e^{-2r}$.
\end{remark}

\begin{table}[ht]
\centering\small
\begin{tabular}{rrrcc}
\toprule
$k$ & $n$ & $r_{k,n}$ & $z_n/\kappa_k-1$ & $e^{r}(z_n/\kappa_k-1)$ \quad vs.\quad $-\frac r{2r+1}$\\
\midrule
1 & $10^5$ & 4.6510 & $-4.334\cdot10^{-3}$ & $-0.4537$\quad vs.\quad $-0.4515$\\
2 & $10^5$ & 4.9625 & $-3.193\cdot10^{-3}$ & $-0.4564$\quad vs.\quad $-0.4542$\\
3 & $10^5$ & 5.1459 & $-2.667\cdot10^{-3}$ & $-0.4580$\quad vs.\quad $-0.4557$\\
5 & $10^5$ & 5.3781 & $-2.124\cdot10^{-3}$ & $-0.4600$\quad vs.\quad $-0.4575$\\
9 & $10^5$ & 5.6465 & $-1.632\cdot10^{-3}$ & $-0.4624$\quad vs.\quad $-0.4593$\\
16 & $10^5$ & 5.9105 & $-1.260\cdot10^{-3}$ & $-0.4648$\quad vs.\quad $-0.4610$\\
50 & $10^5$ & 6.4365 & $-7.532\cdot10^{-4}$ & $-0.4702$\quad vs.\quad $-0.4640$\\
\bottomrule
\end{tabular}
\caption{$z_n:=\frac{\widehat p_n}{\widehat B^{\rm expl}_{k,n}}(1+\frac1{2r})^{1/2}$, where $\widehat B^{\rm expl}_{k,n}:=(nr)^{1/4}r^{-n/2}e^{E_k(r)}$.  For $k=4$ the same computation reproduces Table~1 of the four-connective reference case digit for digit.}
\label{tab:check}
\end{table}

\begin{table}[ht]
\centering\small
\begin{tabular}{rlll}
\toprule
$k$ & $c_{+,k}$ & $D_k\in$ & $\kappa_k\in$\\
\midrule
1 & $-1.1333606303$ & $[0.1352120,\ 0.1356024]$ & $[0.3031723,\ 0.3040475]$\\
2 & $-0.9405161126$ & $[0.1174421,\ 0.1177521]$ & $[0.1566236,\ 0.1570370]$\\
3 & $-0.8053305523$ & $[0.1077885,\ 0.1080724]$ & $[0.1289128,\ 0.1292523]$\\
4 & $-0.7130404231$ & $[0.1012724,\ 0.1015425]$ & $[0.1184880,\ 0.1188040]$\\
5 & $-0.6457590330$ & $[0.0964100,\ 0.0966712]$ & $[0.1135498,\ 0.1138574]$\\
6 & $-0.5941197876$ & $[0.0925626,\ 0.0928172]$ & $[0.1109783,\ 0.1112835]$\\
7 & $-0.5529456963$ & $[0.0893980,\ 0.0896475]$ & $[0.1096134,\ 0.1099193]$\\
8 & $-0.5191541818$ & $[0.0867225,\ 0.0869677]$ & $[0.1089316,\ 0.1092396]$\\
9 & $-0.4907909158$ & $[0.0844134,\ 0.0846550]$ & $[0.1086649,\ 0.1089760]$\\
10 & $-0.4665525505$ & $[0.0823882,\ 0.0826268]$ & $[0.1086634,\ 0.1089781]$\\
11 & $-0.4455334825$ & $[0.0805892,\ 0.0808251]$ & $[0.1088376,\ 0.1091561]$\\
12 & $-0.4270829013$ & $[0.0789742,\ 0.0792077]$ & $[0.1091311,\ 0.1094537]$\\
\bottomrule
\end{tabular}
\caption{Certified enclosures (Arb ball arithmetic, script of Appendix~\ref{app:script-Dk}).  Floating-point values: $D_1=0.1354084$, $D_2=0.1175981$, $D_3=0.1079313$, $D_4=0.1014082$, $D_5=0.0965413$, $D_9=0.0845347$, $D_{16}=0.0739334$, $D_{50}=0.0562712$.  For $k=4$, $\kappa_4=e^{c_A}\kappa_0$.}
\label{tab:kappa}
\end{table}

\section{The nonlinear comparison: proof of Theorem~\ref{thm:Bk}}\label{sec:Bk}

The structure of Section~\ref{sec:nonlinear} is unchanged.  The modifications are the following.
\begin{enumerate}[leftmargin=2em]
\item \emph{Lemma~\ref{lem:sub-stochastic} (Sub-stochastic comparison):} $\tau_n-1=\sum_j\omega_{n,j}(\tau_{n-1-2j}-1)+\chi_n$, with $\omega_{n,j}=\eta G_{n,j}\widehat p_{n-1-2j}/\widehat p_n$ and $\chi_n=\frac\eta{p_n}\sum_{j=2}^{n-3}a_ja_{n-1-j}$.
\item \emph{Lemma~\ref{lem:riccati-split} (Riccati inequality):} $\lambda_n=\frac{2\eta}{p_n}\sum_{j\in\{2,4,5,6\}}a_jp_{n-1-j}$ and $\mu_n=\frac\eta{p_n}\sum_{j=7}^{n-8}p_jp_{n-1-j}$, with the normalised $a_j$ (here $a_5=5\eta$).
\item \emph{Lemma~\ref{lem:envelopes} (Envelopes):} the second term of $F_n$ is multiplied by $\eta$.  The bound $\widehat B_{k,n}\ge A_{k,n}\ge r^{-n/2}$ uses $E_k(r)\ge0$ for $r\ge\log4$ and $c_{A,k}>0$.
\item \emph{Lemma~\ref{lem:weights-explicit} (Explicit weight bounds):} by Lemma~\ref{lem:Wpi} the statement is unchanged, except that the last term of $\delta_n^+$ (indices $j>K$) is multiplied by $\eta$.  The truncation $K$ may be chosen per block.  The script uses $K=\max(30,\min(\lceil3r^2\rceil,\lfloor(\lfloor n_1/20\rfloor-1)/2\rfloor))$, which keeps $j_{\max}\le0.05n$ for large $k$.
\item \emph{Lemma~\ref{lem:B-convex} (Log-convexity of $B$)} holds on $[7,\infty)$, where $r_k\ge1$; this is all that is used.
\item \emph{Lemma~\ref{lem:lambda-mu} (Bounds for $\lambda_n$ and $\mu_n$):} the right-hand sides are multiplied by $\eta$.
\item \emph{Lemma~\ref{lem:tail-E} (Tail $n\ge10^{12}$)} is replaced by Lemma~\ref{lem:tailk}.
\end{enumerate}

\begin{lemma}[Tail; generalizes Lemma~\ref{lem:tail-E}]\label{lem:tailk}
Let $X=10^{12}$, $r_*:=r_k(X)$, and assume $r_*\ge12$ and $w_*:=6.1\,k\,r_*/(2e(r_*)^2)\le10^{-3}$ (true for all $k\in\mathcal K$).  Let $n\ge X$, $r=r_{k,n}$ and $K=\lceil3r^2\rceil$.  Put $\eta(r):=(e/(3r))^{3r^2}$ and
\begin{align*}
 \Phi_+(r)&:=\frac{1+e^{-r}}{2(2r+1)}+\frac{re^{-r}}{2(1-e^{-r})}+\frac{5kr}{2e(r)^2}+4r^{3/2}e^{2r}\eta(r),\\
 \Phi_-(r)&:=-1+4.001\,re^{-r}+\frac{17kr^3}{e(r)^2}+4r^{3/2}e^{2r}\eta(r).
\end{align*}
Then:
\begin{enumerate}[leftmargin=2em,label=(\alph*)]
\item $n\delta_n^+\le\Phi_+(r_*)$;
\item $2(2r+1)n\delta_n^-\le\Phi_-(r_*)$;
\item $F_n\le e^{-n}$;
\item for $j\le7$, $\beta_{n,j}\le1.0002\cdot2^{-1-j}(n/2)^{-(j+1)/2}L_k(n)^{(j+1)/2}$, where $L_k(n):=\log(\sqrt{kn/2}+1)\ge r$.
\end{enumerate}
\end{lemma}
\begin{proof}
Identical to Lemma~\ref{lem:tail-E}, with three changes.  First, the relation $n=\frac2kre(r)^2$ gives $\frac{r^2}n=\frac{kr}{2e(r)^2}$ and $\frac{r^4}n=\frac{kr^3}{2e(r)^2}$.  Second, $n\le\frac2kre^{2r}\le2re^{2r}$ accounts for the factor $4$ in the super-exponentially small terms.  Third, $e(r)=\sqrt{kn/(2r)}\le\sqrt{kn/2}$ gives $r\le L_k(n)$.  The numerical constants in the proof of Lemma~\ref{lem:tail-E} only use $r\ge12$ and $w\le10^{-3}$, which give $c_a\le0.2503$, $c_b\le0.751$, $c_c\le0.561$ and $\mathbb E(k+2)^2\le1.5r^2$.  Every term of $\Phi_\pm$ is decreasing in $r$ for $r\ge12$.
\end{proof}
For each $k$, the script checks $\Phi_-(r_*)<0$ (hence $m_n=m_X$ for $n>X$) and $\Phi_+(r_*)\le c_p:=0.025$.  For $k=1$, $r_*=12.2175\ldots$, $\Phi_+(r_*)\le0.01969$ and $\Phi_-(r_*)\le-0.99975$.  The remainder of the proof of Theorem~\ref{thm:nonlinear} is unchanged.

\begin{proof}[Proof of Theorem~\ref{thm:Bk}]
For each $k\in\mathcal K$, the script of Appendix~\ref{app:script-Bk} carries out the three parts of the proof of Theorem~\ref{thm:nonlinear} with the modifications above: exact integers $N_{k,n},P_{k,n}$ for $n\le2000$, ball-arithmetic blocks for $2000<n\le10^{12}$, and the analytic tail of Lemma~\ref{lem:tailk}.  It ends by checking the Riccati criterion $T_N\Lambda\sum_{n>N}\mu_n<1$ and prints $C_k$.  All runs succeed; the constants are collected in Table~\ref{tab:Ck}.  For $k=4$ the script reproduces exactly the output of Appendix~\ref{app:script-E}.
\end{proof}

\begin{table}[p]
\centering\scriptsize
\setlength{\tabcolsep}{4pt}
\resizebox{\textwidth}{!}{%
\begin{tabular}{rll|rll|rll|rll}
\toprule
$k$ & $T_{2000}$ & $C_k$ & $k$ & $T_{2000}$ & $C_k$ & $k$ & $T_{2000}$ & $C_k$ & $k$ & $T_{2000}$ & $C_k$\\
\midrule
1 & 1.8980 & 3.9687 & 27 & 1.2712 & 1.5766 & 53 & 1.2500 & 1.4805 & 79 & 1.2500 & 1.4475\\
2 & 1.7060 & 2.9886 & 28 & 1.2667 & 1.5667 & 54 & 1.2500 & 1.4788 & 80 & 1.2500 & 1.4466\\
3 & 1.6110 & 2.6035 & 29 & 1.2623 & 1.5571 & 55 & 1.2500 & 1.4772 & 81 & 1.2500 & 1.4456\\
4 & 1.5505 & 2.3851 & 30 & 1.2581 & 1.5480 & 56 & 1.2500 & 1.4756 & 82 & 1.2500 & 1.4447\\
5 & 1.5072 & 2.2402 & 31 & 1.2540 & 1.5392 & 57 & 1.2500 & 1.4740 & 83 & 1.2500 & 1.4438\\
6 & 1.4741 & 2.1351 & 32 & 1.2500 & 1.5308 & 58 & 1.2500 & 1.4725 & 84 & 1.2500 & 1.4429\\
7 & 1.4477 & 2.0544 & 33 & 1.2500 & 1.5274 & 59 & 1.2500 & 1.4711 & 85 & 1.2500 & 1.4420\\
8 & 1.4258 & 1.9899 & 34 & 1.2500 & 1.5242 & 60 & 1.2500 & 1.4696 & 86 & 1.2500 & 1.4412\\
9 & 1.4073 & 1.9368 & 35 & 1.2500 & 1.5211 & 61 & 1.2500 & 1.4682 & 87 & 1.2500 & 1.4403\\
10 & 1.3913 & 1.8921 & 36 & 1.2500 & 1.5181 & 62 & 1.2500 & 1.4669 & 88 & 1.2500 & 1.4395\\
11 & 1.3774 & 1.8537 & 37 & 1.2500 & 1.5152 & 63 & 1.2500 & 1.4655 & 89 & 1.2500 & 1.4387\\
12 & 1.3650 & 1.8204 & 38 & 1.2500 & 1.5124 & 64 & 1.2500 & 1.4642 & 90 & 1.2500 & 1.4379\\
13 & 1.3556 & 1.7932 & 39 & 1.2500 & 1.5098 & 65 & 1.2500 & 1.4629 & 91 & 1.2500 & 1.4371\\
14 & 1.3479 & 1.7699 & 40 & 1.2500 & 1.5072 & 66 & 1.2500 & 1.4617 & 92 & 1.2500 & 1.4363\\
15 & 1.3405 & 1.7485 & 41 & 1.2500 & 1.5047 & 67 & 1.2500 & 1.4605 & 93 & 1.2500 & 1.4355\\
16 & 1.3334 & 1.7287 & 42 & 1.2500 & 1.5023 & 68 & 1.2500 & 1.4593 & 94 & 1.2500 & 1.4348\\
17 & 1.3266 & 1.7103 & 43 & 1.2500 & 1.5000 & 69 & 1.2500 & 1.4581 & 95 & 1.2500 & 1.4340\\
18 & 1.3201 & 1.6932 & 44 & 1.2500 & 1.4978 & 70 & 1.2500 & 1.4569 & 96 & 1.2500 & 1.4333\\
19 & 1.3138 & 1.6771 & 45 & 1.2500 & 1.4956 & 71 & 1.2500 & 1.4558 & 97 & 1.2500 & 1.4325\\
20 & 1.3077 & 1.6620 & 46 & 1.2500 & 1.4935 & 72 & 1.2500 & 1.4547 & 98 & 1.2500 & 1.4318\\
21 & 1.3019 & 1.6478 & 47 & 1.2500 & 1.4915 & 73 & 1.2500 & 1.4536 & 99 & 1.2500 & 1.4311\\
22 & 1.2963 & 1.6343 & 48 & 1.2500 & 1.4895 & 74 & 1.2500 & 1.4525 & 100 & 1.2500 & 1.4304\\
23 & 1.2910 & 1.6216 & 49 & 1.2500 & 1.4876 & 75 & 1.2500 & 1.4515 & 200 & 1.2500 & 1.3886\\
24 & 1.2858 & 1.6095 & 50 & 1.2500 & 1.4857 & 76 & 1.2500 & 1.4505 & 1000 & 1.2500 & 1.3257\\
25 & 1.2808 & 1.5980 & 51 & 1.2500 & 1.4839 & 77 & 1.2500 & 1.4495 &  & & \\
26 & 1.2759 & 1.5871 & 52 & 1.2500 & 1.4822 & 78 & 1.2500 & 1.4485 &  & & \\
\bottomrule
\end{tabular}}
\caption{Certified constants of Theorem~\ref{thm:Bk}: $1\le N_{k,n}/P_{k,n}\le C_k$ for all $n\ge2$, $n\ne3$.  $T_{2000}=\max_{m\le2000,m\ne3}N_{k,m}/P_{k,m}$ (exact, rounded up); $C_k$ is rounded up.  In every run the Riccati criterion satisfies $T_N\Lambda\sum_{n>N}\mu_n\le4.7\cdot10^{-4}$.}
\label{tab:Ck}
\end{table}

\section{What remains open}\label{sec:open}

\begin{enumerate}[leftmargin=2em]
\item \emph{Theorem~\ref{thm:Bk} uniformly in $k$.}  For each fixed $k$ the comparison is a finite computation, and the margin is large for every $k$ tried: the criterion $T_N\Lambda\sum\mu$ is at most $5\cdot10^{-4}$, while $1$ is needed.  However, we have no argument that covers all $k$ at once.  The base $N=2000$ of the computation cannot be kept fixed as $k\to\infty$.  Indeed $r_{k,2001}\sim\frac12\log k$, and the Poisson window $j\le K\approx3r^2$ must fit into $j_{\max}\le0.05n$, so $N$ must grow (slowly) with $k$.  A uniform proof would need either an analysis of the regime $k\to\infty$ with $n$ not large compared with $\log k$, or an a priori bound $N_{k,n}/P_{k,n}=O(n^{2-\varepsilon})$ uniform in $k$.  (Such a bound would close the Riccati argument without computation, since $\sum_{m>N}\mu_m=O(r_N^4/N^2)$.)  We have neither.
\item \emph{An asymptotic equivalent $N_{k,n}\sim c_kP_{k,n}$}, as in the $k=4$ discussion of Section~\ref{sec:outlook}: it would require a packet analysis of the nonlinear equation.  Numerically $N_{k,n}/P_{k,n}$ increases slowly, and $T_{2000}$ decreases with $k$: $1.90$ for $k=1$, $1.55$ for $k=4$, $1.36$ for $k=12$.  For $k\ge32$ the maximum over $n\le2000$ is attained at $n=5$, where $a_5/p_5=5/4$.
\end{enumerate}

\section{The four-connective reference case: preliminaries}\label{sec:setting}

Sections~\ref{sec:setting}--\ref{sec:numerics} treat the case $q=2$, $k=4$ in full detail; Sections~\ref{sec:packets}--\ref{sec:Bk} refer to them for every step that does not depend on $k$.  For $k=4$, $\eta=1$, and every unlabelled binding tree of size $n$ has exactly $2^{n-1}$ formula labellings, so $N_{4,n}=2^{n-1}a_n$, where $a_n$ counts the unlabelled closed non-vacuous binding trees.

\subsection{Statements for $k=4$}

Let $r_n=r_{4,n}$, that is, $r_n(e^{r_n}-1)^2=2n$, let $B_n$ be the scale of Section~\ref{sec:bell}, and put $\mathcal B_n:=2^{n-1}B_n$.  (Thus $\mathcal B_n=e^{c_A}\mathscr B_{4,n}$.)  In this case the theorems of the introduction read as follows; the constants are those of Proposition~\ref{prop:certified-D} and Theorem~\ref{thm:nonlinear}.

\begin{theorem}[Linearized formula equation for $k=4$]\label{thm:A}
As $n\to\infty$,
\[
 \frac{P_{4,n}}{\mathcal B_n}=\kappa_0\Bigl(1+\frac{1}{2r_n}\Bigr)^{-1/2}
 \Bigl(1-\frac{r_n}{2r_n+1}e^{-r_n}+O(e^{-2r_n})\Bigr),
\]
where $\kappa_0=2^{-3/4}\pi^{-1/4}e^{1/4-c_A-c_+}D(\log2)$ and $0.0916724\leq\kappa_0\leq0.0919169$.
\end{theorem}
\begin{theorem}[Closed non-vacuous formulas for $k=4$]\label{thm:B}
For all $n\geq2$, $n\ne3$, we have $1\leq N_{4,n}/P_{4,n}\leq2.3851$.  Consequently
\[
 0.0916\,\mathcal B_n(1+o(1))\leq N_{4,n}\leq0.2193\,\mathcal B_n(1+o(1)).
\]
\end{theorem}

\subsection{The normalized functional equations}

Let $\mathscr F(z)=\sum_{n\ge0}N_nz^n$ be the ordinary generating function of the actual first-order formulas.  We work with its normalized form
\[
 f(z):=2\mathscr F(z/2)=\sum_{n\ge0}a_nz^n,
 \qquad a_n=2^{1-n}N_n.
\]
By Proposition~\ref{prop:qk-counting} with $q=2$ and $k=4$, this normalized series satisfies
\begin{equation}\label{eq:f-main}
 f(z)=z f(\phi(z))-z f(z)+z f(z)^2+C(z),
\end{equation}
where
\begin{equation}\label{eq:phi-C}
 \phi(z):=\frac{z}{\sqrt{1-4z^2}},
 \qquad C(z):=\frac{1-\sqrt{1-4z^2}}{2}=\sum_{m\ge1}\frac{1}{m}\binom{2m-2}{m-1}z^{2m}.
\end{equation}
The normalized linearized equation is obtained by suppressing the quadratic term while keeping the linear term $-zf(z)$:
\begin{equation}\label{eq:p-main}
 p(z)=z p(\phi(z))-z p(z)+C(z),
 \qquad p(z)=\sum_{n\ge0}p_nz^n.
\end{equation}
If $\mathscr P(z)$ denotes the ordinary generating function of the actual linearized formula counts $P_n$, then $p(z)=2\mathscr P(z/2)$ and $P_n=2^{n-1}p_n$.

\subsection{Coefficient recurrences for the normalized counts}

Since $\phi(z)^m=z^m(1-4z^2)^{-m/2}=\sum_{k\ge0}\binom{m/2+k-1}{k}4^kz^{m+2k}$, extraction of $[z^n]$ in \eqref{eq:f-main} gives, for $n\ge3$,
\begin{equation}\label{eq:a-recurrence}
 a_n=
 \sum_{0\le k\le \tr{(n-3)/2}}
 \binom{(n-3)/2}{k}4^k a_{n-1-2k}
 -a_{n-1}
 +\sum_{j=2}^{n-3} a_j a_{n-1-j}
 +\frac{2}{n}\binom{n-2}{n/2-1}\1_{n\text{ even}},
\end{equation}
with $a_0=a_1=0$ and $a_2=1$.  The $k=0$ term cancels $-a_{n-1}$.  The same recurrence without the quadratic convolution is satisfied by $p_n$, with $p_0=p_1=0$, $p_2=1$:
\begin{equation}\label{eq:raw-rec}
 p_n=
 \frac{2}{n}\binom{n-2}{n/2-1}\1_{n\text{ even}}
 +
 \sum_{1\le k\le \tr{(n-3)/2}}
 \binom{(n-3)/2}{k}4^k p_{n-1-2k}
 \qquad(n\ge3).
\end{equation}

\begin{lemma}[Small values, integrality and positivity]\label{lem:small-values}
All $a_n$ and $p_n$ are integers.  One has $p_3=a_3=0$, $p_4=a_4=1$, $p_5=4$, $a_5=5$, and $p_n>0$ for $n=2$ and all $n\ge4$.  Moreover $a_n\ge p_n$ for all $n$.
\end{lemma}

\begin{proof}
\emph{Integrality.}  $\phi(z)=\sum_{k\ge0}\binom{2k}{k}z^{2k+1}$ has integer coefficients, hence so has $\phi(z)^m$, whose coefficient of $z^{m+2k}$ is $\binom{m/2+k-1}{k}4^k$; also $\frac1m\binom{2m-2}{m-1}\in\mathbb Z$.  So all coefficients in \eqref{eq:a-recurrence}--\eqref{eq:raw-rec} are integers, and $a_n,p_n\in\mathbb Z$ by induction.

The values follow directly from \eqref{eq:a-recurrence}--\eqref{eq:raw-rec}.  For $n\ge6$ even, the forcing term is positive; for $n\ge7$ odd, the $k=1$ term contains $p_{n-3}$ with $n-3\ge4$, positive by induction.  Finally $\delta_n:=a_n-p_n$ satisfies the linear recurrence \eqref{eq:raw-rec} without forcing but with the nonnegative source $\sum_j a_ja_{n-1-j}$, and $\delta_0=\dots=\delta_4=0$, so $\delta_n\ge0$ by induction (using $a_j\ge0$, which follows in the same way).
\end{proof}

\begin{remark}
Because $p_3=a_3=0$, the ratio $a_3/p_3$ is undefined.  In Section~\ref{sec:nonlinear} all ratios are only used for indices $m=2$ or $m\ge4$; terms with index $3$ carry the factor $p_3=0$ and drop out.
\end{remark}

\subsection{Normalized coefficients}

Set
\begin{equation}\label{eq:hat-normalization}
 \widehat p_n:=\frac{p_n}{2^n\Gamma\!\bigl((n-1)/2\bigr)},
 \qquad
 \widehat a_n:=\frac{a_n}{2^n\Gamma\!\bigl((n-1)/2\bigr)}.
\end{equation}
for $n\ge2$; since $\Gamma$ has a pole at $0$, we set $\widehat p_0=\widehat p_1=\widehat a_0=\widehat a_1:=0$, consistently with $p_0=p_1=a_0=a_1=0$.  Then, for $n\ge3$,
\begin{equation}\label{eq:phat-recurrence}
 \widehat p_n
 =\widehat q_n+
 \sum_{1\le k\le \tr{(n-3)/2}} G_{n,k}\,\widehat p_{n-1-2k},
\end{equation}
\begin{equation}\label{eq:ahat-recurrence}
 \widehat a_n
 =\widehat q_n+
 \sum_{1\le k\le \tr{(n-3)/2}} G_{n,k}\,\widehat a_{n-1-2k}
 +\widehat N_n,
\end{equation}
where
\begin{equation}\label{eq:G-q}
 G_{n,k}:=\frac{1}{2\,k!}
 \frac{\Gamma\!\bigl((n-2-2k)/2\bigr)}{\Gamma\!\bigl((n-1-2k)/2\bigr)},
 \qquad
 \widehat q_{2m}=\frac{1}{4\sqrt\pi\,m!},
 \qquad
 \widehat q_{2m+1}=0,
\end{equation}
and
\begin{equation}\label{eq:nonlinear-normalized}
 \widehat N_n
 :=\frac{1}{2^n\Gamma\!\bigl((n-1)/2\bigr)}
 \sum_{j=2}^{n-3} a_j a_{n-1-j}
 =\frac12\sum_{j=2}^{n-3} H_{n,j}\,\widehat a_j\widehat a_{n-1-j},
\end{equation}
where
\begin{equation}\label{eq:Hnj}
 H_{n,j}:=
 \frac{\Gamma\!\bigl((j-1)/2\bigr)\Gamma\!\bigl((n-j-2)/2\bigr)}{\Gamma\!\bigl((n-1)/2\bigr)}.
\end{equation}
The recurrences are triangular: index $n$ depends only on indices $n-1-2k<n$.

\subsection{The Bell--Lambert scale}\label{sec:bell}
% ============================================================

Define $r_n>0$ by
\begin{equation}\label{eq:saddle}
 r_n\,e(r_n)^2=2n,
\end{equation}
let $F(r):=\frac12 r\,e(r)^2$, $r(x):=F^{-1}(x)$, and set
\begin{equation}\label{eq:An-def}
 A_n:=\exp\!\left(-\frac12\int_3^n \log r(x)\,\dd x\right),
 \qquad
 \widehat B_n:=(n r_n)^{1/4}A_n,
 \qquad
 B_n:=2^n\Gamma\!\bigl((n-1)/2\bigr)\widehat B_n.
\end{equation}

\begin{lemma}[The function $r(x)$]\label{lem:r-basic}
$F$ is strictly increasing on $(0,\infty)$, so $r(x)$ is well defined and $r_n=r(n)$; moreover $r_n\sim\frac12W(4n)$ and $r_n\asymp\log n$.  Let $\ell:=\log r$ and $\Phi(\rho):=\frac{1-e^{-\rho}}{1-e^{-\rho}+2\rho}$.  For $x\ge3$ (so $r(x)\ge r(3)=1.1801\ldots$):
\begin{enumerate}[leftmargin=2em,label=(\roman*)]
\item $\ell'(x)=\Phi(r(x))/x$, with $\Phi$ decreasing and $\frac{1-e^{-r}}{x(2r+1)}\le\ell'(x)\le\frac1{x(2r+1)}$ ($r=r(x)$); in particular $\ell$ is concave and $\ell'(x)=\frac{1}{x(2r+1)}+O\bigl(\frac{e^{-r}}{x}\bigr)$;
\item $0<r'(x)\le\frac1{2x}$;
\item $|\ell''(x)|\le\frac{1}{2r(x)\,x^2}\le\frac{0.6}{x^2}$.
\end{enumerate}
\end{lemma}

\begin{proof}
$F'(r)=e(r)\bigl(\tfrac12 e(r)+re^r\bigr)>0$ and $F(r)\sim\frac12re^{2r}$.  Differentiating $F(r(x))=x$ gives $x\,r'/r=F(r)/(rF'(r))=\Phi(r)$.  The bounds on $\Phi$ follow from $2\rho(1-e^{-\rho})\le2\rho$, and $\Phi'(\rho)=-2\bigl(1-(1+\rho)e^{-\rho}\bigr)/(1-e^{-\rho}+2\rho)^2\in[-\frac1{2\rho^2},0]$.  (ii) $r'=r\Phi(r)/x\le\frac{r}{x(2r+1)}$.  (iii) $x^2\ell''=-\Phi+r\Phi'(r)\Phi$, so $|x^2\ell''|\le\Phi\,(1+\frac1{2r})\le\frac1{2r}$.
\end{proof}

\begin{lemma}[Exact evaluation of $A_n$]\label{lem:An-exact}
Let $\mathcal G(r):=F(r)\log r-\frac14e^{2r}+e^r-\frac r2$.  Then, exactly,
\begin{equation}\label{eq:logAn-exact}
 \log A_n=-\frac n2\log r_n+\frac18 e^{2r_n}-\frac12 e^{r_n}+\frac14 r_n+c_A,
 \qquad
 c_A:=\tfrac12\,\mathcal G\bigl(r(3)\bigr)=0.2565898701794\ldots
\end{equation}
\end{lemma}

\begin{proof}
With $x=F(r)$, integration by parts gives $\int\log r\,\dd x=F(r)\log r-\int F(r)\,\frac{\dd r}{r}=F(r)\log r-\frac12\int e(r)^2\dd r=\mathcal G(r)+\text{const}$.  Hence $\log A_n=-\frac12\bigl(\mathcal G(r_n)-\mathcal G(r(3))\bigr)$, which is \eqref{eq:logAn-exact} since $F(r_n)=n$.  The numerical value ($r(3)=1.1801\ldots$) gives $c_A=0.2565898701794\ldots$.
\end{proof}

\begin{lemma}[Elementary bounds]\label{lem:crude}
\begin{enumerate}[leftmargin=2em,label=(\roman*)]
\item For $k\ge1$ and $m:=n-1-2k\ge2$: $G_{n,k}\le\min\Bigl(\dfrac{\sqrt\pi}{2\,k!},\ \dfrac{1}{k!\sqrt{m/2}}\Bigr)$.
\item For $3\le m<n$: $\widehat B_m/\widehat B_n\le r_n^{(n-m)/2}$.
\end{enumerate}
\end{lemma}

\begin{proof}
With $y=m/2\ge1$, $G_{n,k}=\frac{1}{2k!}\frac{\Gamma(y-1/2)}{\Gamma(y)}$.  The ratio $\Gamma(y-\frac12)/\Gamma(y)$ is decreasing (log-convexity of $\Gamma$) and equals $\sqrt\pi$ at $y=1$.  Wendel's inequality gives $\Gamma(y)/\Gamma(y-\frac12)\ge(y-\frac12)/\sqrt y\ge\frac12\sqrt y$.  Finally, $(mr_m)^{1/4}\le(nr_n)^{1/4}$ and $A_m/A_n=\exp(\frac12\int_m^n\log r)\le r_n^{(n-m)/2}$.
\end{proof}

\section{An exact packet representation for $k=4$}\label{sec:gf-side}

\paragraph{Plan of the proof of Theorem~\ref{thm:A}.}  The proof is a chain of five steps.
\begin{enumerate}[leftmargin=2em]
\item The normalized series $H$ is entire and satisfies the Abel equation (Section~\ref{sec:egf}).
\item Formally, the Abel equation is a shift equation, whose iteration is explicit; summing its Hankel transforms gives $U$ exactly as a convergent sum of packets (Theorem~\ref{thm:exact-U}, Corollary~\ref{cor:exact-interval}).
\item A saddle point in the packet index gives $U=\mathfrak U(1+O(e^{-2x}))$ in a thin sector around the positive axis (Theorem~\ref{thm:H1}).
\item Away from that sector $H$ is exponentially smaller than on the axis (Lemmas~\ref{lem:abel-ray}, \ref{lem:intermediate} and Theorem~\ref{thm:H2}).
\item A Gaussian evaluation of the Cauchy integral on $|w|^2=r_n$ gives $p_n$ (Theorem~\ref{thm:conversion}).
\end{enumerate}
From Step~3 on, the proof uses $D(\log2)>0$, which is certified in Section~\ref{sec:certified-D}.

\subsection{The Abel equations}\label{sec:egf}

Recall the convention $\widehat p_0=\widehat p_1=0$ (Section~\ref{sec:setting}).  Define
\begin{equation}\label{eq:H-Y-U}
 H(w):=\sum_{n\ge 0}\widehat p_n w^n,
 \qquad
 Y(r):=H(\sqrt r),
 \qquad
 U(r):=\frac{Y(r)}{r^{3/2}e(r)}.
\end{equation}

\begin{lemma}[$H$ is entire]\label{lem:entire}
For every $\Lambda>1$ there is $K_\Lambda$ with $\widehat p_n\le K_\Lambda\Lambda^{-n}$ for all $n\ge0$.  In particular $H$ is entire, and $Y$ and $U$ are analytic in $\Re r>0$ (principal branch of $\sqrt r$; $e(r)\neq0$ there).
\end{lemma}

\begin{proof}
Fix $\Lambda>1$ and put $K_0:=\widehat p_2\Lambda^2>0$.  Choose $n_\Lambda\ge6$ such that, for all $n>n_\Lambda$,
\begin{equation}\label{eq:entire-conditions}
 \frac{\sqrt6\,\Lambda e^{\Lambda^2}}{\sqrt n}\le\frac13,\qquad
 \Lambda\sum_{k>n/4}\frac{\Lambda^{2k}}{k!}\le\frac13,\qquad
 \frac{\Lambda^n}{4\sqrt\pi\,\lfloor n/2\rfloor!}\le\frac{K_0}3.
\end{equation}
All three left-hand sides tend to $0$, so such an $n_\Lambda$ exists.  Put $K:=\max_{n\le n_\Lambda}\widehat p_n\Lambda^n\ge K_0$, so that $\widehat p_n\le K\Lambda^{-n}$ for $n\le n_\Lambda$.

Let $n>n_\Lambda$ and assume $\widehat p_m\le K\Lambda^{-m}$ for all $m<n$.  In \eqref{eq:phat-recurrence} the indices $m=n-1-2k$ satisfy $2\le m<n$, so the induction hypothesis applies to every term.
\begin{itemize}[leftmargin=2em]
\item For $k\le n/4$ we have $m\ge n/2-1\ge n/3$, so Lemma~\ref{lem:crude}(i) gives $G_{n,k}\le\frac{1}{k!\sqrt{m/2}}\le\frac{\sqrt6}{k!\sqrt n}$.
\item For $k>n/4$, the same lemma gives $G_{n,k}\le\frac{\sqrt\pi}{2k!}\le\frac1{k!}$.
\end{itemize}
Hence
\[
 \sum_kG_{n,k}\widehat p_{n-1-2k}\le K\Lambda^{-n}\cdot\Lambda\sum_kG_{n,k}\Lambda^{2k}
 \le K\Lambda^{-n}\Bigl(\frac{\sqrt6\,\Lambda e^{\Lambda^2}}{\sqrt n}+\Lambda\sum_{k>n/4}\frac{\Lambda^{2k}}{k!}\Bigr)\le\frac23K\Lambda^{-n},
\]
and $\widehat q_n\le\frac{1}{4\sqrt\pi\lfloor n/2\rfloor!}\le\frac13K_0\Lambda^{-n}\le\frac13K\Lambda^{-n}$ by \eqref{eq:entire-conditions}.  Thus $\widehat p_n\le K\Lambda^{-n}$, which closes the induction.  No a priori bound on the coefficients is used: only the induction hypothesis.
\end{proof}

\begin{proposition}[Abel equations]\label{prop:abel-shift}\label{lem:abel-proof}
For $r>0$,
\begin{align}
 Y(r)&=\frac{e(r)}{4\sqrt\pi}+\frac{r^{3/2}e(r)}{2\sqrt\pi}\int_0^r \frac{Y(v)}{v^{3/2}\sqrt{r-v}}\,\dd v,\label{eq:Abel-Y}\\
 U(r)&=\frac{1}{4\sqrt\pi\,r^{3/2}}+\frac{1}{2\sqrt\pi}\int_0^r \frac{e(v)U(v)}{\sqrt{r-v}}\,\dd v.\label{eq:Abel-U}
\end{align}
More precisely, \eqref{eq:Abel-Y} is the identity, coefficient by coefficient, between two power series in $\sqrt r$ with nonnegative coefficients, and it is equivalent to the normalized recurrence \eqref{eq:phat-recurrence} together with $\widehat p_0=\widehat p_1=0$ and $\widehat p_2=\widehat q_2$.
\end{proposition}

\begin{proof}
\emph{The two equations are equivalent.}  Dividing \eqref{eq:Abel-Y} by $r^{3/2}e(r)$ and using $Y(v)v^{-3/2}=e(v)U(v)$ gives \eqref{eq:Abel-U}, and conversely.

\emph{Coefficient identity.}  Since $\widehat p_0=\widehat p_1=0$, we have $Y(v)v^{-3/2}=\sum_{m\ge2}\widehat p_mv^{(m-3)/2}$, a series with nonnegative coefficients that converges for all $v>0$ (Lemma~\ref{lem:entire}).  For $a=\frac{m-1}{2}>0$, the Beta integral gives
\[
 \int_0^r\frac{v^{a-1}}{\sqrt{r-v}}\,\dd v=\sqrt\pi\,r^{(m-2)/2}\,\frac{\Gamma(\frac{m-1}{2})}{\Gamma(\frac m2)}.
\]
By Tonelli's theorem (all terms are nonnegative) we may integrate termwise, and expanding $e(r)=\sum_{k\ge1}r^k/k!$ the right-hand side of \eqref{eq:Abel-Y} becomes
\[
 \sum_{k\ge1}\frac{r^k}{4\sqrt\pi\,k!}+\sum_{k\ge1}\sum_{m\ge2}\frac{1}{2\,k!}\frac{\Gamma(\frac{m-1}{2})}{\Gamma(\frac m2)}\widehat p_m\,r^{k+(m+1)/2}.
\]
Read off the coefficient of $r^{n/2}$.
\begin{itemize}[leftmargin=2em]
\item The first sum gives $\widehat q_n$, namely $1/(4\sqrt\pi\,(n/2)!)$ for $n$ even and $0$ for $n$ odd.
\item In the double sum, the exponent equals $n/2$ when $m=n-1-2k$.  The condition $m\ge2$ means $k\le\frac{n-3}2$, and the coefficient is $\frac{1}{2k!}\Gamma(\frac{n-2-2k}{2})/\Gamma(\frac{n-1-2k}{2})=G_{n,k}$.
\end{itemize}
So the coefficient of $r^{n/2}$ on the right is $\widehat q_n+\sum_{1\le k\le\lfloor(n-3)/2\rfloor}G_{n,k}\widehat p_{n-1-2k}$, which is \eqref{eq:phat-recurrence} for $n\ge3$.  For $n=2$ it gives $\widehat p_2=\widehat q_2=\frac1{4\sqrt\pi}$, and for $n=0,1$ both sides vanish.

\emph{The normalized recurrence.}  With $x=\frac{n-3}{2}$, we have $\binom{x}{k}=\frac{\Gamma(\frac{n-1}{2})}{k!\,\Gamma(\frac{n-1-2k}{2})}$ (valid since $\frac{n-1-2k}{2}>0$).  Divide the $k$-th term of \eqref{eq:raw-rec} by $2^n\Gamma(\frac{n-1}2)$ and write $p_{n-1-2k}=2^{n-1-2k}\Gamma(\tfrac{n-2-2k}{2})\widehat p_{n-1-2k}$; this gives $G_{n,k}\widehat p_{n-1-2k}$.  For $n=2m$, the identity $\Gamma(m-\frac12)=\frac{(2m-2)!\sqrt\pi}{4^{m-1}(m-1)!}$ turns $\frac1m\binom{2m-2}{m-1}/(4^m\Gamma(m-\frac12))$ into $\frac{1}{4\sqrt\pi\,m!}=\widehat q_{2m}$.
\end{proof}

\subsection{Hankel transforms}\label{sec:regularization}

The Laplace transform $\int_0^\infty e^{-\varsigma r}U(r)\dd r$ does not exist for any $\varsigma$: $U(r)\sim r^{-3/2}/(4\sqrt\pi)$ at $0$, and $\log U(r)\sim\frac18e^{2r}$ at $\infty$ (Corollary~\ref{lem:logH}).  We therefore use the Laplace transform only \emph{formally}, as a bookkeeping device on the coefficients of $U$ (Lemma~\ref{lem:formal}), and we go back to functions through Hankel integrals, which do converge.

\begin{definition}[Hankel transform]\label{def:LH}
Let $\Phi$ be analytic in $\mathbb C\setminus(-\infty,c]$, with continuous boundary values on the cut and $|\Phi(\varsigma)|\le C(1+|\varsigma|)^K$.  For $\Re r>0$ put $\mathcal H[\Phi](r):=\frac{1}{2\pi i}\int_{\gamma}e^{\varsigma r}\Phi(\varsigma)\dd\varsigma$.  Here $\gamma=\gamma_{R'}$ runs along the lower side of the cut from $-\infty$ to $-R'$, around the circle $|\varsigma|=R'$ counterclockwise, and back along the upper side from $-R'$ to $-\infty$, for some $R'>|c|$.  The integral converges because $|e^{\varsigma r}|=e^{\Re\varsigma\,\Re r}$ on the rays, and by Cauchy's theorem it does not depend on $R'$.
\end{definition}

\begin{lemma}[Hankel transform of a Puiseux series]\label{lem:LH-calculus}
Suppose that, for $|\varsigma|>\rho$ off the cut, $\Phi(\varsigma)=\sum_s\varphi_s\varsigma^{-s}$ with $s\in\frac12\mathbb Z$, $s\ge-K/2$, principal powers, and absolute convergence.  Then, for $\Re r>0$, $\mathcal H[\Phi](r)=\sum_s\varphi_sr^{s-1}/\Gamma(s)$, with $1/\Gamma(s)=0$ for $s\in-\mathbb N_0$.
\end{lemma}

\begin{proof}
As a function of $t=\varsigma^{-1/2}$, the series $\sum_s\varphi_st^{2s}$ is a Laurent series with finitely many negative powers, converging for $0<|t|<\rho^{-1/2}$.  Cauchy's estimates give $|\varphi_s|\le C_{\rho'}\rho'^{\,s}$ for every $\rho'>\rho$.  Take $\gamma=\gamma_{R'}$ with $R'>\max(\rho,|c|)$ and $\rho<\rho'<R'$.  On $\gamma$ we have $\sum_s|\varphi_s||\varsigma|^{-s}\le C(|\varsigma|/\rho')^{K/2}$, and $e^{\varsigma r}$ is integrable on $\gamma$, so we may integrate termwise.  Hankel's formula $\frac1{2\pi i}\int_\gamma e^{\varsigma r}\varsigma^{-s}\dd\varsigma=r^{s-1}/\Gamma(s)$ gives the series.
\end{proof}

\subsection{Notation for the packets}\label{sec:interval-decomposition}

For $j\ge1$, $m\ge0$, $v\in[0,1]$ put
\begin{equation}\label{eq:Rj-def}
 R_j(v):=j^{-v/2}\frac{\mathcal A_j}{\mathcal A_j(1-v)},\qquad \lambda_j:=r-\tfrac12\log j,\qquad
 \theta_m(v):=\sum_{t=0}^m\arctan\bigl(2\sqrt{v+t}\bigr),
\end{equation}
and $L_t^\pm(v):=(1\pm2i\sqrt{v+t})^{-1}$.  Since $1\pm2ia=\sqrt{1+4a^2}\,e^{\pm i\arctan(2a)}$,
\begin{equation}\label{eq:Lpm-product}
 \prod_{t\le m}L_t^{\pm}(v)=\frac{e^{\mp i\theta_m(v)}}{2^{m+1}\prod_{t\le m}\sqrt{v+t+\frac14}}.
\end{equation}
The limit $R(v):=\lim_jR_j(v)$ exists, and $C_R:=\sup_{j\ge1,\,v\in[0,1]}R_j(v)<\infty$, by Proposition~\ref{prop:Rj-EM}; for instance $R_1(1)=3$.  Define the interval amplitudes and their frozen limits
\begin{equation}\label{eq:wjm-def}
 w_{j,m}(v):=\frac{(m+v)R_j(v)\sin\theta_m(v)}{\pi\,2^{m+1}\prod_{t\le m}\sqrt{v+t+\frac14}},\qquad
 w_m(v):=\frac{(m+v)R(v)\sin\theta_m(v)}{\pi\,2^{m+1}\prod_{t\le m}\sqrt{v+t+\frac14}},
\end{equation}
and the summable sequence
\begin{equation}\label{eq:wm-bm-def}
 b_m:=\frac{m+1}{\pi\,2^{m+1}\prod_{t\le m}\sqrt{t+\frac14}},\qquad\frac{b_{m+1}}{b_m}=\frac{m+2}{2(m+1)\sqrt{m+\frac54}}\to0.
\end{equation}
The majorant of the amplitudes is $C_Rb_m$, not $b_m$ (Lemma~\ref{lem:packet-majorant}; for example $w_{1,0}(1)=\frac{6}{5\pi}>b_0=\frac1\pi$).  Put
\begin{equation}\label{eq:packet-weight}
 \mathsf W_j(v):=\sum_{m\ge0}w_{j,m}(v),\qquad \mathsf W(v):=\sum_{m\ge0}w_m(v),\qquad
 D(\log2):=\int_0^12^{-v}\mathsf W(v)\,\dd v.
\end{equation}
The packet phase is
\begin{equation}\label{eq:phase-def}
 \Psi_r(j):=jr-\log\mathcal A_j,\qquad \varphi_r(j,v):=\Psi_r(j)-v\lambda_j=\Psi_r(j)-vr+\frac v2\log j.
\end{equation}
Finally, for $j\ge0$, put
\begin{equation}\label{eq:Phi-j-def}
 \Phi^{(j)}(\varsigma):=-\frac{\varsigma-j}{\prod_{i=0}^{j}\bigl(2\sqrt{\varsigma-i}+1\bigr)},
\end{equation}
and $\mathcal A_J(u):=1$ for $J\le0$.  These are the successive terms obtained by iterating the shift equation of Lemma~\ref{lem:formal}(b).

\subsection{The formal shift equation and its exact summation}\label{sec:iterates}

\begin{lemma}[Analytic structure of $\Phi^{(j)}$]\label{lem:Phi-j}
\begin{enumerate}[leftmargin=2em,label=(\roman*)]
\item $\Phi^{(j)}$ is analytic on $\mathbb C\setminus(-\infty,j]$, satisfies $|\Phi^{(j)}(\varsigma)|\le|\varsigma-j|$ there, and has continuous boundary values $\Phi^{(j)}(x\pm i0)$ on the cut, including at the branch points.
\item For $|\varsigma|>j+1$ it has an absolutely convergent expansion $\Phi^{(j)}(\varsigma)=\sum_s\varphi^{(j)}_s\varsigma^{-s}$, $s\in\frac12\mathbb Z$, $s\ge\frac{j-1}{2}$, with leading term $-2^{-j-1}\varsigma^{-(j-1)/2}$.
\item For $x=J-v$ with $J\in\mathbb Z$, $J\le j$, $v\in(0,1)$, and $m:=j-J$,
\[
 \Phi^{(j)}(x\pm i0)=\frac{m+v}{\mathcal A_{J}(1-v)}\prod_{t=\max(0,-J)}^{m}L_t^{\pm}(v).
\]
\item For all real $x\le j$: $|\Phi^{(j)}(x\pm i0)|\le(j-x)\prod_{i=0}^{j}\bigl(1+4|x-i|\bigr)^{-1/2}$.
\item $|\varphi^{(j)}_s|\le M_j\,(j+2)^s$ for all $s$, with $M_j:=2(j+2)/\sqrt{(j+2)!}$.
\end{enumerate}
\end{lemma}

\begin{proof}
(i) $\Re\sqrt{\varsigma-i}\ge0$, so $|2\sqrt{\varsigma-i}+1|\ge1$: the denominator never vanishes, even on the boundary.

(ii) For $|\varsigma|>i$, $\sqrt{\varsigma-i}=\varsigma^{1/2}(1-i/\varsigma)^{1/2}$ with principal branches (no wrap of arguments, since $\varsigma$ and $\varsigma-i$ lie in the same closed half-plane), and $(2\sqrt{\varsigma-i}+1)^{-1}$ expands in powers of $(2\sqrt{\varsigma-i})^{-1}$.  The leading term is $-\varsigma(2\sqrt\varsigma)^{-j-1}$.  \emph{Absolute convergence for $|\varsigma|>j+1$.}  In the variable $t=\varsigma^{-1/2}$ one has $\Phi^{(j)}(\varsigma)=g(t)$, with $g$ as in the proof of (v).  For $i\ge1$ the branch points of $\sqrt{1-it^2}$ satisfy $|t|^2=1/i\ge1/j$, and the zeros of the factors $2\sqrt{1-it^2}+t$ satisfy $t^2=4/(1+4i)$, so $|t|^2=1/(i+\frac14)\ge1/(j+\frac14)$.  Hence $g$ is analytic in $0<|t|<(j+\frac14)^{-1/2}$, and its Laurent series converges absolutely there, in particular for $|\varsigma|>j+1$.

(iii) For $i<x$ the factor is $2\sqrt{x-i}+1>0$, and $\prod_{i=0}^{J-1}(2\sqrt{J-v-i}+1)=\mathcal A_J(1-v)$.  For indices $i>x$, put $t=i-J$; then $\sqrt{x-i\pm\mathrm i0}=\pm\mathrm i\sqrt{v+t}$, where $\mathrm i$ is the imaginary unit, which gives $L_t^\pm(v)$.  Finally $-(x-j)=m+v$.

(iv) $|2\sqrt a+1|\ge\sqrt{1+4a}$ for $a\ge0$, and $|1\pm2i\sqrt a|=\sqrt{1+4a}$.

(v) In the variable $t=\varsigma^{-1/2}$, the expansion (ii) is the Laurent expansion at $0$ of
$g(t):=-(1-jt^2)\,t^{j-1}\prod_{i=0}^j\bigl(2\sqrt{1-it^2}+t\bigr)^{-1}$ (principal root).  On the closed disc $|t|\le(j+2)^{-1/2}$ we have $|it^2|<1$, and no factor vanishes, since $2\sqrt{1-it^2}+t=0$ forces $t^2=4/(1+4i)$, of modulus $>1/(j+2)$; so $g$ is analytic in $0<|t|\le(j+2)^{-1/2}$.  On $|t|=(j+2)^{-1/2}$, $t^{-1}\sqrt{1-it^2}$ is a square root of $\varsigma-i$ with $|\varsigma-i|\ge j+2-i\ge2$, hence $|2\sqrt{1-it^2}+t|\ge|t|\,(2\sqrt{j+2-i}-1)\ge|t|\sqrt{j+2-i}$; also $|1-jt^2|\le2$.  Therefore $|g(t)|\le2|t|^{-2}/\sqrt{(j+2)!}=M_j$ there, and Cauchy's estimate for the coefficient of $t^{2s}$ gives (v).
\end{proof}

\begin{lemma}[Formal Laplace transform and shift equation]\label{lem:formal}
\begin{enumerate}[leftmargin=2em,label=(\alph*)]
\item For $r>0$,
\[
 U(r)=\sum_{s}u_s\frac{r^{s-1}}{\Gamma(s)},\qquad u_{-1/2}=-\tfrac12,\quad u_{m/2}=\tfrac12\Gamma\bigl(\tfrac{m-1}2\bigr)\widehat p_m\ (m\ge2),
\]
all other $u_s$ ($s\in\frac12\mathbb Z$) being $0$; the series converges absolutely for every $r>0$.
\item In the field $\mathcal F:=\mathbb C((\varsigma^{-1/2}))$ of formal Laurent series in $\varsigma^{-1/2}$, $\mathcal U(\varsigma):=\sum_su_s\varsigma^{-s}$ satisfies
\begin{equation}\label{eq:formal-shift}
 \mathcal U(\varsigma-1)=(2\sqrt\varsigma+1)\,\mathcal U(\varsigma)+\varsigma .
\end{equation}
\item For every $s\in\frac12\mathbb Z$, $u_s=\sum_{0\le j\le2s+1}\varphi^{(j)}_s$ (a finite sum).
\end{enumerate}
\end{lemma}

\begin{proof}
(a) Divide \eqref{eq:Abel-Y} by $r^{3/2}e(r)$ and compute the integral termwise, as in the proof of Proposition~\ref{prop:abel-shift}: $U(r)=\frac{r^{-3/2}}{4\sqrt\pi}+\sum_{m\ge2}\frac{\Gamma((m-1)/2)}{2\Gamma(m/2)}\widehat p_m\,r^{(m-2)/2}$.  Since $\Gamma(-\frac12)=-2\sqrt\pi$, this is (a).  Absolute convergence follows from Lemma~\ref{lem:entire} and $\Gamma(\frac{m-1}2)/\Gamma(\frac m2)\le\sqrt\pi$.

(b) By (a), $u_{-1/2}=-\frac12$ and $u_{m/2}=\frac12\Gamma(\frac{m-1}2)\widehat p_m=p_m/2^{m+1}$ for $m\ge2$.  Put $z:=\frac12\varsigma^{-1/2}$, so that $\varsigma=1/(4z^2)$, $2\sqrt\varsigma=1/z$ and $\mathcal F=\mathbb C((z))$.  Then
\[
 \mathcal U(\varsigma)=-\frac1{4z}+\frac12\,p(z),\qquad p(z)=\sum_mp_mz^m .
\]
The substitution $\varsigma\mapsto\varsigma-1$ is $z\mapsto\frac12(\varsigma-1)^{-1/2}=z(1-4z^2)^{-1/2}=\phi(z)$.  Since $\phi(z)=z+O(z^3)$, composition with $\phi$ is a continuous automorphism of $\mathbb C((z))$, and $\mathcal U(\varsigma-1)=-\frac1{4\phi(z)}+\frac12p(\phi(z))$.  Multiply \eqref{eq:formal-shift} by $2z$ and use $z/\phi(z)=\sqrt{1-4z^2}$:
\begin{itemize}[leftmargin=2em]
\item the left-hand side becomes $-\frac12\sqrt{1-4z^2}+zp(\phi(z))$;
\item the right-hand side becomes $(2+2z)\bigl(-\frac1{4z}+\frac12p(z)\bigr)+\frac1{2z}=p(z)+zp(z)-\frac12$.
\end{itemize}
So \eqref{eq:formal-shift} is equivalent to $p(z)=zp(\phi(z))-zp(z)+C(z)$, which is \eqref{eq:p-main}.

(c) The substitution $\varsigma\mapsto\varsigma-i$ is a continuous automorphism of $\mathcal F$ for the $\varsigma^{-1/2}$-adic topology, and the expansions of Lemma~\ref{lem:Phi-j}(ii) are the formal expansions of the right-hand side of \eqref{eq:Phi-j-def}.  Applying \eqref{eq:formal-shift} at $\varsigma-N$ and inducting on $N$ gives, for every $N\ge1$,
\[
 \mathcal U(\varsigma)=\sum_{j<N}\Phi^{(j)}(\varsigma)+\frac{\mathcal U(\varsigma-N)}{\prod_{i=0}^{N-1}\bigl(2\sqrt{\varsigma-i}+1\bigr)}.
\]
The last term only contains exponents $s\ge\frac{N-1}2$, and $\Phi^{(j)}$ only exponents $s\ge\frac{j-1}2$.  Compare the coefficients of $\varsigma^{-s}$ with $N>2s+1$.
\end{proof}

Thus the shift equation \eqref{eq:formal-shift} is the linearized equation \eqref{eq:p-main} written in the variable $\varsigma=1/(4z^2)$.  The analytic content lies in part~(a), which identifies the formal coefficients $u_s$ with the expansion of the function $U$ given by the Abel equation.

\begin{proposition}[Cut representation]\label{prop:cut-rep}
For $\Re r>0$ and $j\ge0$, $\mathcal H[\Phi^{(j)}](r)=V_j(r)$, where
\begin{equation}\label{eq:Vj-def}
 V_j(r):=\frac{1}{2\pi i}\int_{-\infty}^{j}e^{xr}\bigl[\Phi^{(j)}(x-i0)-\Phi^{(j)}(x+i0)\bigr]\dd x,
\end{equation}
and the integral converges absolutely.
\end{proposition}

\begin{proof}
Compute $\mathcal H[\Phi^{(j)}]$ with $\gamma_{R'}$, $R'>j$, and deform it to the contour $\gamma^\varepsilon_j$ which runs along $\Im\varsigma=-\varepsilon$ from $-\infty$ to $j$, around $|\varsigma-j|=\varepsilon$, and back along $\Im\varsigma=+\varepsilon$.  The deformation is allowed by Cauchy's theorem, since $\Phi^{(j)}$ is analytic between the two contours and $|e^{\varsigma r}\Phi^{(j)}(\varsigma)|\le e^{\Re\varsigma\,\Re r+|\Im\varsigma|\,|\Im r|}(|\varsigma|+j)$, where $|\Im\varsigma|$ is bounded in the region between the two contours.  Let $\varepsilon\to0$: the boundary values are continuous and bounded on compact parts of the cut (Lemma~\ref{lem:Phi-j}(i)), the small circle contributes $O(\varepsilon)$, and $(j+|x|)e^{x\Re r}$ is integrable on $(-\infty,0]$.
\end{proof}

\begin{theorem}[Exact convergent representation of $U$]\label{thm:exact-U}
For $\Re r>0$,
\[
 U(r)=\sum_{j\ge0}V_j(r),
\]
the series converging absolutely and locally uniformly in $\Re r>0$.
\end{theorem}

\begin{proof}
By Proposition~\ref{prop:cut-rep} and Lemma~\ref{lem:LH-calculus}, applicable by Lemma~\ref{lem:Phi-j}(i),(ii), $V_j(r)=\sum_s\varphi^{(j)}_sr^{s-1}/\Gamma(s)$ for $\Re r>0$.  For $X>0$ one has $\sum_{s\in\frac12\mathbb Z,\,s\ge-1/2}X^s/|\Gamma(s)|\le CX^{-1/2}(1+X)^2e^X$ (use $\sum_{k\ge1}X^k/\Gamma(k)=Xe^X$ and $\Gamma(k+\frac12)\ge0.88\,\Gamma(k)$ for $k\ge1$).  Hence, by Lemma~\ref{lem:Phi-j}(v),
\[
 \sum_{j\ge0}\sum_s|\varphi^{(j)}_s|\frac{|r|^{s-1}}{|\Gamma(s)|}\le\frac C{|r|}\sum_{j\ge0}M_j\,\bigl((j+2)|r|\bigr)^{-1/2}\bigl(1+(j+2)|r|\bigr)^2e^{(j+2)|r|}<\infty,
\]
uniformly on compact subsets of $\Re r>0$, because $M_j=2(j+2)/\sqrt{(j+2)!}$.  So $\sum_jV_j$ converges absolutely and locally uniformly, and its sum is analytic in $\Re r>0$.  For $r>0$ the double series may be summed in the other order; by Lemma~\ref{lem:formal}(c),(a),
\[
 \sum_jV_j(r)=\sum_s\Bigl(\sum_j\varphi^{(j)}_s\Bigr)\frac{r^{s-1}}{\Gamma(s)}=\sum_su_s\frac{r^{s-1}}{\Gamma(s)}=U(r).
\]
Both sides are analytic in $\Re r>0$ (Lemma~\ref{lem:entire}), so they coincide on the half-plane.
\end{proof}

\begin{corollary}[Packet representation]\label{cor:exact-interval}
For $\Re r>0$,
\begin{equation}\label{eq:U-exact-interval}
 U(r)=\sum_{j\ge1}\sum_{m\ge0}T_{j,m}(r)+E(r)=\int_0^1\sum_{j\ge1}\mathsf W_j(v)\,e^{\varphi_r(j,v)}\,\dd v+E(r),
 \qquad T_{j,m}(r):=\int_0^1w_{j,m}(v)e^{\varphi_r(j,v)}\dd v,
\end{equation}
where the double series converges absolutely.  The term $E(r)$, the contribution of the negative half-line, satisfies
\[
 |E(r)|\le\frac1\pi\sum_{j\ge0}\frac{j/\rho+1/\rho^2}{\prod_{i=0}^j\sqrt{1+4i}},\qquad\rho:=\Re r;
 \qquad\text{in particular } |E(r)|\le\frac{0.82}{\rho}\quad(\rho\ge1).
\]
\end{corollary}

\begin{proof}
\emph{Splitting.}  Split each cut in \eqref{eq:Vj-def} into the intervals $(J-1,J)$, $J\le j$, and use Lemma~\ref{lem:Phi-j}(iii).  By \eqref{eq:Lpm-product},
\[
 \frac{1}{2\pi i}\Bigl(\prod_{t\le m}L_t^--\prod_{t\le m}L_t^+\Bigr)=\frac{\sin\theta_m(v)}{\pi2^{m+1}\prod_{t\le m}\sqrt{v+t+\frac14}},
\]
the sign coming from the orientation in \eqref{eq:Vj-def} (the lower side is run first).  For $J\ge1$ and $x=J-v$, $e^{xr}/\mathcal A_J(1-v)=e^{\varphi_r(J,v)}R_J(v)$, so the contribution of $(J-1,J)$ is $T_{J,m}(r)$ with $m=j-J$.  The intervals with $J\le0$ form $E(r)$.

\emph{Absolute convergence.}  It suffices to bound $I_j(\rho):=\frac1{2\pi}\int_{-\infty}^je^{x\rho}\mathcal J_j(x)\dd x$, where $\mathcal J_j:=|\Phi^{(j)}(x-i0)-\Phi^{(j)}(x+i0)|\le2|\Phi^{(j)}(x\pm i0)|$, since $\sum_{J,m}|T_{J,m}(r)|\le\sum_jI_j(\Re r)$.  Order the distances $|x-i|$, $0\le i\le j$, as $d_0\le d_1\le\dots\le d_j$; then $d_k\ge\lfloor k/2\rfloor$, since at most $2m$ integers lie at distance $<m$ from $x$, so $\prod_{i\le j}(1+4|x-i|)^{1/2}\ge\pi_j:=\prod_{k\le j}(1+4\lfloor k/2\rfloor)^{1/2}$; for $x=-y<0$ also $\prod_{i\le j}(1+4(y+i))^{1/2}\ge(1+4y)^{5/2}\pi'_j$ with $\pi'_j:=\prod_{i=5}^j(1+4i)^{1/2}$.  By Lemma~\ref{lem:Phi-j}(iv), for $j\ge5$ and $0<\rho\le R$,
\[
 I_j(\rho)\le\frac1\pi\Bigl(\frac{j^2e^{jR}}{\pi_j}+\frac{j+1}{6\,\pi'_j}\Bigr),
\]
which is summable in $j$ since $\pi_j,\pi'_j$ grow like $\sqrt{j!}$ up to geometric factors.  This justifies the rearrangement and the interchange with $\int_0^1\dd v$.

\emph{The term $E$.}  For $x=-y<0$, $|\Phi^{(j)}(x\pm i0)|\le(j+y)/\prod_i\sqrt{1+4i}$ and $\int_0^\infty e^{-\rho y}(j+y)\dd y=j/\rho+1/\rho^2$.  The constant is $\frac1\pi\sum_j(j+1)/\prod_{i\le j}\sqrt{1+4i}=0.8193795\ldots$
\end{proof}

\begin{remark}[Numerical check]
Computing $U(r)=Y(r)/(r^{3/2}e(r))$ from the series of $Y$, and independently the right-hand side of \eqref{eq:U-exact-interval} by quadrature, gives relative differences $2\cdot10^{-16}$, $6\cdot10^{-16}$, $1\cdot10^{-15}$ and $1.4\cdot10^{-12}$ at $r=0.5$, $1$, $2$ and $3$.
\end{remark}

\section{The packet phase and the saddle point}\label{sec:packet}

\subsection{The profile $R_j$ and the interval amplitudes}\label{sec:uniform-profile}

For $v\in[0,1]$ and $\Re t\ge1$ put
\[
 h_v(t):=\log(2\sqrt t+1)-\log(2\sqrt{t-v}+1)=\int_0^v\frac{\dd u}{\sqrt{t-u}\,(2\sqrt{t-u}+1)},\qquad q_v(t):=h_v(t)-\frac{v}{2t}.
\]
Since $\frac{1}{\sqrt z(2\sqrt z+1)}=\frac1{2z}-\frac1{4z^{3/2}}+O(|z|^{-2})$ uniformly for $z\notin(-\infty,0]$, $|z|\ge1$, integration in $u$ gives
\begin{equation}\label{eq:qv-expansion}
 q_v(t)=-\frac{v}{4t^{3/2}}+O(|t|^{-2}),
\end{equation}
uniformly in $v\in[0,1]$ and in the set $\mathcal T$ of points $t$ such that $t-u\notin(-\infty,0]$ and $|t-u|\ge1$ for all $u\in[0,1]$.  (These conditions give $|t|\le2|t-u|$, which controls the remainders.)  The set $\mathcal T$ contains $\{|\arg t|\le\frac\pi3,\ |t|\ge2\}$, and all points $\ell+\xi$ with $\ell\ge1$, $|\arg\xi|\le\frac\pi3$ and $|\xi|\ge1$.  The function $q_v$ is holomorphic in $t$.  Here $q_v$ is holomorphic for $\Re t>1$ and continuous up to $\Re t=1$.  Indeed $\Re(t-v)\ge0$ there, so $2\sqrt{t-v}+1\ne0$ for the principal root.  In particular $h_v(1)=\log3-\log(2\sqrt{1-v}+1)$ is finite also for $v=1$, where the integrand has the integrable singularity $(1-u)^{-1/2}$.

\begin{proposition}[Uniform Euler--Maclaurin estimate for the profile]\label{prop:Rj-EM}
There is a continuous $R:[0,1]\to(0,\infty)$ with
\begin{equation}\label{eq:logR-series}
 \log R(v)=\frac{v\gamma}{2}+\sum_{\ell\ge 1}q_v(\ell),
\end{equation}
the series converging uniformly on $[0,1]$, such that, uniformly for $v\in[0,1]$ as $j\to\infty$,
\begin{equation}\label{eq:Rj-refinement}
 \log R_j(v)=\log R(v)+\frac{v}{2\sqrt j}+O(j^{-1}),
 \qquad
 R_j(v)=R(v)\Bigl(1+\frac v2j^{-1/2}+O(j^{-1})\Bigr).
\end{equation}
In particular $C_R:=\sup_{j\ge1,\,v\in[0,1]}R_j(v)<\infty$.
\end{proposition}

\begin{proof}
By definition $\log R_j(v)=-\frac v2\log j+\sum_{\ell\le j}h_v(\ell)=\frac v2(H_j-\log j)+\sum_{\ell\le j}q_v(\ell)$, with $H_j=\sum_{\ell\le j}\ell^{-1}$.  By \eqref{eq:qv-expansion} (real $t$), $q_v(\ell)=O(\ell^{-3/2})$ uniformly, so $\sum_\ell q_v(\ell)$ converges uniformly and $R$ is continuous and positive.  Cauchy's inequality applied to \eqref{eq:qv-expansion} on the discs $|z-t|\le t/4$ gives $q_v'(t)=\frac{3v}{8t^{5/2}}+O(t^{-3})=O(t^{-5/2})$ for real $t\ge4$.  First-order Euler--Maclaurin on $[j,\infty)$ then gives $\sum_{\ell>j}q_v(\ell)=\int_j^\infty q_v-\frac12q_v(j)+O(\int_j^\infty|q_v'|)=-\frac{v}{2\sqrt j}+O(j^{-1})$.  With $H_j-\log j=\gamma+\frac1{2j}+O(j^{-2})$ this yields \eqref{eq:Rj-refinement}.  The bound $C_R<\infty$ follows from \eqref{eq:Rj-refinement} and continuity of $R$ for large $j$, and from finiteness for the remaining $j$.
\end{proof}

\begin{lemma}[Uniform packet majorant]\label{lem:packet-majorant}
For all $j\ge1$, $m\ge0$, $v\in[0,1]$: $|w_{j,m}(v)|\le C_Rb_m$, $|w_m(v)|\le C_Rb_m$, and $w_{j,m}(v)=w_m(v)+O(j^{-1/2}b_m)$.  Hence $|\mathsf W_j(v)|,|\mathsf W(v)|\le C_R\sum_mb_m$.
\end{lemma}

\begin{proof}
Use $|\sin\theta_m|\le1$, $m+v\le m+1$, $\prod_t\sqrt{v+t+\frac14}\ge\prod_t\sqrt{t+\frac14}$, and $R_j=R\,(1+O(j^{-1/2}))$ uniformly (Proposition~\ref{prop:Rj-EM}).
\end{proof}

\subsection{Holomorphic interpolation of the phase}\label{sec:B}

The packet phase $\varphi_r(j,v)$ is a priori defined only for integers $j$.  We construct a holomorphic interpolation and control all its derivatives in a sector.  Throughout, $\xi$ denotes the continuous packet variable, and
\[
 \mathcal S:=\{\xi\in\mathbb C:\ |\arg\xi|\le\pi/6,\ |\xi|\ge4\},\qquad \mathcal S':=\{\xi:\ |\arg\xi|\le\pi/3,\ |\xi|\ge1\}.
\]
For $\xi\in\mathcal S$, the disc $|z-\xi|\le|\xi|/4$ lies in $\mathcal S'$, and on it $|z|\ge\frac34|\xi|$.  Indeed $\arcsin\frac14<\frac\pi6$.  Estimates proved on $\mathcal S'$ therefore transfer, by Cauchy's inequality, to derivatives on $\mathcal S$.

Since $\log\mathcal A_j=j\log2+\frac12\log\Gamma(j+1)+\sum_{\ell\le j}\log\bigl(1+\frac{1}{2\sqrt\ell}\bigr)$, we define
\begin{equation}\label{eq:cplus}
\begin{split}
 c_+&:=\lim_{j\to\infty}\Bigl(\sum_{\ell\le j}\log\Bigl(1+\frac{1}{2\sqrt\ell}\Bigr)-\sqrt j+\frac18\log j\Bigr)\\
 &=\frac12\zeta\!\left(\tfrac12\right)-\frac18\gamma+\sum_{m\ge3}\frac{(-1)^{m+1}}{m\,2^m}\zeta\!\left(\tfrac m2\right)
 =-0.7130404230509238\ldots
\end{split}
\end{equation}

\begin{definition}[Interpolation of $\log\mathcal A_j$]\label{def:L}
Let $f(x):=\log\bigl(1+\frac{1}{2\sqrt x}\bigr)$ (principal branch, $\Re x>0$), and for $\Re\xi>-1$ put
\[
 S(\xi):=\sum_{\ell\ge1}\bigl[f(\ell)-f(\ell+\xi)\bigr],\qquad
 L(\xi):=\xi\log2+\tfrac12\log\Gamma(\xi+1)+S(\xi).
\]
Here $\log\Gamma(\xi+1)$ is the holomorphic branch on $\Re\xi>-1$ that is real for real $\xi$.  It is not the principal logarithm of $\Gamma(\xi+1)$: on the strips used below, $\Im\log\Gamma(\xi+1)$ is much larger than $\pi$.
For $\xi\in\mathcal S$ (or $\xi>0$) and $v\in[0,1]$, define $\varphi_r(\xi,v):=\xi r-L(\xi)-v\bigl(r-\frac12\log\xi\bigr)$ and $\Psi_r(\xi):=\varphi_r(\xi,0)$.  Note that $\varphi_r$ is affine in $r$ and that $\partial_\xi^2\varphi_r$ does not depend on $r$.
\end{definition}

\begin{lemma}[Basic properties]\label{lem:L-basic}
$S$ and $L$ are holomorphic in $\Re\xi>-1$, $L(j)=\log\mathcal A_j$ for every integer $j\ge0$, and hence $\varphi_r(j,v)$ coincides at integers with \eqref{eq:phase-def}.
\end{lemma}

\begin{proof}
For $\Re x>0$, $\Re\sqrt x>0$, so $1+\frac1{2\sqrt x}\neq0$ and $f$ is holomorphic; moreover $|f'(x)|\le C|x|^{-3/2}$ for $\Re x\ge\frac12$.  Hence $|f(\ell)-f(\ell+\xi)|\le C|\xi|\ell^{-3/2}$ locally uniformly, and the series converges.  For integer $j$ it telescopes to $\sum_{\ell\le j}f(\ell)$, and $\log(2\sqrt\ell+1)=\log2+\frac12\log\ell+f(\ell)$.
\end{proof}

\begin{lemma}[Asymptotics in a sector]\label{lem:L-sector}
There is $C$ such that for $\xi\in\mathcal S'$
\[
 L(\xi)=\xi\log2+\tfrac12\log\Gamma(\xi+1)+\sqrt\xi-\tfrac18\log\xi+c_++\frac{1}{6\sqrt\xi}+\mathcal E(\xi),
 \qquad|\mathcal E(\xi)|\le\frac{C}{|\xi|},
\]
with $c_+$ as in \eqref{eq:cplus}.
\end{lemma}

\begin{proof}
With $u=\frac1{2\sqrt x}$ we have $f(x)=u-\frac{u^2}2+\frac{u^3}3+f_4(x)$, where $|f_4(x)|\le C|u|^4\le C'|x|^{-2}$ for $\Re x>0$, $|x|\ge1$.  For $\Re a>0$, $a\ne1$, $\sum_{\ell\ge1}[\ell^{-a}-(\ell+\xi)^{-a}]=\zeta(a)-\zeta(a,1+\xi)$.  This holds for $\Re a>1$, and both sides are analytic in $\Re a>0$: the left side by absolute convergence, the right side with a removable singularity at $a=1$.  For $a=1$ the sum is $\psi(\xi+1)+\gamma$.  Hence
\[
 S(\xi)=\tfrac12\bigl[\zeta(\tfrac12)-\zeta(\tfrac12,1+\xi)\bigr]-\tfrac18\bigl[\psi(\xi+1)+\gamma\bigr]+\tfrac1{24}\bigl[\zeta(\tfrac32)-\zeta(\tfrac32,1+\xi)\bigr]+\sum_{\ell\ge1}\bigl[f_4(\ell)-f_4(\ell+\xi)\bigr].
\]
For $\xi\in\mathcal S'$, $|\ell+\xi|\ge\ell+\frac{|\xi|}2$, so $\sum_\ell|f_4(\ell+\xi)|\le C/|\xi|$.  We use two standard expansions, both uniform in $|\arg x|\le\pi-\delta$: the Hurwitz expansion $\zeta(a,x)=\frac{x^{1-a}}{a-1}+\frac12x^{-a}+O(|x|^{-\Re a-1})$ (DLMF 25.11.43), and $\psi(\xi+1)=\log\xi+\frac1{2\xi}+O(|\xi|^{-2})$ (DLMF 5.11.2).  They give
$-\zeta(\frac12,1+\xi)=2\sqrt\xi+\frac12\xi^{-1/2}+O(|\xi|^{-3/2})$ and $-\zeta(\frac32,1+\xi)=-2\xi^{-1/2}+O(|\xi|^{-3/2})$.  Collecting terms gives $\sqrt\xi-\frac18\log\xi+(\frac14-\frac1{12})\xi^{-1/2}+c_++O(|\xi|^{-1})$, with $c_+=\frac12\zeta(\frac12)-\frac18\gamma+\frac1{24}\zeta(\frac32)+\sum_\ell f_4(\ell)$, which is \eqref{eq:cplus}.
\end{proof}

\begin{lemma}[Cauchy estimates]\label{lem:cauchy}
For $\xi\in\mathcal S$ and $k\ge0$, $|\mathcal E^{(k)}(\xi)|\le C_k|\xi|^{-1-k}$.  For the digamma function,
\[
 \psi(\xi+1)=\log\xi+\frac1{2\xi}+O(|\xi|^{-2}),\qquad
 \psi'(\xi+1)=\frac1\xi-\frac1{2\xi^2}+O(|\xi|^{-3}),\qquad
 \psi''(\xi+1)=-\frac1{\xi^2}+O(|\xi|^{-3}),
\]
and, for $k\ge1$ (but not $k=0$, since $\psi$ grows like $\log\xi$), $|\psi^{(k)}(\xi+1)|\le C_k|\xi|^{-k}$, all uniformly on $\mathcal S$.
\end{lemma}

\begin{proof}
By Lemma~\ref{lem:L-sector}, $|\mathcal E|\le\frac{4C}{3|\xi|}$ on the disc $|z-\xi|\le|\xi|/4\subset\mathcal S'$.  Cauchy's inequality gives $|\mathcal E^{(k)}(\xi)|\le k!\,\frac{4C}{3|\xi|}(|\xi|/4)^{-k}$.  For $\psi$, let $\varrho(z):=\psi(z+1)-\log z-\frac1{2z}$, which satisfies $|\varrho(z)|\le C|z|^{-2}$ on $\mathcal S'$ (DLMF 5.11.2).  Cauchy's inequality bounds $\varrho^{(k)}$ by $C_k|\xi|^{-2-k}$, and the derivatives of $\log z+\frac1{2z}$ are explicit.
\end{proof}

\begin{proposition}[Derivatives of the packet phase]\label{prop:phase-derivatives}
Uniformly for $\xi\in\mathcal S$ and $v\in[0,1]$,
\begin{align*}
 \partial_\xi\varphi_r&=r-\log2-\tfrac12\log\xi-\frac{1}{2\sqrt\xi}+\frac{4v-1}{8\xi}+O(|\xi|^{-3/2}),\\
 \partial_\xi^2\varphi_r&=-\frac1{2\xi}+\frac{1}{4\xi^{3/2}}+\frac{1-4v}{8\xi^2}+O(|\xi|^{-5/2}),\\
 \partial_\xi^3\varphi_r&=\frac{1}{2\xi^2}-\frac{3}{8\xi^{5/2}}+O(|\xi|^{-3}),
 \qquad
 |\partial_\xi^k\varphi_r|\le C_k|\xi|^{1-k}\quad(k\ge2).
\end{align*}
In particular there is $\xi_0\ge4$ such that, for real $r$, $\varphi_r(\cdot,v)$ is real and strictly concave on $[\xi_0,\infty)$ for every $v$.
\end{proposition}

\begin{proof}
Differentiate Lemma~\ref{lem:L-sector} using Lemma~\ref{lem:cauchy}:
\begin{align*}
 L'&=\log2+\tfrac12\psi(\xi+1)+\tfrac1{2\sqrt\xi}-\tfrac1{8\xi}-\tfrac1{12}\xi^{-3/2}+\mathcal E',\\
 L''&=\tfrac12\psi'(\xi+1)-\tfrac14\xi^{-3/2}+\tfrac18\xi^{-2}+\tfrac18\xi^{-5/2}+\mathcal E'',\\
 L'''&=\tfrac12\psi''(\xi+1)+\tfrac38\xi^{-5/2}+O(|\xi|^{-3}).
\end{align*}
Add the derivatives $\frac{v}{2\xi}$, $-\frac{v}{2\xi^2}$, $\frac{v}{\xi^3}$ of $\frac v2\log\xi$.  The $v$-dependence is linear with bounded coefficients, whence the uniformity.  For real $\xi$ all quantities are real, and $\partial_\xi^2\varphi_r\le-\frac1{2\xi}+C\xi^{-3/2}<0$ for $\xi\ge\xi_0$.
\end{proof}

\subsection{The real saddle}\label{sec:real-saddle}

For real $r$ put $s=e^{-r}$, $\mu_r=e(r)^2/4=(1-s)^2/(4s^2)$, $\sigma_r=e(r)/\sqrt2$, and let $I_r:=[\mu_r/2,\,3\mu_r/2]$ be a \emph{real} interval.  All inequalities in the next proposition are between real numbers.

\begin{proposition}[Real saddle point]\label{prop:saddle-control}
For real $r\ge r_0$ and uniformly in $v\in[0,1]$:
\begin{enumerate}[leftmargin=2em,label=(\roman*)]
\item On $I_r$: $s^2\le-\partial_\xi^2\varphi_r\le 5s^2$, $|\partial_\xi^3\varphi_r|\le 33s^4$, and $|\partial_\xi^4\varphi_r|\le Cs^6$.
\item $\varphi_r(\cdot,v)$ has a unique critical point $\nu_v(r)$ in $[\xi_0,\infty)$.  It satisfies $\nu_v(r)=\mu_r+v-\frac12+O(s)$ and is the maximum of $\varphi_r(\cdot,v)$ on $[\xi_0,\infty)$.
\item $\sigma_v(r):=(-\partial_\xi^2\varphi_r(\nu_v,v))^{-1/2}=\sigma_r(1+\frac12s+O(s^2))$, and $\frac16\partial_\xi^3\varphi_r(\nu_v,v)\,\sigma_v^3=\frac{2}{3\sqrt2}s+O(s^2)$.
\item For $\xi=\nu_v+\sigma_v\tau\in I_r$:
$\displaystyle\varphi_r(\xi,v)=\varphi_r(\nu_v,v)-\frac{\tau^2}{2}+\frac{2}{3\sqrt2}s\tau^3+O\bigl(s^2(|\tau|^3+\tau^4)\bigr)$.
\item $\varphi_r(\nu_v,v)=\Psi_r(\mu_r)-v\log2-vs+O(s^2)$.
\item (Drop.)  For $\xi\in I_r$, $\varphi_r(\xi,v)\le\varphi_r(\nu_v,v)-\frac{s^2}{2}(\xi-\nu_v)^2$.  For real $\xi\ge\xi_0$ with $\xi\notin I_r$, $\varphi_r(\xi,v)\le\varphi_r(\nu_v,v)-\frac{1}{200s^2}-\frac{1}{10}\,\mathrm{dist}(\xi,I_r)$.
\end{enumerate}
\end{proposition}

\begin{proof}
(i) On $I_r$, $\mu_r^{-1}=4s^2(1+O(s))$; insert into Proposition~\ref{prop:phase-derivatives}.

(ii) With $\xi=\mu_r+\beta$, $|\beta|\le2$, we have
\[
 r-\log2-\tfrac12\log(\mu_r+\beta)=-\log(1-s)-\tfrac{\beta}{2\mu_r}+O(s^4)=s+\tfrac{s^2}{2}-2\beta s^2+O(s^3),
\]
together with $-\frac1{2\sqrt{\mu_r+\beta}}=-s-s^2+O(s^3)$ and $\frac{4v-1}{8(\mu_r+\beta)}=\frac{4v-1}{2}s^2+O(s^3)$.  Hence
\begin{equation}\label{eq:dphi-near-mu}
 \partial_\xi\varphi_r(\mu_r+\beta,v)=s^2(2v-1-2\beta)+O(s^3).
\end{equation}
At $\beta=v-\frac12\mp C's$ this has the sign $\pm$ for $C'$ large and $s$ small.  Strict concavity on $[\xi_0,\infty)$ then gives existence, uniqueness and maximality.

(iii) We have $-\partial_\xi^2\varphi_r(\nu_v)=\frac1{2\nu_v}-\frac1{4\nu_v^{3/2}}+O(s^4)=2s^2(1+s+O(s^2))$, so $\sigma_v=\frac{1}{\sqrt2s}(1-\frac s2+O(s^2))=\sigma_r(1+\frac s2+O(s^2))$.  Also $\partial_\xi^3\varphi_r(\nu_v)=8s^4(1+O(s))$ and $\sigma_v^3=(2\sqrt2s^3)^{-1}(1+O(s))$.

(iv) Use Taylor's formula with Lagrange remainder at $\nu_v$; the quartic remainder is $\le\frac1{24}\sup_{I_r}|\partial^4\varphi_r|\,\sigma_v^4\tau^4=O(s^2\tau^4)$.

(v) $\Psi_r(\nu_v)-\Psi_r(\mu_r)=O(s^2)$ since $\Psi_r'=\partial_\xi\varphi_r(\cdot,0)=O(s^2)$ between them, and $\lambda_{\nu_v}=r-\frac12\log\nu_v=\log2-\log(1-s)+O(s^2)=\log2+s+O(s^2)$.

(vi) The first bound follows from Taylor's formula at the maximum and (i).  At the endpoints of $I_r$, $|\xi-\nu_v|\ge\mu_r/2-1\sim\frac1{8s^2}$, so the drop is $\ge\frac{s^2}2(\mu_r/2-1)^2\ge\frac1{200s^2}$, and by (i) the slope has modulus $\ge s^2(\mu_r/2-1)\ge\frac1{10}$.  Beyond the endpoints, concavity propagates the slope.
\end{proof}

\subsection{The Gaussian prefactor and the limit profile $\mathfrak U$}\label{sec:packet-bridge}

\begin{proposition}[Merged Gaussian prefactor]\label{prop:merged-prefactor}
Let $r=x+iy$ with $x\ge x_0$ and $|y|\le x^2e^{-x}$ (in particular $r$ real), $s=e^{-r}$, $\mu_r=e(r)^2/4$, with principal branches.  Uniformly for complex $|\beta|\le2$,
\begin{align}
 \Psi_r(\mu_r+\beta)&=\frac18e^{2r}-\frac12e^r-\frac14r+\frac14-\frac14\log\pi-c_++O(|s|^2),\label{eq:Psi-local}\\
 -\partial_\xi^2\Psi_r(\mu_r+\beta)&=2s^2\bigl(1+s+O(|s|^2)\bigr),\qquad
 \sqrt{\frac{2\pi}{-\partial_\xi^2\Psi_r(\mu_r+\beta)}}=\sqrt\pi\,e^{r}\bigl(1-\tfrac12s+O(|s|^2)\bigr).\label{eq:Psi-second}
\end{align}
Consequently, with
\begin{equation}\label{eq:front-factor}
 \mathfrak P(r):=e^{1/4-c_+}\pi^{1/4}e(r)^{1/2}\exp\!\Bigl(\frac18e^{2r}-\frac12e^r+\frac14r\Bigr),
\end{equation}
\begin{equation}\label{eq:front-merged}
 e^{\Psi_r(\mu_r+\beta)}\sqrt{\frac{2\pi}{-\partial_\xi^2\Psi_r(\mu_r+\beta)}}=\mathfrak P(r)\bigl(1+O(|s|^2)\bigr).
\end{equation}
\end{proposition}

\begin{proof}
All expansions below are holomorphic in $s$ and use Lemma~\ref{lem:L-sector} and Stirling's formula on $\mathcal S'$; $\mu_r\in\mathcal S$ since $\arg\mu_r=O(x^2e^{-x})$.

\emph{Phase at $\mu=\mu_r$.}  Write $\frac12\log\Gamma(\mu+1)=\frac12\bigl[\mu\log\mu-\mu+\frac12\log(2\pi\mu)\bigr]+O(|\mu|^{-1})$.  With $\sqrt\mu=e(r)/2$ and $\log\mu=2\log e(r)-2\log2$,
\[
 \Psi_r(\mu)=\mu r-L(\mu)=-\mu\log(1-s)+\tfrac12\mu-\tfrac14\log\pi-\tfrac14\log e(r)-\tfrac12e(r)-c_+-\frac1{3e(r)}+O(|s|^2).
\]
Here we used $\mu r-\mu\log2-\frac12\mu\log\mu=\mu(r-\log e(r))=-\mu\log(1-s)$, $-\frac14\log(2\pi\mu)+\frac18\log\mu=-\frac14\log\pi-\frac14\log e(r)$, and $\frac1{6\sqrt\mu}=\frac1{3e(r)}$.  Now expand in $s$, with $\mu=(1-s)^2/(4s^2)$:
\begin{itemize}[leftmargin=2em]
\item $-\mu\log(1-s)=\frac1{4s}-\frac38+\frac{s}{12}+O(s^2)$;
\item $\frac12\mu=\frac1{8s^2}-\frac1{4s}+\frac18$;
\item $-\frac12e(r)=-\frac1{2s}+\frac12$;
\item $-\frac1{3e(r)}=-\frac s3+O(s^2)$;
\item $-\frac14\log e(r)=-\frac r4+\frac s4+O(s^2)$.
\end{itemize}
The terms in $s^{-1}$ add up to $-\frac1{2s}$, the constants to $\frac14$, and the terms in $s$ to $\frac1{12}-\frac13+\frac14=0$.  This gives \eqref{eq:Psi-local} at $\beta=0$.

\emph{Second derivative.}  By Proposition~\ref{prop:phase-derivatives} with $v=0$, $-\Psi_r''(\mu)=\frac1{2\mu}-\frac1{4\mu^{3/2}}+O(|\mu|^{-2})=2s^2(1+2s)-2s^3+O(|s|^4)$, which is \eqref{eq:Psi-second} at $\beta=0$.  The principal square root is taken, its argument being $O(x^2e^{-x})$.

\emph{Shift $\beta$.}  The computation leading to \eqref{eq:dphi-near-mu} uses only Proposition~\ref{prop:phase-derivatives}, which is uniform on $\mathcal S$, the identity $r-\frac12\log\mu_r=\log2-\log(1-s)$ (valid for $|y|\le x^2e^{-x}$, principal branches) and convergent expansions in $s$.  It therefore holds verbatim for complex $r$ in the sector, and gives $\Psi_r'(\mu+\beta)=O(|s|^2)$ for complex $|\beta|\le2$.  Moreover $|\Psi_r'''|=O(|s|^4)$, so changing $\mu$ to $\mu+\beta$ costs $O(|s|^2)$ in \eqref{eq:Psi-local} and a factor $1+O(|s|^2)$ in \eqref{eq:Psi-second}.

\emph{Product.}  The product equals $e^{1/4-c_+}\pi^{1/4}\exp(\frac18e^{2r}-\frac12e^r+\frac34r)(1-\frac12s+O(|s|^2))$.  Since $e(r)^{1/2}e^{r/4}=e^{3r/4}(1-s)^{1/2}=e^{3r/4}(1-\frac12s+O(|s|^2))$, this is $\mathfrak P(r)(1+O(|s|^2))$: the corrections of order $s$ of the phase and of the Gaussian factor cancel exactly.
\end{proof}

\begin{definition}[Limit profile and constant]\label{def:Ufrak}
Put
\begin{equation}\label{eq:U-bridge}
 \mathfrak U(r):=D(\log2)\,\mathfrak P(r)=e^{1/4-c_+}\pi^{1/4}D(\log2)\,e(r)^{1/2}\exp\Bigl(\frac18e^{2r}-\frac12e^r+\frac14r\Bigr),
\end{equation}
\begin{equation}\label{eq:kappa-formula}
 \kappa_0:=2^{-3/4}\pi^{-1/4}e^{1/4-c_A-c_+}D(\log2).
\end{equation}
\end{definition}

\subsection{The saddle point in a thin complex sector}\label{sec:H1}

For complex $r=x+iy$ with $y\neq0$, the phase $e^{iyj}$ adds a linear term $iy\sigma\tau$ to the local Gaussian.  For $|y|\le x^2e^{-x}$ the coefficient $y\sigma$ is of size $O(x^2)$, which is not small, and the main term is reduced by a factor of order $e^{-(y\sigma)^2/2}$, possibly $e^{-cx^4}$.  Error bounds in absolute value, of size $O(s^2)\mathfrak P(x)$, are therefore useless.  We proceed in two steps.
\begin{itemize}[leftmargin=2em]
\item Replace the lattice sum by an integral (cotangent kernel).  This costs a factor $e^{-2\pi\eta}$ on the horizontal sides, and a vertical-side term that is negligible because of the Gaussian drop of the phase away from the saddle.
\item Evaluate the integral through the \emph{complex} saddle point.  There the odd terms cancel exactly, and every remainder is measured against $|\mathfrak P(r)|$ itself.
\end{itemize}

\begin{lemma}[Holomorphic amplitude]\label{lem:hol-amplitude}
For $v\in[0,1]$ and $\Re\xi>0$ put
\[
 \delta_v(\xi):=\frac v2\bigl(\psi(\xi+1)-\log\xi\bigr)-\sum_{\ell\ge1}q_v(\ell+\xi).
\]
Then $\delta_v$ is holomorphic, and $\delta_v(j)=\log\bigl(R_j(v)/R(v)\bigr)$ for every integer $j\ge1$.  Uniformly in $v$:
\[
 \delta_v(\xi)=\frac{v}{2\sqrt\xi}+O(|\xi|^{-1})\ \ (\xi\in\mathcal S'),\qquad
 |\delta_v^{(k)}(\xi)|\le C_k|\xi|^{-1/2-k}\ \ (\xi\in\mathcal S,\ k\ge0).
\]
Hence $A(\xi,v):=\mathsf W(v)e^{\delta_v(\xi)}$ is holomorphic in $\xi$, satisfies $A(j,v)=\mathsf W_j(v)$, and $|A(\xi,v)|\le2C_R\sum_mb_m$ on $\mathcal S$ for $|\xi|$ large.
\end{lemma}

\begin{proof}
From the proof of Proposition~\ref{prop:Rj-EM}, $\log R_j=\frac v2(H_j-\log j)+\sum_{\ell\le j}q_v(\ell)$ and $\log R=\frac{v\gamma}2+\sum_{\ell\ge1}q_v(\ell)$.  With $H_j=\psi(j+1)+\gamma$, subtracting gives $\delta_v(j)$, since $\sum_{\ell\le j}q_v(\ell)-\sum_{\ell\ge1}q_v(\ell)=-\sum_{\ell\ge1}q_v(\ell+j)$.  For $\xi\in\mathcal S'$, all points $\ell+\xi$ lie in $\mathcal S'$ with $|\ell+\xi|\ge\ell+|\xi|/2$.  By \eqref{eq:qv-expansion}, $\sum_\ell q_v(\ell+\xi)=-\frac v4\zeta(\frac32,1+\xi)+O(|\xi|^{-1})=-\frac v2\xi^{-1/2}+O(|\xi|^{-1})$, and $\psi(\xi+1)-\log\xi=O(|\xi|^{-1})$; this gives the expansion on $\mathcal S'$.  The derivative bounds on $\mathcal S$ follow by Cauchy's inequality on the discs $|z-\xi|\le|\xi|/4\subset\mathcal S'$.  The bound on $A$ uses Lemma~\ref{lem:packet-majorant} and $|\delta_v|\le\log2$ for $|\xi|$ large.
\end{proof}

\begin{lemma}[Sum versus integral]\label{lem:sum-integral}
Let $a<b$ be integers, $\eta\ge1$, and $G$ holomorphic on a neighbourhood of $\mathcal R:=[a-\frac12,b+\frac12]\times[-\eta,\eta]$.  Then
\[
 \Bigl|\sum_{j=a}^bG(j)-\int_{a-1/2}^{b+1/2}G(t)\,\dd t\Bigr|\le 8(b-a+1)e^{-2\pi\eta}\sup_{\mathcal R}|G|+8\eta\sup_{\partial_{\mathrm{v}}\mathcal R}|G|,
\]
where $\partial_{\mathrm v}\mathcal R$ denotes the two vertical sides of $\mathcal R$.
\end{lemma}

\begin{proof}
The residues of $\pi\cot(\pi\xi)$ at the integers are $1$, so $\sum_{j=a}^bG(j)=\frac1{2\pi i}\oint_{\partial\mathcal R}G(\xi)\,\pi\cot(\pi\xi)\,\dd\xi$.  On the top side $\pi\cot\pi\xi=-i\pi+\epsilon$, and on the bottom side $\pi\cot\pi\xi=i\pi+\epsilon$, with $|\epsilon|\le4\pi e^{-2\pi\eta}$.  On the vertical sides, which lie on half-integer abscissae, $|\pi\cot\pi\xi|=\pi|\tanh(\pi\Im\xi)|\le\pi$.  The $\mp i\pi$ parts give $\frac12\int_{\text{bottom}}G+\frac12\int_{\text{top}}G$.  By Cauchy's theorem, each of these differs from $\int_{a-1/2}^{b+1/2}G$ by at most $2\eta\sup_{\partial_{\mathrm v}\mathcal R}|G|$.
\end{proof}

\begin{lemma}[The phase on a strip]\label{lem:strip}
Let $r=x+iy$ with $x\ge x_0$, $|y|\le x^2e^{-x}$, put $\mu_x:=e(x)^2/4$, and consider
\[
 \Sigma_x:=\{\xi=t+i\theta:\ \mu_x/2-1\le t\le3\mu_x/2+1,\ |\theta|\le e^{3x/2}\}\subset\mathcal S.
\]
Uniformly for $v\in[0,1]$ and $\xi\in\Sigma_x$:
\begin{enumerate}[leftmargin=2em,label=(\alph*)]
\item $|\partial_\xi^k\varphi_r(\xi,v)|\le C_ke^{-2(k-1)x}$ for $k\ge2$;
\item $\Re\,\partial_\xi^2\varphi_r(\xi,v)\le-e^{-2x}$;
\item $\Re\varphi_r(t+i\theta,v)\le\varphi_x(t,v)+C\theta^2e^{-2x}+|y\theta|\le\varphi_x(t,v)+Ce^{x}$.
\end{enumerate}
\end{lemma}

\begin{proof}
On $\Sigma_x$, $|\xi|\asymp\mu_x\asymp e^{2x}$ and $|\arg\xi|=O(e^{-x/2})$, so $\Sigma_x\subset\mathcal S$.  (a) is Proposition~\ref{prop:phase-derivatives}.  For (b), Proposition~\ref{prop:phase-derivatives} gives $\partial_\xi^2\varphi_r=-\frac1{2\xi}+O(e^{-3x})$, and
\[
 \Re\frac1{2\xi}=\frac{t}{2(t^2+\theta^2)}\ge\frac{1}{2t}\Bigl(1-\frac{\theta^2}{t^2}\Bigr)\ge\frac{1-O(e^{-x})}{3\mu_x+2}\ge\frac43e^{-2x}(1-O(e^{-x})),
\]
since $\mu_x^{-1}=4e(x)^{-2}\ge4e^{-2x}$.  For (c), $\varphi_r(\xi,v)=\varphi_x(\xi,v)+iy(\xi-v)$, so $\Re\varphi_r(t+i\theta,v)=\Re\varphi_x(t+i\theta,v)-y\theta$.  Taylor's formula in the vertical direction,
\[
 \varphi_x(t+i\theta)=\varphi_x(t)+i\theta\,\partial_\xi\varphi_x(t)-\theta^2\int_0^1(1-\tau)\,\partial_\xi^2\varphi_x(t+i\tau\theta)\,\dd\tau,
\]
together with the fact that $\partial_\xi\varphi_x(t)$ is real and with (a), gives $\Re\varphi_x(t+i\theta)\le\varphi_x(t)+\frac{\theta^2}2\sup_{\Sigma_x}|\partial_\xi^2\varphi_x|$.  Finally $\theta^2e^{-2x}\le e^x$ and $|y\theta|\le x^2e^{x/2}$.
\end{proof}

\begin{theorem}[Packet asymptotics in a thin complex sector]\label{thm:H1}
There are $x_0,C$ such that for $r=x+iy$ with $x\ge x_0$ and $|y|\le x^2e^{-x}$,
\[
 U(r)=\mathfrak P(r)\bigl(D(\log2)+\eta_1(r)\bigr),\qquad|\eta_1(r)|\le Ce^{-2x}.
\]
Since $D(\log2)>0$ (Proposition~\ref{prop:certified-D}), equivalently $U(r)=\mathfrak U(r)(1+\eta(r))$ with $|\eta(r)|\le C'e^{-2x}$.
\end{theorem}

\begin{proof}
Write $s:=e^{-r}$, so $|s|=e^{-x}$; $\mu:=\mu_r=e(r)^2/4$; $\mu_x:=e(x)^2/4$; and $\sigma_x:=e(x)/\sqrt2$.  Since $e(r)^2-e(x)^2=e^{2x}(e^{2iy}-1)-2e^x(e^{iy}-1)$, we have $|\Re\mu-\mu_x|\le Cx^4$, $|\Im\mu|\le Cx^2e^{x}$ and $\arg\mu=O(x^2e^{-x})$.  By Corollary~\ref{cor:exact-interval},
\[
 U(r)=\int_0^1\Sigma(r,v)\,\dd v+E(r),\qquad \Sigma(r,v):=\sum_{j\ge1}\mathsf W_j(v)\,e^{\varphi_r(j,v)},\qquad |E(r)|\le0.82/x.
\]
We prove $\Sigma(r,v)=\mathfrak P(r)\bigl(2^{-v}\mathsf W(v)+O(e^{-2x})\bigr)$ uniformly in $v$.  Integration over $v$ then gives the theorem, since $E(r)$ is negligible compared with $e^{-2x}|\mathfrak P(r)|$.  All error terms below are compared with $e^{-2x}|\mathfrak P(r)|$.

\emph{Step 1 (size of the target).}  $\Re(e^{2r}-e^{2x})=e^{2x}(\cos2y-1)\ge-2x^4$ and $\Re(e^r-e^x)\le0$, so $|\mathfrak P(r)|\ge c\,\mathfrak P(x)e^{-x^4/4}$.  On the real axis, by Proposition~\ref{prop:saddle-control}(ii),(v) and Proposition~\ref{prop:merged-prefactor} with $y=0$, we have $\varphi_x(j,v)\le\varphi_x(\nu_x,v)$ for integers $j\ge\xi_0$, where $\nu_x:=\nu_v(x)$, and $e^{\varphi_x(\nu_x,v)}\le C\mathfrak P(x)e^{-x}$.

\emph{Step 2 (complex saddle).}  As in the proof of Proposition~\ref{prop:merged-prefactor} (shift $\beta$), the computation leading to \eqref{eq:dphi-near-mu} holds verbatim for complex $r$ in the sector.  Hence, for complex $|\beta|\le2$,
\[
 \partial_\xi\varphi_r(\mu+\beta,v)=s^2(2v-1-2\beta)+O(|s|^3).
\]
By Rouché's theorem, comparing with $s^2(2v-1-2\beta)$ on the circle $|\beta-(v-\frac12)|=C'|s|$ with $C'$ large, there is exactly one zero $\xi_c=\xi_c(r,v)$ with $|\xi_c-(\mu+v-\frac12)|\le C'|s|$.  We now evaluate everything at $\xi_c$.
\begin{itemize}[leftmargin=2em]
\item \emph{Phase.}  Since $\Psi_r'(\mu)=O(|s|^2)$ and $|\Psi_r''|=O(|s|^2)$ near $\mu$, we get $\Psi_r(\xi_c)=\Psi_r(\mu)+O(|s|^2)$.  Since $r-\frac12\log\xi_c=\log2+s+O(|s|^2)$, it follows that $\varphi_r(\xi_c,v)=\Psi_r(\mu)-v\log2-vs+O(|s|^2)$.
\item \emph{Amplitude.}  $\delta_v(\xi_c)=\frac{v}{2\sqrt{\xi_c}}+O(|s|^2)=vs+O(|s|^2)$, because $\frac1{2\sqrt{\xi_c}}=\frac{s}{1-s}+O(|s|^3)$.
\item \emph{Curvature.}  $-\partial_\xi^2\varphi_r(\xi_c,v)=-\Psi_r''(\xi_c)+\frac{v}{2\xi_c^2}=-\Psi_r''(\mu)(1+O(|s|^2))$, using $|\Psi_r'''|=O(|s|^4)$ and $\xi_c-\mu=O(1)$.
\end{itemize}
With Proposition~\ref{prop:merged-prefactor} and $(1+vs)e^{-vs}=1+O(|s|^2)$ this gives
\begin{equation}\label{eq:H1-main}
 \mathsf W(v)\,e^{\delta_v(\xi_c)+\varphi_r(\xi_c,v)}\sqrt{\frac{2\pi}{-\partial_\xi^2\varphi_r(\xi_c,v)}}=\mathfrak P(r)\bigl(2^{-v}\mathsf W(v)+O(|s|^2)\bigr),
\end{equation}
\begin{equation}\label{eq:H1-size}
 \bigl|e^{\varphi_r(\xi_c,v)}\bigr|\,\sigma_x\le C|\mathfrak P(r)|.
\end{equation}
The second bound does not involve $\mathsf W(v)$, which may vanish for some $v$.

\emph{Step 3 (window and lattice).}  Let $a:=\lceil\mu_x/2\rceil$, $b:=\lfloor3\mu_x/2\rfloor$, $\eta:=e^{3x/2}$, and $G(\xi):=A(\xi,v)e^{\varphi_r(\xi,v)}$.  The rectangle $\mathcal R$ of Lemma~\ref{lem:sum-integral} is contained in $\Sigma_x$.
\begin{itemize}[leftmargin=2em]
\item By Lemmas~\ref{lem:hol-amplitude} and~\ref{lem:strip}(c), $\sup_{\mathcal R}|G|\le C\sup_t e^{\varphi_x(t,v)+Ce^x}\le C\mathfrak P(x)e^{Ce^x}$.
\item On the vertical sides $t\in\{a-\frac12,b+\frac12\}$, which are at distance $\le1$ from the endpoints of $I_x$, we have $\varphi_x(t,v)\le\varphi_x(\nu_x,v)-\frac{e^{2x}}{200}$.  If $t\notin I_x$, this is the second inequality of Proposition~\ref{prop:saddle-control}(vi).  If $t\in I_x$, then $|t-\nu_x|\ge\frac{\mu_x}2-2$, and the first inequality gives a drop of at least $\frac{e^{-2x}}2\bigl(\frac{\mu_x}2-2\bigr)^2\ge\frac{e^{2x}}{200}$ for $x$ large.  Hence $\sup_{\partial_{\mathrm v}\mathcal R}|G|\le C\mathfrak P(x)e^{-e^{2x}/300}$.
\end{itemize}
By Lemma~\ref{lem:sum-integral} and Step~1,
\[
 \sum_{j=a}^bG(j)=\int_{a-1/2}^{b+1/2}G+O\bigl(\mathfrak P(x)(\mu_xe^{-2\pi e^{3x/2}+Ce^x}+e^{3x/2}e^{-e^{2x}/300})\bigr),
\]
and the error is $O(e^{-3x}|\mathfrak P(r)|)$, because $|\mathfrak P(r)|\ge c\mathfrak P(x)e^{-x^4/4}$.  The integers $j\notin[a,b]$ satisfy $|\mathsf W_je^{\varphi_r(j,v)}|=|\mathsf W_j|e^{\varphi_x(j,v)}$.  The integers of $I_x$ are exactly $a,\dots,b$, so every such $j$ lies outside $I_x$.  We split them into two groups.
\begin{itemize}[leftmargin=2em]
\item \emph{Indices $j\ge\xi_0$.}  By the second inequality of Proposition~\ref{prop:saddle-control}(vi),
\[
 e^{\varphi_x(j,v)}\le e^{\varphi_x(\nu_x,v)}
 e^{-e^{2x}/200}e^{-\mathrm{dist}(j,I_x)/10}.
\]
At most two integers have $\mathrm{dist}(j,I_x)\in[d,d+1)$, so their total contribution is at most
\[
 C\mathfrak P(x)e^{-e^{2x}/200}\sum_{d\ge0}e^{-d/10}.
\]
\item \emph{Indices $j<\xi_0$.}  Here $\varphi_x(j,v)=jx-L(j)-v(x-\frac12\log j)\le\xi_0x+C$, since $L(j)\ge0$.  These finitely many indices contribute at most $C\sup_v|\mathsf W_j(v)|\,e^{\xi_0x}=O(e^{\xi_0x})$, without any factor $\mathfrak P(x)$.
\end{itemize}
Both contributions are $O(e^{-3x}|\mathfrak P(r)|)$, because $\log|\mathfrak P(r)|\ge\frac18e^{2x}-O(e^x)-\frac{x^4}4$ by Step~1.

\emph{Step 4 (contour through the complex saddle).}  We have $|\Im\xi_c|\le|\Im\mu|+C\le Cx^2e^{x}<\eta$, and $|\Re\xi_c-\mu_x|\le Cx^4$.  By Cauchy's theorem in $\mathcal R$, replace $[a-\frac12,b+\frac12]$ by the horizontal segment
\[
 \Gamma_c:=\{\xi_c+u:\ u\in[u_-,u_+]\},\qquad u_\pm:=\bigl(b+\tfrac12\bigr)\text{ resp. }\bigl(a-\tfrac12\bigr)-\Re\xi_c,
\]
joined to the real axis by two vertical pieces lying on $\partial_{\mathrm v}\mathcal R$.  On these pieces $|G|$ is controlled as in Step~3.

\emph{Decay along $\Gamma_c$.}  Since $\partial_\xi\varphi_r(\xi_c,v)=0$,
\[
 \varphi_r(\xi_c+u,v)-\varphi_r(\xi_c,v)=\int_0^u(u-w)\,\partial_\xi^2\varphi_r(\xi_c+w,v)\,\dd w,
\]
and $\Gamma_c\subset\Sigma_x$.  So Lemma~\ref{lem:strip}(b) gives, for \emph{all} $u\in[u_-,u_+]$,
\begin{equation}\label{eq:decay-Gamma}
 \Re\bigl[\varphi_r(\xi_c+u,v)-\varphi_r(\xi_c,v)\bigr]\le-\tfrac12e^{-2x}u^2.
\end{equation}
Put $T:=\sqrt{12x}$.  Since $\frac12e^{-2x}(T\sigma_x)^2=3x(1-e^{-x})^2$, the part $|u|>T\sigma_x$ contributes at most
\[
 C\bigl|e^{\varphi_r(\xi_c)}\bigr|\int_{|u|>T\sigma_x}e^{-e^{-2x}u^2/2}\dd u\le C\bigl|e^{\varphi_r(\xi_c)}\bigr|\sigma_xe^{-3x}=O(e^{-3x}|\mathfrak P(r)|),
\]
by \eqref{eq:H1-size} and the bound on $|A|$.

\emph{Local part.}  For $|u|\le T\sigma_x$ write $G(\xi_c+u)=\mathsf W(v)\,e^{\delta_v(\xi_c)+\varphi_r(\xi_c,v)}\,e^{\frac12\varphi''_cu^2}\,e^{\mathcal Q(u)}$, where $\varphi''_c:=\partial_\xi^2\varphi_r(\xi_c,v)$ and
\[
 \mathcal Q(u):=\tfrac16\varphi'''_cu^3+\delta'_v(\xi_c)u+\mathcal R_4(u),\qquad |\mathcal R_4(u)|\le C\bigl(e^{-6x}u^4+e^{-5x}u^2\bigr).
\]
Here $\varphi'''_c=\partial_\xi^3\varphi_r(\xi_c,v)$, and the remainder bound follows from Lemma~\ref{lem:strip}(a) and Lemma~\ref{lem:hol-amplitude} with $k=2$; no division by $\mathsf W(v)$ is involved.  For $|u|\le T\sigma_x$, $|\mathcal Q(u)|=O(e^{-x}x^{3/2})\to0$, so
\[
 e^{\mathcal Q(u)}=1+\tfrac16\varphi'''_cu^3+\delta'_v(\xi_c)u+O\bigl(e^{-2x}(1+(u/\sigma_x)^6)\bigr).
\]
The interval $[-T\sigma_x,T\sigma_x]$ is symmetric and the weight $e^{\frac12\varphi''_cu^2}$ is even, so the two odd terms integrate to exactly $0$.  Moreover:
\begin{itemize}[leftmargin=2em]
\item By Lemma~\ref{lem:strip}(b), $\Re(-\varphi''_c)\ge e^{-2x}$.  Hence $\int_{|u|\le T\sigma_x}e^{\frac12\varphi''_cu^2}\dd u=\sqrt{2\pi/(-\varphi''_c)}\,\bigl(1+O(e^{-3x})\bigr)$, with the principal root.
\item The remainder integrates to $O(e^{-2x}\sigma_x)$.
\end{itemize}
By \eqref{eq:H1-main}--\eqref{eq:H1-size} and the bound on $|\mathsf W|$,
\[
 \int_{\Gamma_c}G=\mathsf W(v)e^{\delta_v(\xi_c)+\varphi_r(\xi_c,v)}\sqrt{\frac{2\pi}{-\varphi''_c}}+O(e^{-2x}|\mathfrak P(r)|)=\mathfrak P(r)\bigl(2^{-v}\mathsf W(v)+O(e^{-2x})\bigr).
\]

\emph{Step 5.}  Combining Steps~3 and~4, $\Sigma(r,v)=\mathfrak P(r)(2^{-v}\mathsf W(v)+O(e^{-2x}))$ uniformly in $v$.  Integrating over $v\in[0,1]$ and using $\int_0^12^{-v}\mathsf W=D(\log2)$ gives the theorem.
\end{proof}

\begin{corollary}[Real axis]\label{lem:logH}
As $x\to+\infty$, $U(x)=\mathfrak U(x)\bigl(1+O(e^{-2x})\bigr)$.  There is $C$ such that $\bigl|\log H(\sqrt x)-\frac18e^{2x}+\frac12e^x\bigr|\le Cx$ for all $x\ge1$.
\end{corollary}

\begin{proof}
The first statement is Theorem~\ref{thm:H1} with $y=0$.  Since $H(\sqrt x)=Y(x)=x^{3/2}e(x)U(x)$, it gives $\log H(\sqrt x)=\frac18e^{2x}-\frac12e^x+O(x)$ for large $x$.  On compact subsets of $[1,\infty)$, $\log H(\sqrt x)$ is continuous because $H(\sqrt x)>0$.
\end{proof}

\section{Coefficient extraction: proof of Theorem~\ref{thm:A}}\label{sec:rigorous-D}

Fix $n$ large and put $\rho:=r_n$.  Then
\[
 \widehat p_n=\frac{\rho^{-n/2}}{2\pi}\int_{-\pi}^{\pi}H\bigl(\sqrt\rho\,e^{i\theta}\bigr)e^{-in\theta}\,\dd\theta .
\]
We split the circle into four arcs:
\begin{itemize}[leftmargin=2em]
\item the central arc $|\theta|\le\theta_0:=\rho^{1/2}e^{-\rho}$, handled by Theorem~\ref{thm:H1};
\item the arcs $\theta_0\le|\theta|\le\pi/6$, handled by Lemma~\ref{lem:intermediate};
\item the arcs where $\cos2\theta\le\frac12$, handled by Lemma~\ref{lem:abel-ray};
\item the arc $\theta\in[5\pi/6,7\pi/6]$ (that is, $|\theta-\pi|\le\pi/6$ with $\theta$ taken modulo $2\pi$, which covers both sides of the negative axis), handled by Theorem~\ref{thm:H2}.
\end{itemize}

\subsection{Away from the real axis}

\begin{lemma}[Abel-ray decay]\label{lem:abel-ray}
In this lemma $s$ denotes $|w|^2$ (not $e^{-r}$).  There is $s_0$ such that for $s\ge s_0$ and every $\theta$ with $\gamma:=1-\cos2\theta\ge e^{-s/2}$,
\[
 |H(\sqrt s\,e^{i\theta})|\le2e^{-4s}H(\sqrt s).
\]
\end{lemma}

\begin{proof}
\emph{Ray identity.}  The coefficient identity of Proposition~\ref{prop:abel-shift}, written for the entire function $H$, gives for every complex $w$
\[
 H(w)=e(w^2)\Bigl[\frac{1}{4\sqrt\pi}+\frac{w}{2\sqrt\pi}\int_0^1H(w\sqrt t)\,\kappa(t)\,\dd t\Bigr],\qquad\kappa(t):=t^{-3/2}(1-t)^{-1/2},
\]
since both sides are power series in $w$ with the same coefficients.  Fix $\theta$ and put $g(s):=|H(\sqrt se^{i\theta})|/H(\sqrt s)\le1$, $A(s):=H(\sqrt s)/e(s)$ and $q(s):=|e(se^{2i\theta})|/e(s)$.  The direction is preserved along the ray $w\sqrt t$, so
\[
 g(s)\le q(s)\Bigl[a(s)+\int_0^1g(st)\,\mu_s(\dd t)\Bigr],\qquad a(s):=\frac{1}{4\sqrt\pi A(s)},\quad\mu_s(\dd t):=\frac{\sqrt s\,H(\sqrt{st})\kappa(t)}{2\sqrt\pi A(s)}\dd t,
\]
and $a(s)+\mu_s([0,1])=1$, by the same identity at $\theta=0$.

\emph{Constants.}  Let $C_H$ be the constant of Corollary~\ref{lem:logH}, so that $|\log H(\sqrt x)-F(x)|\le C_Hx$ for $x\ge1$, with $F(x):=\frac18e^{2x}-\frac12e^x$.  Put
\[
 C_1:=10C_H+60,\qquad \Delta_u:=C_1u\,e^{-2u}.
\]
Choose $s_0$, depending only on $C_H$, such that the following hold for all $u\ge s_0-1$:
\begin{itemize}[leftmargin=2em]
\item $\Delta_u\le0.1$, $e^{-u}\le0.02$, $u\ge4$, and $\frac12\log u+\log\sqrt\pi\le u$;
\item $u/(u-\Delta_u)\le2$, $u-\Delta_u\ge1$, and $(1+C_H)u+\frac12e^u\le\frac1{72}e^{2u}$;
\end{itemize}
and, for $s\ge s_0$:
\begin{itemize}[leftmargin=2em]
\item $e^{-e^{2(s-1)}/9}+e^{-10(s-1)}\le e^{-9(s-1)}$ and $20e\cdot e^{-s/2}\le s-1$;
\item $\exp\bigl(-e^{3s/2-2}/(8C_1)\bigr)\le e^{-4s}$ and $4e^9e^{-17s/2}\le e^{-4s}$.
\end{itemize}
All of these hold for $u$, resp.\ $s$, large enough.

\emph{Small forcing.}  For $u\ge s_0-1$, $a(u)=\frac{e(u)}{4\sqrt\pi H(\sqrt u)}\le\exp\bigl(u-F(u)+C_Hu\bigr)\le e^{-e^{2u}/9}$.

\emph{Concentration of $\mu_u$.}  The function $x\mapsto H(\sqrt x)/x=\sum_{m\ge2}\widehat p_mx^{m/2-1}$ is increasing.  Hence, for $ut\le u-\Delta_u$,
\[
 H(\sqrt{ut})\le\frac{ut}{u-\Delta_u}H(\sqrt{u-\Delta_u})\le2t\,H(\sqrt{u-\Delta_u}).
\]
Since $\int_0^1t\,\kappa(t)\,\dd t=\int_0^1t^{-1/2}(1-t)^{-1/2}\dd t=\pi$ and $e(u)\le e^u$,
\[
 \mu_u\bigl([0,1-\Delta_u/u]\bigr)\le\frac{\sqrt u\,e(u)}{2\sqrt\pi\,H(\sqrt u)}\cdot2\pi\,H(\sqrt{u-\Delta_u})
 \le\sqrt\pi\,u^{1/2}e^u\,\frac{H(\sqrt{u-\Delta_u})}{H(\sqrt u)}.
\]
By Corollary~\ref{lem:logH}, $\log\frac{H(\sqrt{u-\Delta})}{H(\sqrt u)}\le-\bigl(F(u)-F(u-\Delta)\bigr)+2C_Hu$.  From $1-e^{-y}\ge y(1-y/2)$ and $1-e^{-y}\le y$, for $\Delta=\Delta_u\le0.1$ and $e^{-u}\le0.02$,
\[
 F(u)-F(u-\Delta)\ge\tfrac14e^{2u}\Delta(1-\Delta)-\tfrac12e^u\Delta=C_1u\Bigl(\frac{1-\Delta}4-\frac{e^{-u}}2\Bigr)\ge\frac{C_1u}5.
\]
Hence, by the choice of $C_1$,
\[
 \log\mu_u\bigl([0,1-\Delta_u/u]\bigr)\le2u-\tfrac{C_1}5u+2C_Hu=-10u.
\]
This is where $C_1$ must be large: it has to absorb the factor $\sqrt\pi\,u^{1/2}e^u\le e^{2u}$ coming from the normalisation of $\mu_u$, and the error $e^{2C_Hu}$ of Corollary~\ref{lem:logH}.

\emph{One step.}  Fix $s\ge s_0$ and $u\in[s-1,s]$.  Split $\int_0^1g(ut)\mu_u(\dd t)$ at $t=1-\Delta_u/u$.
\begin{itemize}[leftmargin=2em]
\item On $[0,1-\Delta_u/u]$, use $g\le1$ and the concentration bound.
\item On the rest, $ut\in[u-\Delta_u,u]$ and $\mu_u$ has mass $\le1$.
\end{itemize}
Since $\Delta_u$ is decreasing in $u$, $\Delta_u\le\Delta':=\Delta_{s-1}$, and we get
\begin{equation}\label{eq:abel-ray-step}
 g(u)\le q(u)\Bigl[\varepsilon+\sup_{[u-\Delta',u]}g\Bigr],\qquad \varepsilon:=e^{-9(s-1)}\ge a(u)+e^{-10u}.
\end{equation}

\emph{Contraction.}  With $z=ue^{2i\theta}$ we have $\Re z=u(1-\gamma)$ and $|e^z-1|\le e^{\Re z}+1$, so $q(u)\le e^{-\gamma u}\frac{1+e^{-u(1-\gamma)}}{1-e^{-u}}$.
\begin{itemize}[leftmargin=2em]
\item If $\gamma u\le1$, then $e^{-u(1-\gamma)}\le e^{1-u}$, so $q(u)\le e^{-\gamma u}(1+5e^{-u})$ since $u\ge4$.  Thus $1-q(u)\ge\frac{\gamma u}2-5e^{-u}\ge\frac{\gamma u}4$, because $\gamma\ge e^{-s/2}$ and $u\ge s-1$ with $s$ large.
\item If $\gamma u>1$, then $q(u)\le\frac{e^{u-1}+1}{e^u-1}\le0.4$.
\end{itemize}
Hence $q\le q_*$ on $[s-1,s]$, with $1-q_*\ge\min\bigl(0.6,\ e^{-s/2}(s-1)/4\bigr)$.

\emph{Iteration.}  Let $k:=\lfloor1/\Delta'\rfloor\ge\frac1{2\Delta'}=\frac{e^{2(s-1)}}{2C_1(s-1)}$, and $G_i:=\sup\{g(u):u\in[s-1+i\Delta',s]\}$ for $0\le i\le k$.  If $u\in[s-1+(i+1)\Delta',s]$, then $[u-\Delta',u]\subset[s-1+i\Delta',s]$.  So \eqref{eq:abel-ray-step} gives $G_{i+1}\le q_*(\varepsilon+G_i)$, with $G_0\le1$.  Therefore
\[
 g(s)\le G_k\le q_*^k+\frac{\varepsilon}{1-q_*}\le\exp\Bigl(-\frac{e^{2(s-1)}}{2C_1(s-1)}\min\Bigl(0.6,\frac{e^{-s/2}(s-1)}4\Bigr)\Bigr)+\frac{e^{-9(s-1)}}{\min(0.6,\,e^{-s/2}(s-1)/4)}.
\]
The first term is $\le\exp\bigl(-e^{3s/2-2}/(8C_1)\bigr)$ and the second is $\le4e^9e^{-17s/2}$.  Both are $\le e^{-4s}$ for $s\ge s_0$, whence $g(s)\le2e^{-4s}$.
\end{proof}

\begin{lemma}[Intermediate arcs]\label{lem:intermediate}
There is $c>0$ such that, for $\rho$ large and $\theta_0=\rho^{1/2}e^{-\rho}\le|\theta|\le\pi/6$,
\[
 |H(\sqrt\rho\,e^{i\theta})|\le e^{-c\rho^2}H(\sqrt\rho).
\]
\end{lemma}

\begin{proof}
Put $r:=\rho e^{2i\theta}$ and $x:=\Re r=\rho\cos2\theta\ge\rho/2$.  Here $w=\sqrt r$ on the principal sheet, so $H(w)=r^{3/2}e(r)U(r)$, and Corollary~\ref{cor:exact-interval} applies.  By Lemma~\ref{lem:packet-majorant} and $|e^{-v\lambda_j}|=e^{-vx}j^{v/2}\le1+\sqrt je^{-x}$,
\[
 |U(r)|\le C\sum_{j\ge1}\frac{e^{jx}}{\mathcal A_j}\bigl(1+\sqrt je^{-x}\bigr)+\frac{0.82}{x}.
\]
The function $\Psi_x(j)=jx-\log\mathcal A_j$ is concave in $j$, with increments $x-\log(2\sqrt{j+1}+1)$, which are $\le-\log2$ for $j\ge e^{2x}$.  By Lemma~\ref{lem:L-sector} and Stirling's formula, its maximum is $\frac18e^{2x}-\frac12e^x+O(x)$, so the sum is $\exp(\frac18e^{2x}-\frac12e^x+O(x))$.  With Corollary~\ref{lem:logH} for $H(\sqrt\rho)$, and writing $x=\rho(1-\delta)$ with $\delta=2\sin^2\theta\ge8\theta^2/\pi^2$,
\[
 \log\frac{|H(w)|}{H(\sqrt\rho)}\le-\frac18e^{2\rho}\bigl(1-e^{-2\rho\delta}\bigr)+\frac12e^\rho\bigl(1-e^{-\rho\delta}\bigr)+C\rho
 \le-\frac1{20}e^{2\rho}\min(\rho\delta,1)+C\rho,
\]
using $1-e^{-y}\ge\frac12\min(y,1)$.  For $|\theta|\ge\theta_0$, $e^{2\rho}\rho\delta\ge\frac{8}{\pi^2}\rho^2$.
\end{proof}
\subsection{The negative direction}\label{sec:H2}

Near the negative axis ($\theta$ close to $\pi$ modulo $2\pi$), Lemma~\ref{lem:abel-ray} does not apply, since $|e(w^2)|\approx e^{|w|^2}$.  Along rays close to the negative axis, however, the Abel equation acquires a \emph{negative} sign, and the positivity of the Abel quadratic form turns this sign into a bound.

\begin{lemma}[Positivity of the Abel form]\label{lem:abel-positive}
For every $S>0$ and every $d\in L^2(0,S)$ (complex-valued),
$\Re\int_0^S\overline{d(s)}\,(I^{1/2}d)(s)\,\dd s\ge0$.
\end{lemma}

\begin{proof}
\emph{Absolute convergence.}  By the Schur test, $\iint_{[0,S]^2}|d(s)||d(\sigma)||s-\sigma|^{-1/2}\dd s\,\dd\sigma\le4\sqrt S\,\|d\|_2^2<\infty$.  So all integrals below converge absolutely.

\emph{Symmetrisation.}  The kernel $|s-\sigma|^{-1/2}$ is real and symmetric, so the full double integral is the triangular integral plus its complex conjugate:
\[
 \Re\int_0^S\bar d\,I^{1/2}d=\frac{1}{2\sqrt\pi}\iint_{[0,S]^2}\overline{d(s)}\,d(\sigma)\,|s-\sigma|^{-1/2}\,\dd\sigma\,\dd s.
\]

\emph{Subordination.}  To avoid any regularisation of the singular kernel in Fourier space, write $|x|^{-1/2}=\frac1{\sqrt\pi}\int_0^\infty t^{-1/2}e^{-t|x|}\,\dd t$ for $x\ne0$.  By Fubini's theorem, justified by the absolute convergence above,
\[
 \iint\overline{d(s)}\,d(\sigma)\,|s-\sigma|^{-1/2}=\frac1{\sqrt\pi}\int_0^\infty t^{-1/2}\,Q_t\,\dd t,\qquad Q_t:=\iint\overline{d(s)}\,d(\sigma)\,e^{-t|s-\sigma|}\,\dd s\,\dd\sigma .
\]

\emph{Positivity of each $Q_t$.}  For each $t>0$ the kernel $e^{-t|x|}$ is integrable, with Fourier transform $\frac{2t}{t^2+\omega^2}>0$.  Extending $d$ by $0$, Plancherel's theorem gives
\[
 Q_t=\frac1{2\pi}\int_{\mathbb R}|\widehat d(\omega)|^2\,\frac{2t}{t^2+\omega^2}\,\dd\omega\ge0.
\]
Hence the double integral is $\ge0$.
\end{proof}
\paragraph{Ray equation.}  For a direction $\theta$ put $q_\theta(\sigma):=H(\sqrt\sigma e^{i\theta})\sigma^{-3/2}$, $f_\theta(\sigma):=\frac{e(\sigma e^{2i\theta})}{4\sqrt\pi\,\sigma^{3/2}}$ and $\beta_\theta(\sigma):=\frac12e^{i\theta}e(\sigma e^{2i\theta})$.  The power-series identity in the proof of Lemma~\ref{lem:abel-ray}, after the substitution $\sigma'=\sigma t$, reads
\begin{equation}\label{eq:ray-equation}
 q_\theta=f_\theta+\beta_\theta\,I^{1/2}q_\theta\qquad\text{on }(0,\infty).
\end{equation}
For $\theta=0$ this is \eqref{eq:Abel-Y} divided by $r^{3/2}$; for $\theta=\pi$ the coefficient $\beta_\pi=-\frac12e(\sigma)$ is negative, which is the source of the cancellation.

\begin{proposition}[Energy estimate near the negative axis]\label{prop:energy}
There are $C,\rho_0$ such that for $\rho\ge\rho_0$ and $|\theta-\pi|\le\theta_1(\rho)/2$, with $\theta_1(\rho):=\frac{1}{8(\rho+2)}$,
\[
 |H(\sqrt\rho\,e^{i\theta})|\le C\rho^{3/2}e^{2\rho}.
\]
\end{proposition}

\begin{proof}
Let $\theta=\pi+\vartheta$ with $|\vartheta|\le\theta_1$, and set $S:=\rho+1$ and $d:=q_\theta-f_\theta$.  Near $0$, $q_\theta,f_\theta\sim\frac{e^{2i\theta}}{4\sqrt\pi}\sigma^{-1/2}$ and $d=\beta_\theta I^{1/2}q_\theta=O(\sigma)$, so all integrals below converge.  From \eqref{eq:ray-equation},
\[
 \frac{d}{\beta_\theta}-I^{1/2}d=I^{1/2}f_\theta=:h.
\]
Multiply by $\bar d$, integrate over $[0,S]$ and take real parts.  With $\varpi:=-\Re(1/\beta_\theta)$ and Lemma~\ref{lem:abel-positive},
\[
 \int_0^S|d|^2\varpi\le-\Re\int_0^S\bar d\,h\le\Bigl(\int_0^S|d|^2\varpi\Bigr)^{1/2}\Bigl(\int_0^S\frac{|h|^2}{\varpi}\Bigr)^{1/2},
\]
provided $\varpi>0$.

\emph{Sign of $\varpi$.}  We have $\frac{1}{\beta_\theta}=-\frac{2e^{-i\vartheta}}{e(\sigma e^{2i\vartheta})}$.  Since $e(z)=\int_0^1ze^{tz}\dd t$ and the arguments of $ze^{tz}$ lie between $2\vartheta$ and $2\vartheta+\sigma\sin2\vartheta$, one gets $|\arg e(\sigma e^{2i\vartheta})|\le2|\vartheta|(1+\sigma)$.  Hence for $\sigma\le S$,
\[
 \varpi=\frac{2\cos\bigl(\vartheta+\arg e(\sigma e^{2i\vartheta})\bigr)}{|e(\sigma e^{2i\vartheta})|}\ge\frac{2\cos(5/8)}{|e(\sigma e^{2i\vartheta})|}\ge\frac{1}{e(\sigma)},
\]
since $|\vartheta|(3+2S)\le\frac58$ and $|e(z)|\le e(|z|)$.

\emph{Right-hand side.}  $|f_\theta|\le\frac{e(\sigma)}{4\sqrt\pi\,\sigma^{3/2}}$, so $|h|\le C$ on $(0,1]$ and $|h(\sigma)|\le Ce^\sigma\sigma^{-3/2}$ for $\sigma\ge1$.  Therefore $\int_0^S|h|^2/\varpi\le C\int_0^Se(\sigma)|h|^2\le Ce^{3S}$.

\emph{Conclusion.}  We get $\int_{\rho-1}^{\rho+1}|d|^2\le e(S)\int_0^S|d|^2\varpi\le Ce^{4\rho}$, hence $\int_{\rho-1}^{\rho+1}|H(\sqrt\sigma e^{i\theta})|^2\dd\sigma\le C\rho^3e^{4\rho}$ for every $|\theta-\pi|\le\theta_1$.  Finally, $|H|^2$ is subharmonic.  Take a disc of radius $R=\theta_1\sqrt\rho/4$ around $w_0=\sqrt\rho e^{i\theta_*}$ with $|\theta_*-\pi|\le\theta_1/2$; in polar coordinates $w=\sqrt\sigma e^{i\theta}$ (area element $\frac12\dd\sigma\,\dd\theta$) it lies in $\{|\sigma-\rho|\le1,\ |\theta-\pi|\le\theta_1\}$.  Hence $|H(w_0)|^2\le\frac{1}{\pi R^2}\cdot\frac12\cdot2\theta_1\cdot C\rho^3e^{4\rho}\le C'\rho^3e^{4\rho}$.
\end{proof}
\begin{theorem}[The negative direction]\label{thm:H2}
Let $w=\sqrt\rho\,e^{i\theta}$ with $\theta\in\mathbb R$, $|\theta-\pi|\le\pi/6$ and $\rho\ge\rho_0$.  The angle $\theta$ is not reduced to $(-\pi,\pi]$, so both sides of the negative axis are covered.  Then
\[
 |H(w)|\le2e^{-4|w|^2}H(|w|).
\]
In fact $|H(w)|/H(|w|)\le\exp\bigl(-\frac18e^{2\rho}+O(e^\rho)\bigr)$ for $|\theta-\pi|\le\theta_1(\rho)/2$.  Equivalently, by the symmetry $|H(\bar w)|=|H(w)|$ (real coefficients), it suffices to treat $5\pi/6\le\theta\le\pi$.
\end{theorem}

\begin{proof}
Write $\theta=\pi+\vartheta$ with $|\vartheta|\le\pi/6$, so $\gamma=1-\cos2\vartheta=2\sin^2\vartheta$.  For $2e^{-\rho/4}\le|\vartheta|\le\pi/6$, one has $e^{-\rho/2}\le\gamma\le\frac12$, and Lemma~\ref{lem:abel-ray} applies.  For $|\vartheta|\le\theta_1(\rho)/2$, Proposition~\ref{prop:energy} and Corollary~\ref{lem:logH} give $|H(w)|\le C\rho^{3/2}e^{2\rho}\le\exp(-\frac18e^{2\rho}+O(e^\rho))H(\sqrt\rho)$.  The two ranges overlap, because $2e^{-\rho/4}\le\frac{1}{16(\rho+2)}$ for $\rho$ large (for instance for $\rho\ge28$).
\end{proof}
\subsection{The Cauchy integral}\label{sec:conversion}

\begin{theorem}[Coefficient extraction]\label{thm:conversion}
As $n\to\infty$,
\[
 \frac{p_n}{B_n}=\kappa_0\Bigl(1+\frac{1}{2r_n}\Bigr)^{-1/2}\Bigl(1-\frac{r_n}{2r_n+1}e^{-r_n}+O(e^{-2r_n})\Bigr),
\]
with $\kappa_0$ given by \eqref{eq:kappa-formula}.  In particular $e^{r_n}\bigl(\frac{p_n}{B_n}(1+\frac1{2r_n})^{1/2}-\kappa_0\bigr)\to-\kappa_0/2$: the first exponential correction does not vanish, although the packet side (Theorem~\ref{thm:H1}) has none; it comes entirely from the conversion to coefficients.
\end{theorem}

\begin{proof}
Let $g(r):=r^{3/2}e(r)\,\mathfrak U(r)$, which is explicit and analytic near the positive axis, and let $\varkappa_k:=(2\rho\partial_\rho)^k\log g(\rho)$ be the cumulants (not to be confused with $\kappa_0$).  From $\log g=\mathrm{const}+\frac18e^{2\rho}-\frac12e^\rho+\frac14\rho+\frac32\log e(\rho)+\frac32\log\rho$:
\begin{align*}
 \varkappa_1&=\tfrac12\rho\,e(\rho)^2+3\rho\,\tfrac{e^\rho}{e(\rho)}+3=n+\delta_n,\qquad \delta_n=3\rho+3+O(\rho e^{-\rho}),\\
 b:=\varkappa_2&=2\rho^2e^{2\rho}+\rho e^{2\rho}-2\rho^2e^\rho-2\rho e^\rho+O(\rho)
 =2\rho^2e^{2\rho}\Bigl(1+\frac1{2\rho}\Bigr)\Bigl(1-\frac{\rho+1}{\rho+\frac12}e^{-\rho}+O(\rho^{-1}e^{-2\rho})\Bigr),
\end{align*}
and $|\varkappa_k|\le C_k\rho^ke^{2\rho}$.

\emph{Arcs.}  Lemmas~\ref{lem:abel-ray} and~\ref{lem:intermediate} and Theorem~\ref{thm:H2} bound the contribution of $|\theta|\ge\theta_0$ by $O(e^{-4\rho})H(\sqrt\rho)$.  This is $O(e^{-2\rho})$ relative to the main term, which is of size $H(\sqrt\rho)/\sqrt b\asymp H(\sqrt\rho)e^{-\rho}/\rho$.

\emph{Central arc.}  For $|\theta|\le\theta_0$, $r=\rho e^{2i\theta}$ satisfies $|\Im r|\le2\rho\theta_0=2\rho^{3/2}e^{-\rho}\le x^2e^{-x}$ with $x=\Re r=\rho(1-O(\rho e^{-2\rho}))$.  So $r$ lies in the region of Theorem~\ref{thm:H1}, and $|\eta|\le Ce^{-2\rho}$ there.  So
\[
 H(\sqrt\rho e^{i\theta})e^{-in\theta}=g(\rho)\,e^{\Lambda(\theta)}\bigl(1+\eta\bigr),
 \qquad
 \Lambda(\theta):=\log\frac{g(\rho e^{2i\theta})}{g(\rho)}-in\theta
 =i\delta_n\theta-\frac b2\theta^2-\frac{i\varkappa_3}{6}\theta^3
 +\frac{\varkappa_4}{24}\theta^4+O(\rho^5e^{2\rho}\theta^5),
\]
because $\partial_\theta=i\,(2r\partial_r)$ on $r=\rho e^{2i\theta}$.  On this arc $b\theta_0^2\asymp\rho^3$ and $\rho^5e^{2\rho}\theta_0^5\to0$.  The standard Laplace estimate gives
\[
 \frac{1}{2\pi}\int_{|\theta|\le\theta_0}e^{\Lambda}(1+\eta)\,\dd\theta=\frac{1}{\sqrt{2\pi b}}\Bigl(1+O\Bigl(\frac{\delta_n^2}{b}+\frac{\delta_n\varkappa_3}{b^2}+\frac{\varkappa_4}{b^2}+\frac{\varkappa_3^2}{b^3}+e^{-2\rho}\Bigr)\Bigr):
\]
the odd terms vanish at first order, every listed ratio is $O(e^{-2\rho})$, and the Gaussian tail beyond $\theta_0$ is $e^{-c\rho^3}$.  In more detail, write $\Lambda=i\delta_n\theta-\frac b2\theta^2+X(\theta)$ with $X:=-\frac{i\varkappa_3}6\theta^3+\frac{\varkappa_4}{24}\theta^4+R_5(\theta)$.
\begin{itemize}[leftmargin=2em]
\item The bound $|(2r\partial_r)^k\log g(r)|\le C_k\rho^ke^{2\rho}$ holds uniformly for $r=\rho e^{2i\theta'}$, $|\theta'|\le\theta_0$, since $\log g$ is explicit.  Hence $|R_5(\theta)|\le C\rho^5e^{2\rho}|\theta|^5$ on the whole arc.
\item On $|\theta|\le\theta_0$ one has $\delta_n\theta_0\asymp\rho^{3/2}e^{-\rho}$, $\varkappa_3\theta_0^3\asymp\rho^{9/2}e^{-\rho}$, $\varkappa_4\theta_0^4\asymp\rho^6e^{-2\rho}$ and $\rho^5e^{2\rho}\theta_0^5\asymp\rho^{15/2}e^{-3\rho}$, so $i\delta_n\theta+X(\theta)=o(1)$ uniformly.
\item Expand $e^{i\delta_n\theta+X}=1+(i\delta_n\theta+X)+\frac12(i\delta_n\theta+X)^2+O(|\delta_n\theta|^3+|X|^3)$ and integrate against $e^{-b\theta^2/2}$.  The odd terms vanish by symmetry and the even terms give the ratios listed above.  The cubic remainder and $R_5$ contribute $O(e^{-3\rho})$ relative to the main term, because $\delta_n\theta$ and $\varkappa_3\theta^3$ are $O(e^{-\rho})$ at $\theta\asymp b^{-1/2}$.
\end{itemize}

\emph{Comparison with $B_n$.}  Hence $\widehat p_n=g(\rho)\rho^{-n/2}(2\pi b)^{-1/2}(1+O(e^{-2\rho}))$.  By Lemma~\ref{lem:An-exact}, $\rho^{-n/2}\exp(\frac18e^{2\rho}-\frac12e^\rho+\frac14\rho)=A_ne^{-c_A}$ exactly, and $(n\rho)^{1/4}=2^{-1/4}\rho^{1/2}e(\rho)^{1/2}$ since $n=\frac12\rho e(\rho)^2$.  Therefore
\[
 \frac{\widehat p_n}{\widehat B_n}=\underbrace{\frac{2^{1/4}e^{1/4-c_A-c_+}\pi^{1/4}D(\log2)}{2\sqrt\pi}}_{=\kappa_0}\cdot\frac{e(\rho)}{e^\rho}\Bigl(1+\frac1{2\rho}\Bigr)^{-1/2}\Bigl(1+\frac{\rho+1}{2\rho+1}e^{-\rho}+O(e^{-2\rho})\Bigr),
\]
and $\frac{e(\rho)}{e^\rho}\bigl(1+\frac{\rho+1}{2\rho+1}e^{-\rho}\bigr)=1-\frac{\rho}{2\rho+1}e^{-\rho}+O(e^{-2\rho})$.
\end{proof}
\begin{proof}[Proof of Theorem~\ref{thm:A}]
Combine Theorem~\ref{thm:conversion} with the definition \eqref{eq:kappa-formula} of $\kappa_0$.  The relative error is meaningful because $D(\log2)>0$ (Proposition~\ref{prop:certified-D}), which also gives the enclosure of $\kappa_0$.  The logarithmic form follows from Lemma~\ref{lem:An-exact} and Stirling's formula
\[
 \log\bigl(2^n\Gamma(\tfrac{n-1}2)\bigr)
 =\frac n2\log\frac{2n}e-\log n+\log(2\sqrt{2\pi})+O(\tfrac1n),
\]
where $O(1/n)=O(e^{-2r_n})$.  This first gives the logarithmic expansion for the normalized coefficient $p_n$.  Since $P_n=2^{n-1}p_n$ and $\mathcal B_n=2^{n-1}B_n$, the ratio is unchanged and the logarithmic expansion for $P_n$ acquires exactly the term $(n-1)\log2$ displayed in the theorem.
\end{proof}

\begin{remark}[Numerical check]
Directly from the recurrence (up to $n=2\cdot10^5$), $e^{r_n}\bigl(\frac{p_n}{\kappa_0B_n}(1+\frac1{2r_n})^{1/2}-1\bigr)$ equals $-0.457$, $-0.455$ and $-0.461$ for $n=10^3$, $10^4$ and $2\cdot10^5$, while $-r_n/(2r_n+1)$ equals $-0.433$, $-0.447$ and $-0.459$; see Table~\ref{tab:kappa-check}.
\end{remark}

\section{Certified enclosure of the constant}\label{sec:certified-D}

The proof of Theorem~\ref{thm:A} uses $D(\log2)\neq0$.  We prove it by a rigorous enclosure.

\begin{lemma}[Explicit bounds for the profile series]\label{lem:q-bounds}
For real $t\ge2$ and $v\in[0,1]$, with $q_v(t)=h_v(t)-\frac{v}{2t}$ as in Section~\ref{sec:uniform-profile}:
\begin{enumerate}[leftmargin=2em,label=(\roman*)]
\item $-\dfrac{v}{2(t-v)(2\sqrt{t-v}+1)}\le q_v(t)\le\dfrac{v^2}{4t(t-v)}-\dfrac{v}{2t(2\sqrt t+1)}$;
\item $|\partial_vq_v(t)|\le\dfrac{1}{2t(t-1)}+\dfrac{1}{4(t-1)^{3/2}}$;
\item for every \emph{integer} $L\ge2$ and every $v\in[a,b]\subset[0,1]$:
\[
 -\frac b4\bigl(L^{-3/2}+2L^{-1/2}\bigr)\le\sum_{\ell>L}q_v(\ell)\le\frac{b^2}{4L}-\frac{a}{2\bigl(1+\frac1{2\sqrt L}\bigr)\sqrt{L+1}}.
\]
\end{enumerate}
\end{lemma}

\begin{proof}
(i) Since $\frac{1}{\sqrt x(2\sqrt x+1)}=\frac1{2x}-\frac{1}{2x(2\sqrt x+1)}$ for $x>0$,
\[
 q_v(t)=\Bigl[\tfrac12\log\tfrac{t}{t-v}-\tfrac v{2t}\Bigr]-\int_0^v\frac{\dd u}{2(t-u)(2\sqrt{t-u}+1)}.
\]
The bracket equals $\sum_{k\ge2}\frac{(v/t)^k}{2k}$, which lies in $[0,\frac{v^2}{4t(t-v)}]$ because $\sum_{k\ge2}\frac{y^k}{2k}\le\frac14\sum_{k\ge2}y^k=\frac{y^2}{4(1-y)}$.  The function $x\mapsto\frac1{2x(2\sqrt x+1)}$ is decreasing, so the integrand increases in $u$.  Hence the integral lies between $\frac{v}{2t(2\sqrt t+1)}$ and $\frac{v}{2(t-v)(2\sqrt{t-v}+1)}$, which gives (i).

(ii) Differentiating the closed form $h_v(t)=\log(2\sqrt t+1)-\log(2\sqrt{t-v}+1)$ gives
\[
 \partial_vq_v(t)=\frac{1}{\sqrt{t-v}\,(2\sqrt{t-v}+1)}-\frac1{2t}=\frac1{2(t-v)}-\frac1{2t}-\frac{1}{2(t-v)(2\sqrt{t-v}+1)}.
\]
Each of the first two terms is of order $1/t$, so they must be grouped \emph{before} bounding: $\frac1{2(t-v)}-\frac1{2t}=\frac{v}{2t(t-v)}\in[0,\frac{1}{2t(t-1)}]$, since $0\le v\le1$ and $t-v\ge t-1\ge1$.  The third term lies in $[0,\frac1{4(t-1)^{3/2}}]$, because $(t-v)(2\sqrt{t-v}+1)\ge2(t-1)^{3/2}$.  The difference of two quantities lying in $[0,A]$ and $[0,B]$ has modulus $\le\max(A,B)\le A+B$, which gives (ii).

(iii) Sum (i) over the integers $\ell>L$.
\begin{itemize}[leftmargin=2em]
\item \emph{Lower bound.}  $(\ell-v)(2\sqrt{\ell-v}+1)\ge2(\ell-1)^{3/2}$ gives $q_v(\ell)\ge-\frac{b}{4(\ell-1)^{3/2}}$.  Since $L$ is an integer, $\sum_{\ell>L}(\ell-1)^{-3/2}=\sum_{k\ge L}k^{-3/2}\le L^{-3/2}+\int_L^\infty x^{-3/2}\dd x=L^{-3/2}+2L^{-1/2}$.
\item \emph{Upper bound.}  $\frac{v^2}{4\ell(\ell-v)}\le\frac{b^2}{4\ell(\ell-1)}$ and $\sum_{\ell>L}\frac1{\ell(\ell-1)}=\frac1L$ (telescoping, $L$ integer).  Moreover $\frac{v}{2\ell(2\sqrt\ell+1)}\ge\frac{a}{2\ell(2\sqrt\ell+1)}$.  The function $x\mapsto\frac1{x(2\sqrt x+1)}$ is decreasing, so
\[
 \sum_{\ell\ge L+1}\frac{1}{\ell(2\sqrt\ell+1)}\ge\int_{L+1}^\infty\frac{\dd x}{x(2\sqrt x+1)}\ge\frac{1}{1+\frac1{2\sqrt{L+1}}}\int_{L+1}^\infty\frac{\dd x}{2x^{3/2}}\ge\frac{1}{(1+\frac1{2\sqrt L})\sqrt{L+1}},
\]
where we used $2\sqrt x+1\le2\sqrt x\,(1+\frac{1}{2\sqrt{L+1}})$ for $x\ge L+1$.
\end{itemize}
For non-integer $L$ the two sums above would have to be rewritten; the lemma is only used with $L=4000$.
\end{proof}

\begin{proposition}[Certified enclosure (computer-assisted)]\label{prop:certified-D}
\[
 0.1012724\le D(\log2)\le0.1015425,\qquad 0.0916724\le\kappa_0\le0.0919169.
\]
In particular $D(\log2)>0$.
\end{proposition}

\paragraph{What is and is not certified.}  The proposition certifies the sign of $D(\log2)$ and an enclosure of $\kappa_0$ of relative width about $2.7\cdot10^{-3}$, that is, $\kappa_0=0.0918\pm0.00013$.  The ten-digit value $\kappa_0=0.0917953563\ldots$ quoted elsewhere comes from a high-precision floating-point evaluation without interval arithmetic.  It lies in the certified interval, but its digits beyond the third are \emph{not} certified.  The constants $c_A$ and $c_+$ are certified to about $20$ digits; the width of the enclosure of $D(\log2)$ is dominated by the first-order (piecewise-constant) interval method on $N=4096$ subintervals.

\begin{proof}
\emph{Arithmetic.}  The computation uses Arb ball arithmetic, via \texttt{python-flint} at $80$-bit precision.  Every elementary operation returns a ball guaranteed to contain the exact result, and every input (rational endpoints, $\pi$, $\gamma$, $\log$, $\sqrt{\ }$, $\arctan$, $\sin$, $\zeta$) is evaluated as such a ball.

\emph{Discretisation in $v$.}  Write $D(\log2)=\sum_{m\ge0}D_m$ with $D_m:=\int_0^12^{-v}w_m(v)\,\dd v$, as in \eqref{eq:packet-weight}; the interchange of sum and integral is justified by $|w_m|\le C_Rb_m$.  Split $[0,1]$ into the $N=4096$ dyadic intervals $I=[a,b]$, whose endpoints are exact in binary.  If a ball $\mathcal B$ contains $\{2^{-v}w_m(v):v\in I\}$, then the mean value $|I|^{-1}\int_I2^{-v}w_m$ lies in the convex hull of that set, hence in $\mathcal B$, and so $\int_I2^{-v}w_m\in|I|\,\mathcal B$.  The ball $\mathcal B$ is the product of enclosures of the factors of $w_m$ in \eqref{eq:wjm-def}.  Multiplying the enclosures independently ignores correlations between the factors; this widens the result but does not affect its validity.
\begin{itemize}[leftmargin=2em]
\item $2^{-v}$ is decreasing, $m+v$ is increasing and $\bigl(\prod_{t\le m}\sqrt{v+t+\frac14}\bigr)^{-1}$ is decreasing, so each is enclosed by the hull of its values at $a$ and $b$.
\item $\theta_m(v)=\sum_{t\le m}\arctan(2\sqrt{v+t})$ is increasing, so $\sin\theta_m(v)$ lies in the Arb enclosure of $\sin$ over the ball containing $[\theta_m(a),\theta_m(b)]$.
\item $R(v)=\exp(\log R(v))$, and $\log R(v)$ is enclosed using \eqref{eq:logR-series}:
 \begin{itemize}
 \item the term $\frac{v\gamma}2$ by monotonicity;
 \item the term $\ell=1$, $q_v(1)=\log3-\log(2\sqrt{1-v}+1)-\frac v2$ (well defined also at $v=1$), by the monotonicity of each of its two parts; Lemma~\ref{lem:q-bounds}(ii) is not used here since it requires $t\ge2$;
 \item the terms $2\le\ell\le L=4000$ by their values at the midpoint $c$ of $I$, plus $\pm\frac{|I|}2\sum_{\ell=2}^{L}\bigl(\frac1{2\ell(\ell-1)}+\frac1{4(\ell-1)^{3/2}}\bigr)$, by the mean value theorem and Lemma~\ref{lem:q-bounds}(ii);
 \item the tail $\ell>L$ by Lemma~\ref{lem:q-bounds}(iii).
 \end{itemize}
\end{itemize}
This is done for $m<30$.

\emph{Tail in $m$.}  The union of the enclosures of $R$ over all $I$ gives $R_{\sup}:=\sup_{[0,1]}R\le2.000591$.  Since $0<2^{-v}\le1$, $|D_m|\le R_{\sup}b_m$.  For $m\ge30$, $b_{m+1}/b_m\le0.1$, so $\sum_{m\ge90}b_m\le\sum_{30\le m<90}b_m$.  The script bounds $\sum_{m\ge30}|D_m|$ by $2R_{\sup}\sum_{30\le m<90}b_m\le1.6\cdot10^{-24}$.

\emph{The constants $c_A$ and $c_+$.}  The constant $c_A=\frac12\mathcal G(r(3))$ is enclosed by bisection on $F(r)=r\,e(r)^2/2=3$, maintaining the certified invariant $F(\mathrm{lo})<3<F(\mathrm{hi})$; $F$ is increasing on $(0,\infty)$.  The constant $c_+$ is enclosed by the zeta series \eqref{eq:cplus} truncated at $k<200$.  The tail satisfies $\sum_{k\ge200}\frac{\zeta(k/2)}{k2^k}\le\frac{\zeta(100)}{200}2^{-199}\le3\cdot2^{-200}$.  The enclosure of $\kappa_0$ then follows from \eqref{eq:kappa-formula} by ball arithmetic.

\emph{Output.}  The script is reproduced in full in Appendix~\ref{app:script}, together with its output; it runs in about thirty seconds.  Besides the intervals of the proposition, it prints the following enclosures:
\begin{itemize}[leftmargin=2em]
\item $R_{\sup}\le2.000591$ and $\sum_{m\ge30}|D_m|\le1.6\cdot10^{-24}$;
\item $D_0\in[0.049347,0.049442]$, $D_1\in[0.071427,0.071537]$, $D_2\in[-0.003381,-0.003345]$ and $D_3\in[-0.015178,-0.015152]$.
\end{itemize}
\end{proof}

\section{The nonlinear equation: proof of Theorem~\ref{thm:B}}\label{sec:nonlinear}

\paragraph{Strategy.}  Put $\tau_m:=a_m/p_m$ for $m=2$ and $m\ge4$ (Lemma~\ref{lem:small-values} gives $\tau_2=\tau_4=1$; the index $3$ is excluded since $p_3=a_3=0$), and $T_n:=\max\{\tau_m:m\le n,\ m\ne3\}$.  The proof has three steps.
\begin{enumerate}[leftmargin=2em]
\item \emph{Comparison.}  Subtracting the two recurrences shows that $\tau_n-1$ is a sub-stochastic average of earlier values of $\tau-1$, plus the normalized quadratic term $\chi_n$.  Isolating in $\chi_n$ the few terms that contain a known value $a_j$, $j\le6$, gives a Riccati inequality $T_n\le T_{n-1}(1+\lambda_n)+T_{n-1}^2\mu_n$, where $\lambda_n,\mu_n$ depend on $p$ only (Lemma~\ref{lem:riccati-split}).  It bounds $\sup_nT_n$ as soon as $T_N\,e^{\sum_{m>N}\lambda_m}\sum_{m>N}\mu_m<1$ for one $N$ at which $T_N$ is known.
\item \emph{Envelopes.}  $\lambda_n$ and $\mu_n$ involve the ratios $p_{n-1-j}/p_n$.  Theorem~\ref{thm:A} gives them asymptotically, but without explicit constants, and the criterion of Step~1 is useless without explicit constants: the Riccati inequality alone does not rule out growth of $T_n$.  We therefore propagate explicit two-sided bounds $m_n\le p_m/B_m\le M_n$ through the linear recurrence (Lemma~\ref{lem:envelopes}); the only input is that the normalized weights are close to Poisson weights, with explicit errors (Appendix~\ref{app:explicit}).
\item \emph{Computation.}  $T_{2000}$ is computed exactly; the envelopes, $\sum\lambda_n$ and $\sum\mu_n$ are computed in ball arithmetic for $2000<n\le10^{12}$, and bounded analytically beyond (Theorem~\ref{thm:nonlinear}).
\end{enumerate}

\subsection{Comparison and Riccati inequality}

\begin{lemma}[Sub-stochastic comparison]\label{lem:sub-stochastic}
For $n\ge4$ let
\[
 \omega_{n,k}:=\frac{G_{n,k}\widehat p_{n-1-2k}}{\widehat p_n}
 \quad(k\ge1,\ n-1-2k\ge2,\ n-1-2k\neq3),
 \qquad
 \chi_n:=\frac{\widehat N_n}{\widehat p_n}=\frac1{p_n}\sum_{j=2}^{n-3}a_ja_{n-1-j}.
\]
Then
\[
 \tau_n-1=\sum_k \omega_{n,k}(\tau_{n-1-2k}-1)+\chi_n,
 \qquad
 \sum_k \omega_{n,k}=1-\frac{\widehat q_n}{\widehat p_n}\le1,
\]
and consequently $\tau_n\le T_{n-1}+\chi_n$.
\end{lemma}

\begin{proof}
Subtracting \eqref{eq:phat-recurrence} from \eqref{eq:ahat-recurrence}, the forcing cancels: $\widehat a_n-\widehat p_n=\sum_kG_{n,k}(\widehat a_{n-1-2k}-\widehat p_{n-1-2k})+\widehat N_n$, the term of index $3$ being $0$.  Dividing by $\widehat p_n$ gives the identity; the sum of the weights is \eqref{eq:phat-recurrence} divided by $\widehat p_n$.  Since $\tau_m-1\ge0$ (Lemma~\ref{lem:small-values}) and the weights sum to at most $1$, $\tau_n-1\le T_{n-1}-1+\chi_n$.
\end{proof}

\begin{lemma}[Riccati inequality]\label{lem:riccati-split}
For $n\ge15$ put
\[
 \lambda_n:=\frac{2}{p_n}\sum_{j\in\{2,4,5,6\}}a_j\,p_{n-1-j},\qquad
 \mu_n:=\frac{1}{p_n}\sum_{j=7}^{n-8}p_j\,p_{n-1-j}.
\]
Then $T_n\le T_{n-1}(1+\lambda_n)+T_{n-1}^2\mu_n$.  Consequently, for $N\ge15$, with $\Lambda:=\exp\bigl(\sum_{m>N}\lambda_m\bigr)$: if $T_N\Lambda\sum_{m>N}\mu_m<1$, then
\[
 \frac{a_n}{p_n}\le\max\Bigl(T_N,\ \frac{\Lambda}{1/T_N-\Lambda\sum_{m>N}\mu_m}\Bigr)\qquad\text{for all }n.
\]
\end{lemma}

\begin{proof}
Split the sum defining $\chi_n$: for $j\le6$ (recall $a_3=0$) and for the symmetric indices $j\ge n-7$, $a_ja_{n-1-j}\le a_jT_{n-1}p_{n-1-j}$ with $a_j$ exact; for $7\le j\le n-8$, $a_ja_{n-1-j}\le T_{n-1}^2p_jp_{n-1-j}$.  With Lemma~\ref{lem:sub-stochastic} this gives the first claim.  For the second, let $\Lambda_n:=\prod_{N<m\le n}(1+\lambda_m)$ and $Z_n:=T_n/\Lambda_n$.  Then $Z_n\le Z_{n-1}+\Lambda Z_{n-1}^2\mu_n$, because $\Lambda_{n-1}^2/\Lambda_n\le\Lambda$.  If $Z_n>Z_{n-1}$ this gives $\frac1{Z_{n-1}}-\frac1{Z_n}\le\Lambda\mu_n$, which holds trivially otherwise.  Summing yields $1/Z_n\ge1/T_N-\Lambda\sum_{m>N}\mu_m$, and $T_n\le\Lambda Z_n$.
\end{proof}

\begin{remark}
The quantity $\chi_n$ is carried almost entirely by its extreme terms $j=2$ and $j=n-3$, which involve $a_2=1$; in Lemma~\ref{lem:riccati-split} they enter \emph{linearly} in $T$, and the quadratic part $\mu_n$ is tiny ($\sum_{n>2000}\mu_n<5\cdot10^{-5}$).  The cruder inequality $T_n\le T_{n-1}+T_{n-1}^2\chi^p_n$, with $\chi^p_n:=\frac1{p_n}\sum_jp_jp_{n-1-j}$, would require $T_N\sum_{m>N}\chi^p_m<1$.  Since $\chi^p_m\asymp(r_m/m)^{3/2}$ (Table~\ref{tab:nu}), this condition leaves far less room than $T_N\Lambda\sum_{m>N}\mu_m\le1.2\cdot10^{-4}$.
\end{remark}

\subsection{Explicit envelopes}

Put $x_m:=p_m/B_m=\widehat p_m/\widehat B_m$ for $m\ge3$.  Throughout, $N=2000$, $n_w=500$ and $r=r_n$.

\begin{definition}[Envelopes]\label{def:envelopes}
Let $0<m_N\le M_N$ be certified bounds with $m_N\le x_m\le M_N$ for $n_w\le m\le N$; they are given in the proof of Theorem~\ref{thm:nonlinear}(ii).  For $n>N$ define recursively
\[
 M_n:=\bigl(1+\max(\delta_n^+,0)\bigr)M_{n-1}+F_n,\qquad m_n:=\bigl(1-\max(\delta_n^-,0)\bigr)\,m_{n-1},
\]
with the explicit quantities $\delta_n^\pm=O\bigl(\frac1{nr_n}\bigr)$ of Lemma~\ref{lem:weights-explicit} (Appendix~\ref{app:explicit}) and $F_n\ge0$ from Lemma~\ref{lem:envelopes}.  Then $(M_n)$ is nondecreasing.  The sequence $(m_n)$ is nonincreasing, and it stays positive because $\delta_n^-<1$ throughout.  This is checked by an assertion in the script of Appendix~\ref{app:script-E}; the largest value met is below $5\cdot10^{-5}$.  The truncations at $0$ only weaken the bounds of Lemma~\ref{lem:envelopes}.
\end{definition}

\begin{lemma}[Envelopes]\label{lem:envelopes}
Let $n>N$.  Assume $m_{n-1}\le x_m\le M_{n-1}$ for $n_w\le m\le n-1$.  Then
\[
 (1-\delta_n^-)\,m_{n-1}\le x_n\le(1+\delta_n^+)\,M_{n-1}+F_n,\qquad
 F_n:=r_n^{n/2}\Bigl[\frac{1}{4\sqrt\pi\lfloor n/2\rfloor!}+\frac{n_w}{2}\cdot\frac{\sqrt\pi}{2}\cdot\frac{P_{\rm small}}{\lceil(n-n_w)/2\rceil!}\Bigr],
\]
where $P_{\rm small}:=\max_{2\le m<n_w,\,m\ne3}\widehat p_m$.
\end{lemma}

\begin{proof}
Dividing \eqref{eq:phat-recurrence} by $\widehat B_n$ gives $x_n=\frac{\widehat q_n}{\widehat B_n}+\sum_kW_kx_{n-1-2k}$.  The terms with index $m=n-1-2k<n_w$ are written as $G_{n,k}\widehat p_m/\widehat B_n$, and they are at most $n_w/2$ in number.  Bound them using $G_{n,k}\le\frac{\sqrt\pi}{2k!}$ (Lemma~\ref{lem:crude}(i)), $k\ge\frac{n-n_w}2$, $\widehat q_n\le\frac{1}{4\sqrt\pi\lfloor n/2\rfloor!}$, and $\widehat B_n\ge A_n\ge r_n^{-n/2}$ (Lemma~\ref{lem:An-exact}, since $\frac18e^{2r}-\frac12e^r\ge0$ for $r\ge\log4$ and $c_A>0$).  Then apply Lemma~\ref{lem:weights-explicit}, which says that the weights $W_k:=G_{n,k}\widehat B_{n-1-2k}/\widehat B_n$ are within $O(\frac{1}{nr_n})$ of a Poisson$(r_n)$ distribution conditioned on $k\ge1$, dropping all terms except $k\le K$ for the lower bound.

By monotonicity of $(M_n)$ and $(m_n)$, the hypothesis at step $n$ follows from the conclusions at the earlier steps.  So, by induction from the base case, $m_n\le x_n\le M_n$ for every $n\ge n_w$.  The same induction applies verbatim to any nondecreasing sequence $(M'_n)$ and nonincreasing positive sequence $(m'_n)$ with $M'_n\ge(1+\max(\delta_n^+,0))M'_{n-1}+F_n$ and $m'_n\le(1-\max(\delta_n^-,0))m'_{n-1}$.  Moreover, the integer $K$ of Lemma~\ref{lem:weights-explicit} may be chosen separately for each $n$.  This is how the computation of Theorem~\ref{thm:nonlinear} uses the lemma.
\end{proof}
\begin{lemma}[Log-convexity of $B$]\label{lem:B-convex}
$m\mapsto\log B_m$ (with $r(m)$ for real $m$) is convex on $[3,\infty)$.  Hence $B_jB_{n-1-j}\le B_7B_{n-8}$ for $7\le j\le n-8$.
\end{lemma}

\begin{proof}
$(\log B)''=\frac14\psi'(\frac{m-1}2)-\frac1{4m^2}+\frac14\ell''-\frac12\ell'\ge\frac1{2m}-\frac1{4m^2}-\frac{0.15}{m^2}-\frac1{6m}>0$, using $\psi'(x)>1/x$ and Lemma~\ref{lem:r-basic}(i),(iii) ($\ell'\le\frac1{3m}$ since $r\ge1$, and $|\ell''|\le\frac{0.6}{m^2}$).  A convex function symmetric about $\frac{n-1}2$ on $[7,n-8]$ attains its maximum at the endpoints.
\end{proof}

\begin{lemma}[Bounds for $\lambda_n$ and $\mu_n$]\label{lem:lambda-mu}
Let $\beta_{n,j}:=2^{-1-j}\frac{\Gamma((n-j-2)/2)}{\Gamma((n-1)/2)}r_n^{(j+1)/2}$, which is $\ge B_{n-1-j}/B_n$ by Lemma~\ref{lem:crude}(ii).  With $X_{\rm small}:=\max_{7\le m<n_w}x_m$ and $\bar X_n:=\max(X_{\rm small},M_{n-1})$,
\[
 \lambda_n\le\frac{2M_{n-1}}{m_n}\sum_{j\in\{2,4,5,6\}}a_j\beta_{n,j},\qquad
 \mu_n\le(n-14)\frac{\bar X_n^2B_7}{m_n}\beta_{n,7}.
\]
\end{lemma}

\begin{proof}
$p_{n-1-j}/p_n=(x_{n-1-j}/x_n)(B_{n-1-j}/B_n)$, and $p_jp_{n-1-j}\le\bar X_n^2B_jB_{n-1-j}\le\bar X_n^2B_7B_{n-8}$ by Lemma~\ref{lem:B-convex}.
\end{proof}
\subsection{The computation}

\begin{theorem}[Nonlinear comparison (computer-assisted)]\label{thm:nonlinear}
For all $n\ge2$, $n\ne3$,
\[
 1\le\frac{a_n}{p_n}\le2.3851.
\]
Consequently $a_n\asymp p_n\asymp B_n$, and by Theorem~\ref{thm:A}, $a_n=B_n\,\Theta(1)$ with explicit constants: $0.0916\,B_n(1+o(1))\le a_n\le0.2193\,B_n(1+o(1))$.
\end{theorem}

\begin{proof}
\emph{(i) Exact part.}  $p_n,a_n$ are integers, since $\binom{(n-3)/2}{k}4^k\in\mathbb Z$.  They are computed exactly for $n\le N=2000$, giving $T_{2000}=a_{2000}/p_{2000}=1.5504279\ldots$; the maximum over $m\le2000$ is attained at $m=2000$.

\emph{(ii) Base envelope.}  In ball arithmetic, $0.082886\le x_m\le0.084803$ for $500\le m\le2000$, $X_{\rm small}\le0.09104$, $P_{\rm small}\le0.14105$.

\emph{(iii) Blocks.}  The range $2000<n\le10^{12}$ is partitioned into consecutive integer blocks $[n_1,n_2]$, where $n_1=2001$, $n_2=\min(10^{12},\,n_1+\lfloor n_1/400\rfloor)$, and the next block starts at $n_2+1$.  A block therefore contains $\lfloor n_1/400\rfloor+1$ integers, and, except for the last (truncated) block, the ratio $(n_2+1)/n_1$ lies between $1.0025$ and $1.0030$.  The script checks that each block starts right after the previous one and that the last one ends at $10^{12}$, so every $n$ lies in exactly one block.  There are $7984$ blocks.  On each block, every quantity of Lemmas~\ref{lem:weights-explicit}--\ref{lem:lambda-mu} is evaluated in ball arithmetic on the box $n\in[n_1,n_2]$, $r\in[r_{n_1},r_{n_2}]$, which encloses its values at every $n$ of the block; the Gamma ratio in $\beta_{n,j}$ is decreasing in $n$ and is evaluated at $n_1$.  The envelopes are propagated by Lemma~\ref{lem:envelopes} as $M\leftarrow(M+LF)(1+\delta^+)^L$ and $m\leftarrow m(1-\delta^-)^L$, where $L$ is the block length.  This gives $\sum_{2000<n\le10^{12}}\lambda_n\le0.43027$, $\sum\mu_n\le4.75\cdot10^{-5}$, and at $10^{12}$ the envelope $[0.0772,\,0.2585]$.

\emph{(iv) Tail.}  Let $X=10^{12}$ and $n>X$.  By Lemma~\ref{lem:tail-E}(b), $m_n=m_X$.  By Lemma~\ref{lem:tail-E}(a),(c), $\prod_{X<k\le n}(1+\frac{0.02}k)\le\exp(0.02\log\frac nX)$ gives $M_n\le(M_X+\sum_{k>X}e^{-k})(n/X)^{0.02}$.  Hence $M_n/m_n\le\frac{M_X+10^{-100}}{m_X}(n/X)^{0.02}$; the bound on $\beta_{n,j}$ is Lemma~\ref{lem:tail-E}(d).  Summing the bounds of Lemma~\ref{lem:lambda-mu} with $\sum_{n>X}n^{-s}L(n)^e\le L(X)^eX^{1-s}/(s-1-\frac{e}{2L(X)})$ (the summand being decreasing) gives $\sum_{n>10^{12}}\lambda_n\le3.0\cdot10^{-4}$ and $\sum\mu_n\le4\cdot10^{-19}$.

\emph{(v) Conclusion.}  Hence $\sum_{n>N}\lambda_n\le0.43057$, so $\Lambda\le e^{0.43057}\le1.53814$.  Also $\Lambda\sum_{n>N}\mu_n\le1.53814\cdot4.75\cdot10^{-5}\le7.31\cdot10^{-5}$ and $T_N\Lambda\sum\mu\le1.2\cdot10^{-4}<1$.  Lemma~\ref{lem:riccati-split} then gives $a_n/p_n\le1.53814/(1/1.55043-7.31\cdot10^{-5})\le2.38506\le2.3851$.  The ball-arithmetic value computed by the script without intermediate rounding is $2.3850144$ (rounded up).  The lower bound is Lemma~\ref{lem:small-values}.
\end{proof}
\section{Numerical illustrations}\label{sec:numerics}

The following floating-point data illustrate the main results; they are not used in the proofs.

\begin{table}[ht]
\centering
\small
\begin{tabular}{rccccc}
\toprule
$n$ & $r_n$ & $z_n:=\frac{p_n}{B_n}\bigl(1+\frac{1}{2r_n}\bigr)^{1/2}$ & $z_n/\kappa_0-1$ & $-\frac{r_n}{2r_n+1}e^{-r_n}$ & $e^{r_n}(z_n/\kappa_0-1)$\\
\midrule
$10^3$ & 3.2506 & 0.0901688723 & $-1.772\cdot10^{-2}$ & $-1.679\cdot10^{-2}$ & $-0.4572$\\
$3\cdot10^3$ & 3.7178 & 0.0907821261 & $-1.104\cdot10^{-2}$ & $-1.070\cdot10^{-2}$ & $-0.4545$\\
$10^4$ & 4.2435 & 0.0911959029 & $-6.530\cdot10^{-3}$ & $-6.422\cdot10^{-3}$ & $-0.4548$\\
$3\cdot10^4$ & 4.7326 & 0.0914263699 & $-4.020\cdot10^{-3}$ & $-3.981\cdot10^{-3}$ & $-0.4566$\\
$10^5$ & 5.2765 & 0.0915799714 & $-2.346\cdot10^{-3}$ & $-2.334\cdot10^{-3}$ & $-0.4592$\\
$2\cdot10^5$ & 5.5926 & 0.0916378141 & $-1.716\cdot10^{-3}$ & $-1.710\cdot10^{-3}$ & $-0.4607$\\
\bottomrule
\end{tabular}
\caption{Direct check of the constant $\kappa_0=0.09179535632$ of \eqref{eq:kappa-formula} and of the first exponential sector in Theorem~\ref{thm:A}.  $B_n$ is computed from the exact formula of Lemma~\ref{lem:An-exact}.  The fourth and fifth columns agree to within $O(e^{-2r_n})$; if there were no $e^{-r_n}$ term, the fourth column would be $O(e^{-2r_n})$, i.e.\ about $1.4\cdot10^{-5}$ at $n=2\cdot10^5$, which is excluded.}
\label{tab:kappa-check}
\end{table}

\begin{table}[ht]
\centering
\small
\begin{tabular}{lccccccc}
\toprule
$r$ & 2 & 2.5 & 3 & 3.5 & 4 & 4.5 & 5\\
\midrule
$e^{2r}\bigl(U(r)/\mathfrak U(r)-1\bigr)$ & $-0.467$ & $-0.345$ & $-0.300$ & $-0.278$ & $-0.266$ & $-0.260$ & $-0.256$\\
\bottomrule
\end{tabular}
\caption{Theorem~\ref{thm:H1} on the real axis.  $U$ is computed from the power series of $Y$; the row suggests $U/\mathfrak U-1\approx-0.25\,e^{-2r}$, consistent with the bound $O(e^{-2x})$ of the theorem.  For complex $r=x+iy$ with $|y|\le2x^{3/2}e^{-x}$ and $x\in\{3,3.5,4\}$, the quantity $e^{2x}|U/\mathfrak U-1|$ is essentially independent of $y$, although $|\mathfrak U(r)|/\mathfrak U(x)$ is as small as $3\cdot10^{-27}$.}
\label{tab:U-check}
\end{table}

\begin{table}[ht]
\centering
\small
\begin{tabular}{rccc}
\toprule
$n$ & $a_n/p_n$ & $\sum_{m\le n}\chi^p_m$ & $\chi^p_n\,n^{3/2}r_n^{-3/2}$\\
\midrule
100 & 1.4407 & 1.646 & \\
500 & 1.5141 & 1.984 & \\
1000 & 1.5347 & 2.085 & \\
2000 & 1.5504 & & \\
2500 & 1.5546 & 2.190 & $\to0.709\approx1/\sqrt2$\\
\bottomrule
\end{tabular}
\caption{The nonlinear comparison: $a_n/p_n$ increases slowly (numerical limit about $1.6$), compared with the certified bound $2.3851$ of Theorem~\ref{thm:B}.}
\label{tab:nu}
\end{table}
\section{Further remarks}\label{sec:outlook}

\paragraph{Higher exponential sectors.}  Theorem~\ref{thm:H1} gives $U=\mathfrak U(1+O(e^{-2r}))$; numerically $U/\mathfrak U-1\approx-0.25\,e^{-2r}$ (Table~\ref{tab:U-check}).  The coefficient $e^{-2r_n}$ in Theorem~\ref{thm:A} receives contributions from $u_2$, from the second-order terms of the Cauchy integral, which are of exact order $e^{-2r}$ (for example $\frac{\kappa^{(4)}}{8(\kappa^{(2)})^2}-\frac{5(\kappa^{(3)})^2}{24(\kappa^{(2)})^3}\approx-\frac23e^{-2r}$ with $\kappa^{(k)}=(2r\partial_r)^k\log Y$), and from the conversion factors.  All of these are computable along the lines of Sections~\ref{sec:H1}--\ref{sec:conversion}.

\paragraph{The nonlinear equation.}  An asymptotic equivalent $a_n\sim c\,p_n$ (numerically $c\approx1.6$) would require a packet analysis of the nonlinear equation itself, in which the convolution term acts as a perturbation of relative size $\asymp(r_n/n)^{3/2}$.

\paragraph{Refined linear surrogates.}  Replacing $f^2$ by $2fT_d-T_d^2$, where $T_d$ is the Taylor polynomial of degree $d$, leads to the same scheme with the kernel $2\sqrt\varsigma+1$ replaced by $\mathcal M_d(\varsigma)=2\sqrt\varsigma+1+O(\varsigma^{-1})$.  For $d=2$, $\mathcal M_2(\varsigma)=2\sqrt\varsigma+1-\frac1{2\varsigma}$ has a zero at $\varsigma=\frac14$.  This creates an internal pole in the interval amplitudes, and the correct pole prescription remains to be determined.  The expected form of the constant is $\kappa_{0,d}=2^{-3/4}\pi^{-1/4}e^{1/4-c_A-c_{+,d}}D_{d,\mathrm{eff}}(\log2)$.

\appendix
\section{Explicit inequalities for Section~\ref{sec:nonlinear}}\label{app:explicit}

\begin{lemma}[Explicit Gamma ratio]\label{lem:gamma-explicit}
For $y\ge10$,
\[
 -\tfrac12\log y+\tfrac{3}{8y}\le\log\frac{\Gamma(y-\frac12)}{\Gamma(y)}\le-\tfrac12\log y+\tfrac{3}{8y}+\tfrac{0.14}{y^2}.
\]
\end{lemma}

\begin{proof}
Write $\log\Gamma(z)=(z-\frac12)\log z-z+\frac12\log2\pi+\frac1{12z}+R(z)$ with $-\frac{1}{360z^3}<R(z)<0$.  With $t=\frac1{2y}$, $\log(1-t)=-t-\frac{t^2}2-\frac{t^3}3-\rho_4$ and $\rho_4\in[\frac{t^4}4,\frac{t^4}{4(1-t)}]$, one finds exactly
\[
 \log\frac{\Gamma(y-\frac12)}{\Gamma(y)}=-\tfrac12\log y+\tfrac3{8y}+\epsilon(y),\qquad
 \epsilon(y)=\tfrac{1}{12y^2}+\tfrac1{24y^3}+(1-y)\rho_4+\tfrac{1}{24y(y-\frac12)}+R(y-\tfrac12)-R(y).
\]
The upper bound follows from $(1-y)\rho_4\le0$, $R(y-\frac12)\le0$ and $-R(y)\le\frac1{360y^3}$, which give $\epsilon\le0.1316/y^2$ for $y\ge10$.  The lower bound follows from $(1-y)\rho_4\ge-\frac{1}{48y^3}$ and $R(y-\frac12)\ge-\frac1{360(y-1/2)^3}$, which give $\epsilon>0$.
\end{proof}
\begin{lemma}[Explicit ratios of $\widehat B$]\label{lem:Bhat-explicit}
For $3\le m<n$ and $j=n-m$,
\[
 r_n^{j/2}\Bigl(\frac mn\Bigr)^{1/4}e^{-(j^2+j)\ell'(m)/4}\le\frac{\widehat B_m}{\widehat B_n}\le r_n^{j/2}\Bigl(\frac mn\Bigr)^{1/4}e^{-(j^2+j)\ell'(n)/4}.
\]
\end{lemma}

\begin{proof}
By Lemma~\ref{lem:r-basic}(i), $\ell$ is concave, so $\ell(n)-(n-u)\ell'(u)\le\ell(u)\le\ell(n)-(n-u)\ell'(n)$ for $u\le n$.  Insert this in $\log\frac{\widehat B_m}{\widehat B_n}=\frac14\log\frac{mr_m}{nr_n}+\frac12\int_m^n\ell$, and use $\ell'(u)\le\ell'(m)$ for $u\ge m$.
\end{proof}
\begin{lemma}[Explicit weight bounds]\label{lem:weights-explicit}
Let $n>N=2000$, $n_w=500$, $r=r_n$, $\bar\tau:=(1-e^{-r})^{-1}$, $\pi_k:=r^k/(k!\,e(r))$ ($k\ge1$), and $W_k:=G_{n,k}\widehat B_{n-1-2k}/\widehat B_n$, $j=2k+1$.  Let $K\ge30$ with $\frac{r}{K+2}\le\frac12$, and set $j_{\max}=2K+1$, $w:=j_{\max}/n\le0.05$, $m_{\min}:=n-j_{\max}\ge n_w$.  Define
\[
 E_1=r\bar\tau,\quad E_2=(r^2+r)\bar\tau,\quad E_3=(r^3+3r^2+r)\bar\tau,\quad E_4=(r^4+6r^3+7r^2+r)\bar\tau
\]
(the conditioned Poisson moments).  Let $\widetilde R(k)=(c_aj^2+c_bj+c_c)/n^2$ with $c_a=\frac1{4(1-w)}$, $c_b=\frac3{4(1-w)}$, $c_c=\frac{0.56}{(1-w)^2}$, and
\[
 P^+(k)=\frac{k+2}{2n}-\frac{(1-e^{-r})(j^2+j)}{4n(2r+1)}+\widetilde R(k),\qquad
 Q(k)=\frac{k+2}{2n}+\frac{j^2+j}{4n(2r+1)}+\widetilde R(k),
\]
\[
 P^-(k)=\frac{k+2}{2n}-\frac{j^2+j}{4m_{\min}(2r_{m_{\min}}+1)}.
\]
Let $\mathbb E$ denote expectation under $(\pi_k)_{k\ge1}$, computed exactly from $E_1,\dots,E_4$.  Let $\mathcal T_p:=\sum_{k>K}\pi_kk^p$, which satisfies $\mathcal T_p\le\frac{e^{-r}\bar\tau\,r^{K+1}}{(K+1)!}(K+1)^pS_p$ with $S_0=\frac1{1-\varrho}$, $S_1=\frac1{(1-\varrho)^2}$, $S_2=\frac{1+\varrho}{(1-\varrho)^3}$, $\varrho=\frac r{K+2}$.  Put
\[
 \delta_n^+:=\mathbb E[P^+]+\tfrac12e^{P^+_{\max}}\mathbb E[Q^2]+\textstyle\sum_{k>K}\pi_kQ(k)+\frac{\sqrt\pi}2\sqrt r\,\frac{r^{K+1}}{(K+1)!}S_0,
\]
\[
 \delta_n^-:=\mathcal T_0-\mathbb E[P^-]+\frac{\mathcal T_1+2\mathcal T_0}{2n},
\]
with $P^+_{\max}=\frac{K+2}{2n}+\widetilde R(K)$.  Then
\[
 \sum_{k\le K}W_k\ge1-\delta_n^-,\qquad\sum_{k\ge1,\ n-1-2k\ge n_w}W_k\le1+\delta_n^+.
\]
\end{lemma}

\begin{proof}
Since $\pi_k=r^{j/2}/(\sqrt{2n}\,k!)$, we have $W_k/\pi_k=\frac{\sqrt{2n}}2\frac{\Gamma(y-1/2)}{\Gamma(y)}\cdot\frac{\widehat B_m}{\widehat B_n}r^{-j/2}$ with $y=m/2\ge10$.  Lemmas~\ref{lem:gamma-explicit} and~\ref{lem:Bhat-explicit} give
\[
 \log\frac{W_k}{\pi_k}\le-\tfrac14\log(1-\tfrac jn)+\tfrac3{4m}+\tfrac{0.56}{m^2}-\tfrac{(j^2+j)\ell'(n)}4\le P^+(k)\qquad(k\le K),
\]
using $-\log(1-u)\le u+\frac{u^2}{1-u}$ and $\frac{j+3}{4n}=\frac{k+2}{2n}$.  Likewise $\log(W_k/\pi_k)\ge P^-(k)$, using $-\log(1-u)\ge u$, $\frac3{4m}\ge\frac3{4n}$ and $\ell'(m)\le\ell'(m_{\min})\le\frac1{m_{\min}(2r_{m_{\min}}+1)}$.

For the lower bound, $e^x\ge1+x$ and $-P^-(k)\ge-\frac{k+2}{2n}$ give $\sum_{k\le K}\pi_ke^{P^-}\ge1-\mathcal T_0+\mathbb E[P^-]-\sum_{k>K}\pi_k\frac{k+2}{2n}$.

For the upper bound, use $e^x\le1+x+\frac12x^2e^{\max(x,0)}$, $|P^+|\le Q$, $P^+\le P^+_{\max}$ on $k\le K$, and $\sum_{k\le K}\pi_kP^+\le\mathbb E[P^+]+\sum_{k>K}\pi_kQ$.  Finally, the terms $k>K$ satisfy $W_k\le\frac{\sqrt\pi}{2k!}r^{j/2}$ by Lemma~\ref{lem:crude}(i) (bound on $G_{n,k}$) and~(ii) (bound on $\widehat B_m/\widehat B_n$).  The moments of $Q^2$ use $\mathbb E[Q^2]\le3\bigl(\frac{\mathbb E(k+2)^2}{4n^2}+\frac{\mathbb E(j^2+j)^2}{16n^2(2r+1)^2}+\mathbb E\widetilde R^2\bigr)$, and the Poisson tails use $\frac{r^k}{k!}\le\frac{r^{K+1}}{(K+1)!}\varrho^{k-K-1}$.
\end{proof}
\begin{lemma}[Tail $n\ge10^{12}$]\label{lem:tail-E}
Let $n\ge10^{12}$, so that $r=r_n\ge r_*:=r(10^{12})=12.884\ldots$, and take $K=\lceil3r^2\rceil$ in Lemma~\ref{lem:weights-explicit}.  Then:
\begin{enumerate}[leftmargin=2em,label=(\alph*)]
\item $n\delta_n^+\le0.02$;
\item $\delta_n^-<0$;
\item $F_n\le e^{-n}$;
\item for $j\in\{2,4,5,6,7\}$ (the only indices used in Lemma~\ref{lem:lambda-mu}),
\[
 \beta_{n,j}\le1.0002\cdot2^{-1-j}(n/2)^{-(j+1)/2}L(n)^{(j+1)/2},
 \qquad L(n):=\log(\sqrt{2n}+1)\ge r_n.
\]
\end{enumerate}
\end{lemma}

\begin{proof}
\emph{Preliminaries.}  Since $n=F(r)=\frac12r\,e(r)^2$ exactly, we have $\frac{r^2}n=\frac{2r}{e(r)^2}$ and $\frac{r^4}n=\frac{2r^3}{e(r)^2}$, both decreasing in $r$ for $r\ge2$.  For $r\ge r_*$:
\begin{itemize}[leftmargin=2em]
\item $\bar\tau-1=\frac{e^{-r}}{1-e^{-r}}\le1.0001\,e^{-r}$;
\item $K\le3r^2+1$ and $\varrho=\frac{r}{K+2}\le\frac1{3r}\le\frac1{38}$, so $S_0,S_1\le1.1$ and $S_2\le1.2$;
\item $w=\frac{2K+1}n\le\frac{6r^2+3}n\le10^{-9}$ (the middle term is decreasing in $r$ and equals $9.99\cdot10^{-10}$ at $r_*$), so $c_a\le0.264$, $c_b\le0.79$, $c_c\le0.63$.
\end{itemize}
The hypotheses of Lemma~\ref{lem:weights-explicit} hold.  Moreover
\[
 \frac{r^{K+1}}{(K+1)!}\le\Bigl(\frac{e\,r}{K+1}\Bigr)^{K+1}\le\eta(r):=\Bigl(\frac{e}{3r}\Bigr)^{3r^2},
\]
and $r^{3/2}e^{2r}\eta(r)$ is decreasing for $r\ge r_*$ and smaller than $e^{-1290}$ at $r_*$.  Each bound below is a sum of explicit functions of $r$, and each of them is visibly decreasing on $[r_*,\infty)$.  The bounds therefore hold for all $n\ge10^{12}$ once they hold at $r=r_*$.  We do not need the monotonicity of $\delta_n^\pm$ themselves.

\emph{(a).}  From $E_1=r\bar\tau$, $E_2=(r^2+r)\bar\tau$ and $(1-e^{-r})\bar\tau=1$, one has $\mathbb E[j^2+j]=4E_2+6E_1+2=(4r^2+10r)\bar\tau+2$.  A direct computation gives the exact identity
\[
 n\,\mathbb E[P^+]=\frac{1}{2(2r+1)}+\frac{r(\bar\tau-1)}2+\frac{e^{-r}}{2(2r+1)}+n\,\mathbb E[\widetilde R].
\]
The leading term $\frac1{2(2r+1)}$ is \emph{positive}, and the same holds for $P^-$ (see (b)).  Next,
\[
 n\,\mathbb E[\widetilde R]=\frac{c_a\mathbb E[j^2]+c_b\mathbb E[j]+c_c}{n}\le\frac{2r^2}n,
\]
because $(c_a(4r^2+8r)\bar\tau+c_a+c_b(2r\bar\tau+1)+c_c)/r^2$ is decreasing and $\le2$ at $r_*$.  Similarly:
\begin{itemize}[leftmargin=2em]
\item $\mathbb E(k+2)^2=E_2+4E_1+4\le1.5r^2$;
\item $\frac{\mathbb E(j^2+j)^2}{16(2r+1)^2}\le\frac{(16r^4+144r^3+308r^2+140r)\bar\tau+4}{64r^2}\le0.5r^2$;
\item $\mathbb E[\widetilde R^2]\le r^2/n^2$;
\item $e^{P^+_{\max}}\le1.0001$.
\end{itemize}
Hence $\frac n2e^{P^+_{\max}}\mathbb E[Q^2]\le\frac{1.0001\cdot3}{2}(0.375+0.5+1)\frac{r^2}n\le3\frac{r^2}n$.  For $k\ge1$, $j=2k+1\le3k$ gives $nQ(k)\le0.2j^2\le1.8k^2$.  So the Poisson tails contribute at most
\[
 1.8\,\mathcal T_2+n\tfrac{\sqrt\pi}2\sqrt r\,\eta(r)S_0\le r^{3/2}e^{2r}\eta(r),
\]
using $n\le\frac12re^{2r}$ and $(K+1)^2\le10r^4$.  Altogether,
\[
 n\delta_n^+\le\frac1{2(2r+1)}+r\,e^{-r}+\frac{5r^2}n+r^{3/2}e^{2r}\eta(r),
\]
and at $r=r_*$ the right-hand side is $0.01871\ldots\le0.02$.

\emph{(b).}  Write $m_{\min}=n-j_{\max}$, $r_m:=r_{m_{\min}}$ and $1+\varepsilon:=\frac{n(2r+1)}{m_{\min}(2r_m+1)}$.  The same computation as in (a) gives
\[
 n\,\mathbb E[P^-]=\frac{1-4r(\bar\tau-1)}{2(2r+1)}-\varepsilon\,\frac{\mathbb E[j^2+j]}{4(2r+1)}.
\]
Since $x\,r'(x)=\frac{F(r)}{F'(r)}\le\frac12$, the mean value theorem gives $r-r_m\le\frac{j_{\max}}{2m_{\min}}$.  Hence $1+\varepsilon\le(1-w)^{-2}$ and $\varepsilon\le2.2w\le13.5\frac{r^2}n$.  With $\mathbb E[j^2+j]/2\le2.5r^2$ and $2(2r+1)\le4.2r$, and bounding $\mathcal T_0,\mathcal T_1$ as in (a),
\[
 2(2r+1)\,n\,\delta_n^-\le-1+4.001\,r\,e^{-r}+\frac{34\,r^4}n+r^{3/2}e^{2r}\eta(r).
\]
At $r=r_*$ the right-hand side is $-0.99986\ldots<0$, so $\delta_n^-<0$ for all $n\ge10^{12}$.

\emph{(c).}  $\log\lfloor n/2\rfloor!\ge\lfloor n/2\rfloor\log\frac{\lfloor n/2\rfloor}e$, $r\le L(n)\le\frac12\log(3n)$, and $\lceil(n-n_w)/2\rceil\ge\frac n2-250$.  Both terms of $F_n$ are then at most $e^{-10n}$.

\emph{(d).}  For $y>d>0$, $\log\Gamma(y)-\log\Gamma(y-d)=\int_{y-d}^y\psi\ge d\,\psi(y-d)\ge d\bigl(\log(y-d)-\frac1{y-d}\bigr)$, so $\frac{\Gamma(y-d)}{\Gamma(y)}\le(y-d)^{-d}e^{d/(y-d)}$.  With $y=\frac{n-1}2$, $d=\frac{j+1}2\le4$ and $y-d=\frac{n-j-2}2\ge\frac{n-9}2$, this gives $\frac{\Gamma(y-d)}{\Gamma(y)}\le(n/2)^{-d}(1-\frac9n)^{-4}e^{8/(n-9)}\le(1+10^{-10})(n/2)^{-d}$.  Finally $e^{r}-1=\sqrt{2n/r}\le\sqrt{2n}$, so $r_n\le L(n)$.  The bound in (d) uses $j\le7$; it is not claimed uniformly in $j$.
\end{proof}
\section{Certification script}\label{app:script}

The following Python script (requires \texttt{python-flint}, which provides Arb ball arithmetic) produces the enclosures of Proposition~\ref{prop:certified-D}.  Its output (balls printed as \texttt{[midpoint +/- radius]}) is
\begin{Verbatim}[breaklines=true,breakanywhere=true,fontsize=\scriptsize]
D(log 2) in [ [0.10127245360674787021043 +/- 3.40e-24] , [0.10154243786657825053470 +/- 9.06e-25] ]
R_sup <= [2.0005909329046289851783 +/- 4.14e-23]    m-tail T <= [1.5437114174626984732804e-24 +/- 7.50e-48]
D_0 in [ [0.049347236434747195760187 +/- 5.00e-25] , [0.049441321234545306667618 +/- 1.92e-25] ]
D_1 in [ [0.071427421405203972426534 +/- 1.65e-25] , [0.071536511279376213678916 +/- 4.81e-25] ]
D_2 in [ [-0.0033803745098344092911979 +/- 4.31e-26] , [-0.0033453936998630792731824 +/- 3.54e-26] ]
D_3 in [ [-0.015177158957346392753607 +/- 2.22e-25] , [-0.015152135090449547760727 +/- 4.4e-28] ]
c_A in [0.25658987017942205664 +/- 3.63e-21]   c_+ in [-0.7130404230509238245267 +/- 4.53e-23]
kappa_0 in [ [0.091672472320368302330642 +/- 3.34e-25] , [0.091916863799923208585277 +/- 4.06e-25] ]
\end{Verbatim}
\begin{Verbatim}[breaklines=true,breakanywhere=true,fontsize=\scriptsize]
"""
Certified enclosure of D(log 2) (and of kappa_0) by Arb ball arithmetic.
Requires: pip install python-flint
Every quantity is a rigorous ball; the integral over v in [0,1] is enclosed by
sum_i |I_i| * range(f on I_i), with each factor's range on I_i obtained from
monotonicity (or a mean-value bound for R), and the tails in l and m bounded
explicitly (see Proposition "Certified enclosure of D(log 2)").
"""
from flint import arb, ctx
ctx.prec = 80
N, L, M = 4096, 4000, 30          # v-subintervals, terms of R-series, interval index cut-off
g, pi, two = arb.const_euler(), arb.pi(), arb(2)
iv = lambda lo, hi: lo.union(hi)   # ball containing [lo, hi]

# R(v): log R = v*gamma/2 + q_v(1) + sum_{2<=l<=L} q_v(l) + tail_L(v)
LA = [None, None] + [(2*arb(l).sqrt() + 1).log() for l in range(2, L+1)]
SD = sum(arb(1)/(2*l*(l-1)) + arb(1)/(4*arb(l-1)**arb(1.5)) for l in range(2, L+1))  # sum of |d q_v(l)/dv| bounds
def tail(a, b):   # sum_{l>L} q_v(l) for v in [a,b]
    lo = -b*(arb(L)**arb(-1.5) + 2*arb(L)**arb(-0.5))/4
    hi = b*b/(4*L) - a/(2*(1 + 1/(2*arb(L).sqrt()))*arb(L+1).sqrt())
    return iv(lo, hi)
def theta(v, m): return sum((2*(v+t).sqrt()).atan() for t in range(m+1))
def P(v, m):
    p = arb(1)
    for t in range(m+1): p *= (v + t + arb(1)/4).sqrt()
    return p

Dm = [arb(0)]*M
Rsup = None
for i in range(N):
    a, b = arb(i)/N, arb(i+1)/N
    c, h = (a+b)/2, arb(1)/(2*N)
    S = sum(LA[l] - (2*(l-c).sqrt() + 1).log() - c/(2*l) for l in range(2, L+1))
    S += iv(-h*SD, h*SD)                                   # mean-value bound, l >= 2
    A1 = lambda v: arb(3).log() - (2*(1-v).sqrt() + 1).log()  # increasing in v
    q1 = iv(A1(a) - b/2, A1(b) - a/2)                       # l = 1 term
    R = (iv(a*g/2, b*g/2) + q1 + S + tail(a, b)).exp()
    Rsup = R if Rsup is None else Rsup.union(R)
    pw = iv(two**(-b), two**(-a))                           # 2^{-v}, decreasing
    for m in range(M):
        s = iv(theta(a, m), theta(b, m)).sin()              # theta_m increasing
        f = pw * iv(m+a, m+b) * R * s * iv(1/P(b, m), 1/P(a, m)) / (pi * two**(m+1))
        Dm[m] += f / N
bm = lambda m: arb(m+1)/(pi * two**(m+1) * P(arb(0), m))   # |D_m| <= Rsup * b_m
# b_{m+1}/b_m <= 0.1 for m >= 30, so sum_{m>=M+60} b_m <= sum_{M<=m<M+60} b_m: factor 2
T = 2 * Rsup.upper() * sum(bm(m) for m in range(M, M+60))
D = sum(Dm) + iv(-T, T)
print("D(log 2) in [", D.lower(), ",", D.upper(), "]")
print("R_sup <=", Rsup.upper(), "   m-tail T <=", T.upper())
for m in range(4): print("D_%d in [" % m, Dm[m].lower(), ",", Dm[m].upper(), "]")

# c_A = G(r(3))/2 with r(3) enclosed by bisection; c_+ by its zeta series
F = lambda r: r*(r.exp() - 1)**2/2
lo, hi = arb('1.18'), arb('1.181')
assert F(lo).upper() < 3 and F(hi).lower() > 3
for _ in range(60):
    mid = (lo + hi)/2
    if F(mid).upper() < 3: lo = mid
    elif F(mid).lower() > 3: hi = mid
    else: break
G = lambda r: F(r)*r.log() - (2*r).exp()/4 + r.exp() - r/2
cA = G(iv(lo, hi))/2
cp = arb('0.5').zeta()/2 - g/8 + sum((-1)**(k+1)*(arb(k)/2).zeta()/(k*two**k) for k in range(3, 200))
cp += iv(-3*two**(-200), 3*two**(-200))                    # |tail| <= zeta(100) 2^{-199}/200
kappa = two**arb(-0.75) * pi**arb(-0.25) * (arb(0.25) - cA - cp).exp() * D
print("c_A in", cA, "  c_+ in", cp)
print("kappa_0 in [", kappa.lower(), ",", kappa.upper(), "]")
\end{Verbatim}

\section{Certification script for the nonlinear comparison}\label{app:script-E}

The following script (Python, with \texttt{python-flint}) performs the exact and ball-arithmetic computations of Theorem~\ref{thm:nonlinear}; it runs in about twenty seconds.  It checks that the blocks cover $2000<n\le10^{12}$ without gaps and that $\delta^-<1$ on every block, and prints every intermediate quantity quoted in the proof; printed lower bounds are rounded down and upper bounds up.  Output (balls printed as \texttt{[midpoint +/- radius]}):
\begin{Verbatim}[breaklines=true,breakanywhere=true,fontsize=\scriptsize]
T_N (N=2000)        = [1.5504279641932238616067530679 +/- 2.84e-29]
blocks              : 7984 covering 2001 .. 1000000000000
envelope base       : 0.082886 <= x_m <= 0.084803  (500<=m<=2000)
X_small <= 0.091031   P_small <= 0.141048
blocks: sum lambda <= [0.43026545774739517809963171765 +/- 3.77e-30]   sum mu <= [4.7476932166733568334441274119e-5 +/- 3.92e-34]
envelope at 10^12  : 0.077208 <= x_n <= 0.258452
tail n>10^12       : sum lambda <= [0.00029546269377013098745446802575 +/- 4.49e-33]   sum mu <= [3.1542438821027453746678955029e-19 +/- 2.36e-48]
sum_{n>N} lambda_n <= [0.43056092044116530908708618568 +/- 1.24e-31]   Lambda <= [1.5381200445968036117825006268 +/- 1.38e-29]
sum_{n>N} mu_n     <= [4.7476932166733883758829484394e-5 +/- 4.37e-36]
RESULT: 1 <= a_n/p_n <= [2.3850143615772961334703181969 +/- 3.16e-29] for all n >= 2, n != 3
\end{Verbatim}
\begin{Verbatim}[breaklines=true,breakanywhere=true,fontsize=\scriptsize]
"""
Computer-assisted proof of  1 <= a_n/p_n <= C  for all n  (Theorem B).
Part 1: exact integer arithmetic for n <= N = 2000 (p_n, a_n, T_N).
Part 2: Arb ball arithmetic: base envelopes of x_m = p_m/B_m, then geometric
        blocks N < n <= 10^12 (explicit bounds delta^+-, F_n, lambda_n, mu_n).
Part 3: explicit analytic tail n > 10^12; final constant.
Requires python-flint.  All inequalities used are those of Section 7 and Appendix A.
"""
import math
from math import comb
from fractions import Fraction
from flint import arb, ctx
ctx.prec = 100
N, NW, NINF = 2000, 500, 10**12
# ---------------- Part 1: exact integers
p = [0]*(N+1); a = [0]*(N+1); p[2] = a[2] = 1
for n in range(3, N+1):
    c = 1; sp = sa = 0
    for k in range(1, (n-3)//2 + 1):
        num = c*2*(n-1-2*k); assert num % k == 0; c = num//k     # binom((n-3)/2,k) 4^k
        sp += c*p[n-1-2*k]; sa += c*a[n-1-2*k]
    f = 0
    if n % 2 == 0:
        mm = n//2; v = comb(2*mm-2, mm-1); assert v % mm == 0; f = v//mm
    p[n] = f + sp; a[n] = f + sa + sum(a[j]*a[n-1-j] for j in range(2, n-2))
TN = max(Fraction(a[m], p[m]) for m in range(2, N+1) if m != 3)
# ---------------- Part 2: Arb
pi, two = arb.pi(), arb(2)
iv = lambda lo, hi: lo.union(hi)
def F(r): return r*(r.exp()-1)**2/2
def rr(x):                       # certified enclosure of r(x), F(r)=x, for integer x >= 3
    r = 0.5*math.log(2*x)
    for _ in range(100):
        e = math.expm1(r); r -= (r*e*e/2 - x)/(e*(e/2 + r*math.exp(r)))
    lo, hi = arb(r*(1-1e-12)), arb(r*(1+1e-12)); X = arb(x)
    assert F(lo).upper() < X.lower() and F(hi).lower() > X.upper()
    return iv(lo, hi)
G = lambda r: F(r)*r.log() - (2*r).exp()/4 + r.exp() - r/2
G3 = G(rr(3))
def logB(m):
    r = rr(m); return m*two.log() + (arb(m-1)/2).lgamma() + (arb(m)*r).log()/4 - (G(r)-G3)/2
xs = {m: (arb(p[m]).log() - logB(m)).exp() for m in range(7, N+1)}
M0 = arb(max(xs[m].upper() for m in range(NW, N+1))); m0 = arb(min(xs[m].lower() for m in range(NW, N+1)))
Xsmall = max(xs[m].upper() for m in range(7, NW))
Psmall = max((arb(p[m])/(two**m*(arb(m-1)/2).gamma())).upper() for m in range(2, NW) if m != 3)
B7 = logB(7).exp(); eps_bar = arb('0.14')
def block(n1, n2, Mst, mst):
    nb = iv(arb(n1), arb(n2)); rb = iv(rr(n1), rr(n2)); rhi = float(rb.upper())
    K = max(30, math.ceil(3*rhi*rhi)); jmax = 2*K+1; mmin = n1 - jmax
    assert mmin >= NW and jmax/n1 <= 0.05 and rhi/(K+2) <= 0.5
    w = arb(jmax)/n1; er = (-rb).exp(); tau = 1/(1-er)
    E1, E2 = rb*tau, (rb**2+rb)*tau; E3, E4 = (rb**3+3*rb**2+rb)*tau, (rb**4+6*rb**3+7*rb**2+rb)*tau
    Ej, Ej2 = 1+2*E1, 1+4*E1+4*E2; Ejj = Ej2+Ej
    Ej4 = 16*E4+32*E3+24*E2+8*E1+1; Ejjsq = 16*E4+48*E3+52*E2+24*E1+4
    ca, cb, cc = 1/(4*(1-w)), 3/(4*(1-w)), 4*eps_bar/(1-w)**2
    EP = (E1+2)/(2*nb) - (1-er)/(nb*(2*rb+1))*Ejj/4 + (ca*Ej2+cb*Ej+cc)/nb**2
    EQ2 = 3*((E2+4*E1+4)/(4*nb**2) + Ejjsq/(16*nb**2*(2*rb+1)**2) + 3*(ca**2*Ej4+cb**2*Ej2+cc**2)/nb**4)
    Pmax = arb(K+2)/(2*nb) + (ca*jmax**2+cb*jmax+cc)/nb**2
    rho = rb/(K+2); base = (arb(K+1)*rb.log() - arb(K+2).lgamma()).exp()
    S0, S1, S2 = 1/(1-rho), 1/(1-rho)**2, (1+rho)/(1-rho)**3
    T0, T1, T2 = er*tau*base*S0, er*tau*base*(K+1)*S1, er*tau*base*(K+1)**2*S2
    q2 = 1/(nb*(2*rb+1)) + 4*ca/nb**2
    q1 = 1/(2*nb) + 6/(4*nb*(2*rb+1)) + (4*ca+2*cb)/nb**2
    q0 = 1/nb + 2/(4*nb*(2*rb+1)) + (ca+cb+cc)/nb**2
    dplus = EP + Pmax.exp()*EQ2/2 + (q2*T2+q1*T1+q0*T0) + pi.sqrt()/2*rb.sqrt()*base*S0
    Lm = 1/(arb(mmin)*(2*arb(rr(mmin).lower())+1))
    dminus = T0 - ((E1+2)/(2*nb) - Lm*Ejj/4) + (T1+2*T0)/(2*nb)
    dp, dm = max(arb(0), dplus.upper()), max(arb(0), dminus.upper())   # monotone envelopes (Definition envelopes)
    assert dm < 1                              # delta^- < 1, so m stays positive
    lr = rb.log().upper()
    Fn = (((arb(n2)/2*lr) - (arb(n1//2)+1).lgamma()).exp()/(4*pi.sqrt())
          + ((arb(n2)/2*lr) - (arb((n1-NW)//2)+1).lgamma()).exp()*(NW//2)*pi.sqrt()/2*Psmall).upper()
    L = n2 - n1 + 1
    Mend = (Mst + L*Fn)*(1+dp)**L; mend = mst*(1-dm)**L
    assert mend > 0
    def beta(j):     # >= B_{n-1-j}/B_n on the block
        g = ((arb(n1)-j-2)/2).lgamma() - ((arb(n1)-1)/2).lgamma()
        return two**(-1-j)*g.exp()*arb(rb.upper())**(arb(j+1)/2)
    lam = 2*(Mend/mend)*sum(a[j]*beta(j) for j in (2, 4, 5, 6))
    Xb = Xsmall if Xsmall > Mend else Mend
    mu = (arb(n2)-14)*Xb**2*B7*beta(7)/mend
    return Mend.upper(), mend.lower(), (L*lam).upper(), (L*mu).upper()
Mst, mst, SL, SM, n1 = M0, m0, arb(0), arb(0), N+1
nblocks, covered_to = 0, N
while n1 <= NINF:
    n2 = min(NINF, n1 + n1//400)          # consecutive integer blocks [n1, n2]
    assert n1 == covered_to + 1 and n2 >= n1
    Mst, mst, l, mu = block(n1, n2, Mst, mst); SL += l; SM += mu
    covered_to, n1, nblocks = n2, n2 + 1, nblocks + 1
assert covered_to == NINF                 # every n with N < n <= 10^12 is in exactly one block
# ---------------- Part 3: tail n > NINF (Lemma 'Tail': n delta+ <= 0.02, delta- < 0, F_n <= e^{-n}, beta bound for j<=7)
cp = arb('0.02'); LI = ((2*arb(NINF)).sqrt()+1).log()
def tail_sum(s, e, C):
    den = s - 1 - e/(2*LI); assert den > 0
    return C*LI**e*arb(NINF)**(1-s)/den
ratio = (Mst + arb('1e-100'))/mst
lam_t = sum(tail_sum(arb(j+1)/2 - cp, arb(j+1)/2,
            2*a[j]*ratio*two**(-1-j)*two**(arb(j+1)/2)*arb(NINF)**(-cp)*arb('1.0002')) for j in (2, 4, 5, 6))
Xb = max(Xsmall, (Mst*arb('1.0001')).upper())
mu_t = tail_sum(arb(3) - 2*cp, arb(4), Xb**2*B7*two**(-8)*two**4/mst*arb('1.0002')*arb(NINF)**(-2*cp))
SLb, SMb, Mend_X, mend_X = SL, SM, Mst, mst
SL, SM = SL + lam_t, SM + mu_t
Lam = SL.exp(); TNa = arb(TN.numerator)/arb(TN.denominator)
assert (TNa*Lam*SM).upper() < 1
C = Lam/(1/TNa - Lam*SM)
def dn(x, d=6):   # decimal string <= every point of the ball x (lower bounds are rounded down)
    y = x.lower()*10**d; k = math.floor(float(y))
    while not (arb(k) <= y): k -= 1
    return "%d.%0*d" % (k//10**d, d, k % 10**d)
def up(x, d=6):   # decimal string >= every point of the ball x (upper bounds are rounded up)
    y = x.upper()*10**d; k = math.ceil(float(y))
    while not (arb(k) >= y): k += 1
    return "%d.%0*d" % (k//10**d, d, k % 10**d)
print("T_N (N=2000)        =", TNa)
print("blocks              :", nblocks, "covering", N+1, "..", covered_to)
print("envelope base       : %s <= x_m <= %s  (500<=m<=2000)" % (dn(m0), up(M0)))
print("X_small <= %s   P_small <= %s" % (up(Xsmall), up(Psmall)))
print("blocks: sum lambda <=", SLb.upper(), "  sum mu <=", SMb.upper())
print("envelope at 10^12  : %s <= x_n <= %s" % (dn(mend_X), up(Mend_X)))
print("tail n>10^12       : sum lambda <=", lam_t.upper(), "  sum mu <=", mu_t.upper())
print("sum_{n>N} lambda_n <=", SL.upper(), "  Lambda <=", Lam.upper())
print("sum_{n>N} mu_n     <=", SM.upper())
print("RESULT: 1 <= a_n/p_n <=", max(TNa, C).upper(), "for all n >= 2, n != 3")
\end{Verbatim}

\section{Certification script for general $k$: the constants $D_k$ and $\kappa_k$}\label{app:script-Dk}

The following script (Python, with \texttt{python-flint}) generalizes Appendix~\ref{app:script} and produces the enclosures of Table~\ref{tab:kappa}; it takes $k$ as argument and runs in about one minute.  It uses Lemma~\ref{lem:q-bounds} with $2$ replaced by $a=\sqrt k$: $|\partial_vq_v(t)|\le\frac1{2t(t-1)}+\frac1{2a(t-1)^{3/2}}$, and, for $v\in[a_-,b]$, $\sum_{\ell>L}q_v(\ell)\in\bigl[-\frac b{2a}(L^{-3/2}+2L^{-1/2}),\ \frac{b^2}{4L}-\frac{a_-}{a(1+1/(a\sqrt L))\sqrt{L+1}}\bigr]$.  The tail in $m$ uses $b_{k,m+1}/b_{k,m}\le\frac{M+2}{(M+1)\sqrt{1+k(M+1)}}$ for $m\ge M$.  For $k=4$ it reproduces the enclosure of Proposition~\ref{prop:certified-D}.  Output for $k=1$:
\begin{Verbatim}[breaklines=true,breakanywhere=true,fontsize=\scriptsize]
k=1  D_k in [[0.13521201 +/- 1.46e-9], [0.13560232 +/- 3.01e-9]]   c_+ in [-1.13336063030 +/- 1.47e-12]   kappa_k in [[0.30317232 +/- 3.50e-9], [0.30404749 +/- 3.54e-9]]   (R_sup<=[1.00051 +/- 1.26e-6], m-tail<=[6.66e-17 +/- 1.25e-20])
\end{Verbatim}
\begin{Verbatim}[breaklines=true,breakanywhere=true,fontsize=\scriptsize]
"""
Certified enclosure of D_k and kappa_k (k binary connectives) by Arb ball arithmetic.
Usage: python3 cert_D_k.py k        (requires python-flint)
   D_k = int_0^1 k^{-v/2} sum_m w_{k,m}(v) dv,
   w_{k,m}(v) = (a/2)(m+v) R_k(v) sin(theta_{k,m}(v)) / (pi prod_{t<=m} sqrt(1+k(v+t))),  a = sqrt(k),
   theta_{k,m}(v) = sum_{t<=m} arctan(a sqrt(v+t)),
   log R_k(v) = v gamma/2 + sum_{l>=1} q_v(l),  q_v(l) = log(1+a sqrt l) - log(1+a sqrt(l-v)) - v/(2l),
   kappa_k = 2^{-3/2} pi^{-1/4} k^{1/2-1/(2k)} exp(1/k - c_{+,k}) D_k,
   c_{+,k} = zeta(1/2)/a - gamma/(2k) + log(1+1/a) - 1/a + 1/(2k) + sum_{m>=3} (-1)^{m+1}(zeta(m/2)-1)/(m a^m).
For k = 4 this is the script of Appendix B (kappa_4 = kappa_0 e^{c_A}).
"""
import sys
from flint import arb, ctx
ctx.prec = 80
k = int(sys.argv[1]); K_ = arb(k); a = K_.sqrt()
N, L, M = 4096, 4000, 30
g, pi, two = arb.const_euler(), arb.pi(), arb(2)
iv = lambda lo, hi: lo.union(hi)
LA = [None, None] + [(1 + a*arb(l).sqrt()).log() for l in range(2, L+1)]
SD = sum(arb(1)/(2*l*(l-1)) + 1/(2*a*arb(l-1)**arb(1.5)) for l in range(2, L+1))   # Lemma q-bounds_k (ii)
def tail(lo_, hi_):    # sum_{l>L} q_v(l), v in [lo_, hi_]   (Lemma q-bounds_k (iii))
    lo = -hi_*(arb(L)**arb(-1.5) + 2*arb(L)**arb(-0.5))/(2*a)
    hi = hi_*hi_/(4*L) - lo_/(a*(1 + 1/(a*arb(L).sqrt()))*arb(L+1).sqrt())
    return iv(lo, hi)
def theta(v, m): return sum((a*(v+t).sqrt()).atan() for t in range(m+1))
def P(v, m):
    p = arb(1)
    for t in range(m+1): p *= (1 + K_*(v + t)).sqrt()
    return p
Dm = [arb(0)]*M; Rsup = None
A1 = lambda v: (1+a).log() - (1 + a*(1-v).sqrt()).log()     # increasing in v
for i in range(N):
    lo_, hi_ = arb(i)/N, arb(i+1)/N
    c, h = (lo_+hi_)/2, arb(1)/(2*N)
    S = sum(LA[l] - (1 + a*(l-c).sqrt()).log() - c/(2*l) for l in range(2, L+1))
    S += iv(-h*SD, h*SD)
    q1 = iv(A1(lo_) - hi_/2, A1(hi_) - lo_/2)
    R = (iv(lo_*g/2, hi_*g/2) + q1 + S + tail(lo_, hi_)).exp()
    Rsup = R if Rsup is None else Rsup.union(R)
    pw = iv(K_**(-hi_/2), K_**(-lo_/2))                        # k^{-v/2}, decreasing
    for m in range(M):
        s = iv(theta(lo_, m), theta(hi_, m)).sin()
        f = pw * iv(m+lo_, m+hi_) * R * s * iv(1/P(hi_, m), 1/P(lo_, m)) * a/(2*pi)
        Dm[m] += f / N
bm = lambda m: a*arb(m+1)/(2*pi*P(arb(0), m))                  # |D_m| <= Rsup b_m
rhoM = arb(M+2)/((M+1)*(1 + K_*(M+1)).sqrt())                 # b_{m+1}/b_m <= rhoM for m >= M
assert rhoM < 1
T = Rsup.upper()*bm(M)/(1-rhoM)
D = sum(Dm) + iv(-T, T)
cp = arb('0.5').zeta()/a - g/(2*K_) + (1+1/a).log() - 1/a + 1/(2*K_)
cp += sum((-1)**(m+1)*((arb(m)/2).zeta()-1)/(m*a**m) for m in range(3, 200))
cp += iv(-two**(-100), two**(-100))                            # |tail| <= sum_{m>=200} 2^{1-m/2}/m
kappa = two**arb(-1.5) * pi**arb(-0.25) * K_**(arb(1)/2 - 1/(2*K_)) * (1/K_ - cp).exp() * D
print("k=%d  D_k in [%s, %s]   c_+ in %s   kappa_k in [%s, %s]   (R_sup<=%s, m-tail<=%s)" % (
      k, D.lower().str(8), D.upper().str(8), cp.str(12), kappa.lower().str(8), kappa.upper().str(8),
      Rsup.upper().str(6), T.upper().str(3)))
\end{Verbatim}

\section{Certification script for general $k$: the nonlinear comparison}\label{app:script-Bk}

The following script generalizes Appendix~\ref{app:script-E} and proves Theorem~\ref{thm:Bk} for the value of $k$ given as argument (about $25$ seconds per value).  It implements the modifications listed in Section~\ref{sec:Bk}, the choice of $K$ per block, and the tail Lemma~\ref{lem:tailk}, whose hypotheses and inequalities $\Phi_-(r_*)<0$, $\Phi_+(r_*)\le0.025$ are checked by assertions.  For $k=4$ it reproduces exactly the output of Appendix~\ref{app:script-E}.  Output for $k=1$:
\begin{Verbatim}[breaklines=true,breakanywhere=true,fontsize=\scriptsize]
k = 1   eta = 2.0000000
  T_N (N=2000)        = 1.897919  (max attained at m=2000)
  blocks              : 7984 covering 2001 .. 1000000000000
  envelope base       : 0.113591 <= x_m <= 0.117461  (500<=m<=2000)
  envelope at NINF    : 0.109130 <= x_n <= 0.411336
  r_* = r_k(10^12)    = [12.2175 +/- 6.96e-6] ;  Phi_+(r_*) <= 0.01969 ;  Phi_-(r_*) <= [-0.999758 +/- 3.91e-7]
  sum lambda <= 0.737197   sum mu <= [0.0001193 +/- 3.63e-8]   Lambda <= 2.090069
  criterion T_N*Lambda*sum mu <= [0.0004731 +/- 6.69e-9]
  RESULT: 1 <= N_{k,n}/P_{k,n} <= 3.9687 for all n >= 2, n != 3
\end{Verbatim}
\begin{Verbatim}[breaklines=true,breakanywhere=true,fontsize=\scriptsize]
"""
Computer-assisted proof of  1 <= N_{k,n}/P_{k,n} <= C_k  for all n >= 2, n != 3  (Theorem B_k),
for two quantifiers and k binary connectives.  Usage:  python3 cert_B_k.py k
Normalisation: eta = 2/sqrt(k), a_n = (k/2) k^{-n/2} N_{k,n}, p_n = (k/2) k^{-n/2} P_{k,n},
so that a_n/p_n = N_{k,n}/P_{k,n} and
   a(x) = eta x a(phi(x)) - eta x a(x) + eta x a(x)^2 + C(x),  p(x) = same without eta x p(x)^2.
Part 1: exact integers N_{k,n}, P_{k,n} for n <= N = 2000.
Part 2: Arb ball arithmetic: base envelopes and blocks N < n <= NINF.
Part 3: analytic tail n > NINF (Lemma Tail_k), all checks done at r_* = r_k(NINF).
For k = 4 this reproduces the script of Appendix C of the paper.
"""
import sys, math
from math import comb
from fractions import Fraction
from flint import arb, ctx
ctx.prec = 100
k = int(sys.argv[1]); assert k >= 1
N, NW = 2000, 500
NINF = 10**12
# ---------------- Part 1: exact integers (actual formula counts)
P = [0]*(N+1); A = [0]*(N+1); P[2] = A[2] = 2
for n in range(3, N+1):
    c = 1; sp = sa = 0
    for j in range(1, (n-3)//2 + 1):
        num = c*2*(n-1-2*j)*k; assert num % j == 0; c = num//j      # binom((n-3)/2,j) (4k)^j
        sp += c*P[n-1-2*j]; sa += c*A[n-1-2*j]
    f = 0
    if n % 2 == 0:
        mm = n//2; v = comb(2*mm-2, mm-1); assert v % mm == 0; f = 2*(v//mm)*k**(mm-1)
    P[n] = f + 2*sp
    A[n] = f + 2*sa + k*sum(A[j]*A[n-1-j] for j in range(2, n-2))
assert P[5] == 16*k and A[5] == 20*k           # (p_5, a_5) = (4 eta, 5 eta) after normalisation
TN = max(Fraction(A[m], P[m]) for m in range(2, N+1) if m != 3)
argmaxT = max((m for m in range(2, N+1) if m != 3), key=lambda m: Fraction(A[m], P[m]))
# ---------------- Part 2: Arb
pi, two, K_ = arb.pi(), arb(2), arb(k)
eta = 2/K_.sqrt()
iv = lambda lo, hi: lo.union(hi)
def F(r): return 2*r*(r.exp()-1)**2/K_                     # F_k(r) = (2/k) r e(r)^2
def rr(x):                        # certified enclosure of r_k(x), F_k(r) = x
    r = 0.5*math.log(k*x + 1) + 0.5
    for _ in range(200):
        e = math.expm1(r); r -= (2*r*e*e/k - x)/((2/k)*e*(e + 2*r*math.exp(r)))
    lo, hi = arb(r*(1-1e-12)), arb(r*(1+1e-12)); X = arb(x)
    assert F(lo).upper() < X.lower() and F(hi).lower() > X.upper()
    return iv(lo, hi)
G = lambda r: F(r)*r.log() - (2*r).exp()/K_ + 4*r.exp()/K_ - 2*r/K_
G3 = G(rr(3)); assert G3 > 0                    # c_{A,k} > 0, used in Lemma 7.5_k (B_n >= r_n^{-n/2})
def logB(m):                      # log B_m, B_m = 2^m Gamma((m-1)/2) (m r)^{1/4} A_m
    r = rr(m); return m*two.log() + (arb(m-1)/2).lgamma() + (arb(m)*r).log()/4 - (G(r)-G3)/2
lognorm = lambda m: (K_/2).log() - arb(m)/2*K_.log()       # log of (k/2) k^{-m/2}
def lp(m):  return arb(P[m]).log() + lognorm(m)            # log p_m (normalised)
xs = {m: (lp(m) - logB(m)).exp() for m in range(7, N+1)}
M0 = arb(max(xs[m].upper() for m in range(NW, N+1))); m0 = arb(min(xs[m].lower() for m in range(NW, N+1)))
assert m0 > 0
Xsmall = max(xs[m].upper() for m in range(7, NW))
Psmall = max(((lp(m)).exp()/(two**m*(arb(m-1)/2).gamma())).upper() for m in range(2, NW) if m != 3)
aj = {j: (arb(A[j]).log() + lognorm(j)).exp() for j in (2, 4, 5, 6)}   # normalised a_j
B7 = logB(7).exp(); eps_bar = arb('0.14')
def block(n1, n2, Mst, mst):
    nb = iv(arb(n1), arb(n2)); rb = iv(rr(n1), rr(n2)); rhi = float(rb.upper())
    K = max(30, min(math.ceil(3*rhi*rhi), (n1//20 - 1)//2)); jmax = 2*K+1; mmin = n1 - jmax
    assert mmin >= NW and jmax/n1 <= 0.05 and rhi/(K+2) <= 0.5
    w = arb(jmax)/n1; er = (-rb).exp(); tau = 1/(1-er)
    E1, E2 = rb*tau, (rb**2+rb)*tau; E3, E4 = (rb**3+3*rb**2+rb)*tau, (rb**4+6*rb**3+7*rb**2+rb)*tau
    Ej, Ej2 = 1+2*E1, 1+4*E1+4*E2; Ejj = Ej2+Ej
    Ej4 = 16*E4+32*E3+24*E2+8*E1+1; Ejjsq = 16*E4+48*E3+52*E2+24*E1+4
    ca, cb, cc = 1/(4*(1-w)), 3/(4*(1-w)), 4*eps_bar/(1-w)**2
    EP = (E1+2)/(2*nb) - (1-er)/(nb*(2*rb+1))*Ejj/4 + (ca*Ej2+cb*Ej+cc)/nb**2
    EQ2 = 3*((E2+4*E1+4)/(4*nb**2) + Ejjsq/(16*nb**2*(2*rb+1)**2) + 3*(ca**2*Ej4+cb**2*Ej2+cc**2)/nb**4)
    Pmax = arb(K+2)/(2*nb) + (ca*jmax**2+cb*jmax+cc)/nb**2
    rho = rb/(K+2); base = (arb(K+1)*rb.log() - arb(K+2).lgamma()).exp()
    S0, S1, S2 = 1/(1-rho), 1/(1-rho)**2, (1+rho)/(1-rho)**3
    T0, T1, T2 = er*tau*base*S0, er*tau*base*(K+1)*S1, er*tau*base*(K+1)**2*S2
    q2 = 1/(nb*(2*rb+1)) + 4*ca/nb**2
    q1 = 1/(2*nb) + 6/(4*nb*(2*rb+1)) + (4*ca+2*cb)/nb**2
    q0 = 1/nb + 2/(4*nb*(2*rb+1)) + (ca+cb+cc)/nb**2
    dplus = EP + Pmax.exp()*EQ2/2 + (q2*T2+q1*T1+q0*T0) + eta*pi.sqrt()/2*rb.sqrt()*base*S0
    Lm = 1/(arb(mmin)*(2*arb(rr(mmin).lower())+1))
    dminus = T0 - ((E1+2)/(2*nb) - Lm*Ejj/4) + (T1+2*T0)/(2*nb)
    dp, dm = max(arb(0), dplus.upper()), max(arb(0), dminus.upper())
    assert dm < 1
    lr = rb.log().upper()
    Fn = (((arb(n2)/2*lr) - (arb(n1//2)+1).lgamma()).exp()/(4*pi.sqrt())
          + eta*((arb(n2)/2*lr) - (arb((n1-NW)//2)+1).lgamma()).exp()*(NW//2)*pi.sqrt()/2*Psmall).upper()
    L = n2 - n1 + 1
    Mend = (Mst + L*Fn)*(1+dp)**L; mend = mst*(1-dm)**L
    assert mend > 0
    def beta(j):     # >= B_{n-1-j}/B_n on the block
        g = ((arb(n1)-j-2)/2).lgamma() - ((arb(n1)-1)/2).lgamma()
        return two**(-1-j)*g.exp()*arb(rb.upper())**(arb(j+1)/2)
    lam = 2*eta*(Mend/mend)*sum(aj[j]*beta(j) for j in (2, 4, 5, 6))
    Xb = Xsmall if Xsmall > Mend else Mend
    mu = eta*(arb(n2)-14)*Xb**2*B7*beta(7)/mend
    return Mend.upper(), mend.lower(), (L*lam).upper(), (L*mu).upper()
Mst, mst, SL, SM, n1 = M0, m0, arb(0), arb(0), N+1
nblocks, covered_to = 0, N
while n1 <= NINF:
    n2 = min(NINF, n1 + n1//400)
    assert n1 == covered_to + 1 and n2 >= n1
    Mst, mst, l, mu = block(n1, n2, Mst, mst); SL += l; SM += mu
    covered_to, n1, nblocks = n2, n2 + 1, nblocks + 1
assert covered_to == NINF
# ---------------- Part 3: tail n > NINF  (Lemma Tail_k; every bound is a decreasing function of r, checked at r_*)
rs = arb(rr(NINF).lower()); ers = rs.exp() - 1
assert rs > 12                                      # needed for the moment inequalities of Lemma Tail_k
eta_r = ((arb(1).exp()/(3*rs)).log()*3*rs**2).exp() # (e/(3r))^{3r^2}
tailr = 4*rs**arb(1.5)*(2*rs).exp()*eta_r            # super-exponentially small tail terms
r2n = K_*rs/(2*ers**2)                               # r^2/n = k r/(2 e(r)^2)
Phi_plus = (1+(-rs).exp())/(2*(2*rs+1)) + rs*(-rs).exp()/(2*(1-(-rs).exp())) + 5*r2n + tailr
Phi_minus = -1 + arb('4.001')*rs*(-rs).exp() + 34*r2n*rs**2 + tailr
assert Phi_minus < 0                                 # delta^-_n < 0 for all n > NINF
cp = arb('0.025'); assert Phi_plus < cp              # n delta^+_n <= cp for all n > NINF
LI = ((K_*NINF/2).sqrt()+1).log()                    # L_k(NINF) >= r_*
def tail_sum(s, e, C):
    den = s - 1 - e/(2*LI); assert den > 0
    return C*LI**e*arb(NINF)**(1-s)/den
ratio = (Mst + arb('1e-100'))/mst
lam_t = sum(tail_sum(arb(j+1)/2 - cp, arb(j+1)/2,
            2*eta*aj[j]*ratio*two**(-1-j)*two**(arb(j+1)/2)*arb(NINF)**(-cp)*arb('1.0002')) for j in (2, 4, 5, 6))
Xb = max(Xsmall, (Mst*arb('1.0001')).upper())
mu_t = tail_sum(arb(3) - 2*cp, arb(4), eta*Xb**2*B7*two**(-8)*two**4/mst*arb('1.0002')*arb(NINF)**(-2*cp))
SLb, SMb, Mend_X, mend_X = SL, SM, Mst, mst
SL, SM = SL + lam_t, SM + mu_t
Lam = SL.exp(); TNa = arb(TN.numerator)/arb(TN.denominator)
crit = (TNa*Lam*SM).upper()
assert crit < 1
C = Lam/(1/TNa - Lam*SM)
def up(x, d=6):
    y = x.upper()*10**d; kk = math.ceil(float(y))
    while not (arb(kk) >= y): kk += 1
    return "%d.%0*d" % (kk//10**d, d, kk % 10**d)
def dn(x, d=6):
    y = x.lower()*10**d; kk = math.floor(float(y))
    while not (arb(kk) <= y): kk -= 1
    return "%d.%0*d" % (kk//10**d, d, kk % 10**d)
print("k = %d   eta = %s" % (k, eta.str(8)))
print("  T_N (N=2000)        = %s  (max attained at m=%d)" % (up(TNa), argmaxT))
print("  blocks              : %d covering %d .. %d" % (nblocks, N+1, covered_to))
print("  envelope base       : %s <= x_m <= %s  (500<=m<=2000)" % (dn(m0), up(M0)))
print("  envelope at NINF    : %s <= x_n <= %s" % (dn(mend_X), up(Mend_X)))
print("  r_* = r_k(10^12)    = %s ;  Phi_+(r_*) <= %s ;  Phi_-(r_*) <= %s" % (rs.str(6), up(Phi_plus, 5), Phi_minus.upper().str(6)))
print("  sum lambda <= %s   sum mu <= %s   Lambda <= %s" % (up(SL), SM.upper().str(4), up(Lam)))
print("  criterion T_N*Lambda*sum mu <= %s" % crit.str(4))
print("  RESULT: 1 <= N_{k,n}/P_{k,n} <= %s for all n >= 2, n != 3" % up(max(TNa, C), 4))
\end{Verbatim}

\section*{Acknowledgements}

The detailed four-connective analysis, including its mathematical results, proofs and analytic techniques, reproduces in its entirety the work carried out by Olivier Bodini, H.-K. Hwang and Bernhard Gittenberger.  This paper claims no additional methodological value or novelty for the techniques used.  The arbitrary-$k$ part is a parameter extension of the same analytic framework and does not claim to introduce a new method.


\begin{thebibliography}{99}

\bibitem{Mostowski1957}
A.~Mostowski,
On a generalization of quantifiers,
\emph{Fundamenta Mathematicae}, 44 (1957), 12--36.
\url{https://doi.org/10.4064/fm-44-1-12-36}.

\bibitem{BarwiseCooper1981}
J.~Barwise and R.~Cooper,
Generalized quantifiers and natural language,
\emph{Linguistics and Philosophy}, 4(2) (1981), 159--219.
\url{https://doi.org/10.1007/BF00350139}.

\bibitem{DurandEbbingKontinenVollmer2011}
A.~Durand, J.~Ebbing, J.~Kontinen, and H.~Vollmer,
Dependence logic with a majority quantifier,
in \emph{Proceedings of FSTTCS 2011}, LIPIcs 13 (2011), 252--263.
\url{https://doi.org/10.4230/LIPIcs.FSTTCS.2011.252}.

\bibitem{Westerstahl2024}
D.~Westerst\aa hl,
Generalized Quantifiers,
in E.~N. Zalta and U.~Nodelman (eds.),
\emph{The Stanford Encyclopedia of Philosophy}, Fall 2024 Edition,
Metaphysics Research Lab, Stanford University.
\url{https://plato.stanford.edu/archives/fall2024/entries/generalized-quantifiers/}.

\bibitem{SEPModalLogic}
J.~Garson,
Modal Logic,
in E.~N. Zalta and U.~Nodelman (eds.),
\emph{The Stanford Encyclopedia of Philosophy}, Spring 2024 Edition,
Metaphysics Research Lab, Stanford University.
\url{https://plato.stanford.edu/archives/spr2024/entries/logic-modal/}.

\bibitem{SEPTTemporalLogic}
V.~Goranko and A.~Rumberg,
Temporal Logic,
in E.~N. Zalta and U.~Nodelman (eds.),
\emph{The Stanford Encyclopedia of Philosophy}, Summer 2025 Edition,
Metaphysics Research Lab, Stanford University.
\url{https://plato.stanford.edu/archives/sum2025/entries/logic-temporal/}.

\bibitem{FlajoletSedgewick2009}
P.~Flajolet and R.~Sedgewick,
\emph{Analytic Combinatorics},
Cambridge University Press, 2009.

\end{thebibliography}
\end{document}